\documentclass[a4paper,11pt]{article}
\usepackage{jheppub}
\usepackage[T1]{fontenc}
\usepackage{lmodern}
\usepackage[utf8]{inputenc}
\usepackage{mathtools}
\usepackage{booktabs}
\usepackage{enumitem}
\setlist{itemsep=2pt,topsep=4pt}
\usepackage{tikz}
\usetikzlibrary{arrows.meta,positioning,calc,decorations.markings}
\usepackage{tikz-cd}
\tikzset{pole/.style={circle,fill=blue!65!black,inner sep=0pt,minimum size=5pt},
         pt/.style={circle,fill=black!25,inner sep=0pt,minimum size=2.2pt},
         box/.style={draw,rounded corners=2pt,align=center,inner sep=5pt,font=\small}}

\newcommand{\ga}{\gamma^{(2)}}
\newcommand{\gr}{\gamma_r}
\newcommand{\gtr}{\widetilde{\gamma}_r}
\newcommand{\Gtr}{\widetilde{\Gamma}_r}
\newcommand{\gpq}{\gamma_{(p,q)}}
\newcommand{\Z}{\mathbb{Z}}
\newcommand{\R}{\mathbb{R}}
\newcommand{\C}{\mathbb{C}}
\newcommand{\red}[1]{\langle #1\rangle}
\newcommand{\fq}{\mathfrak q}
\newcommand{\tfq}{\tilde{\mathfrak q}}
\newcommand{\cD}{\mathcal D_r}
\newcommand{\Pt}{\widetilde\Phi_{b,r}}
\newcommand{\cQ}{\mathcal Q}
\newcommand{\sR}{\mathsf R}
\newcommand{\sw}{\sqrt{\omega_1\omega_2}}

\title{Pentagon identities on the lens space \texorpdfstring{$L(r,-1)$}{L(r,-1)}}

\author[b,\frac{1}{b}]{\c{S}ahin \c{C}etin,}
\author[b,r]{Ilmar Gahramanov}
\author[b,\frac{1}{b}]{and Do\u{g}a Sa\u{g}lam}

\affiliation[b]{Department of Physics, Bo\u{g}azi\c{c}i University, 34342 Bebek, Istanbul, T\"urkiye}
\affiliation[\frac{1}{b}]{Department of Mathematics, Bo\u{g}azi\c{c}i University, 34342 Bebek, Istanbul, T\"urkiye}
\affiliation[r]{Center for Mathematics and its Applications, Khazar University, Mehseti St.\ 41, AZ1096, Baku, Azerbaijan}

\emailAdd{sahin.cetin@std.bogazici.edu.tr}
\emailAdd{ilmar.gahramanov@bogazici.edu.tr}
\emailAdd{doga.saglam@std.bogazici.edu.tr}

\abstract{We study pentagon identities for lens hyperbolic gamma functions and their relation to the five-term relation of Alexandrov and Pioline. We correct a known lens pentagon identity and write the $p=-1$ tetrahedron identity in a two-label form for a chiral block with a sum residue condition, which describes a chiral multiplet on the lens space $L(r,-1)$. Both identities express the duality between $\mathcal N=2$ electrodynamics with one flavor and the XYZ model. We identify the Alexandrov-Pioline kernel with this block and compute the exact scalar of its five-term relation for $b>0$ and both signs of the level. We also write this relation as a quantum $Y$-system at level $r$ and compare it with wall-crossing.}


\begin{document}
\maketitle
\flushbottom

\section{Introduction}

Pentagon identities play a prominent role in mathematical physics. They appear in integrable lattice models, quantum Teichm\"uller theory, three-dimensional topological field theories, supersymmetric gauge theories, etc.\ \cite{Kashaev:1996rz,Kashaev:2014rea,Kashaev:2012cz,Gahramanov:2015tta,Gahramanov:2022qge}. The best-known example is the five-term relation for the quantum dilogarithm of Faddeev and Kashaev \cite{Faddeev:1993rs,Faddeev:2000if}.

In recent years, there has been significant progress in the study of supersymmetric gauge theories on compact manifolds, thanks to the localization technique. In this context, integral pentagon identities arise as equalities of partition functions of three-dimensional mirror dual theories \cite{Gahramanov:2013rda,Gahramanov:2014ona,Gahramanov:2016wxi,Bozkurt:2018xno,Bozkurt:2020gyy}. The same dualities lead to solutions of the star-triangle relation and of related integrability conditions, such as the star-star and star-square relations, see \cite{Gahramanov:2015cva,Gahramanov:2017ysd,Gahramanov:2022qge,Catak:2021coz,Mullahasanoglu:2023nes,Catak:2024ygo,Catak:2025hoz,Catak:2025fye,Mullahasanoglu:2025ont} and references therein. In \cite{Bag:2022kla} a lens space version of the pentagon identity was obtained as a limit of the rarefied hyperbolic beta integral \cite{Sarkissian:2018ppc,Gahramanov:2016ilb}. It was suggested there that this identity is related to the five-term relation of Alexandrov and Pioline \cite{Alexandrov:2015xir}. They obtained their relation from wall-crossing and theta series, proved it at $b=1$ and conjectured it for general $b$.

In this work, we examine this relation. First, we correct the formula of \cite{Bag:2022kla}. Then we replace the residue condition $a-c\equiv y\pmod r$ of its chiral block by $a+c\equiv y\pmod r$ and derive the corresponding integral identity by residues. The resulting lens quantum dilogarithm is the kernel of \cite{Alexandrov:2015xir}. As the main result of the paper one may regard the five-term relation for this kernel. For $b>0$ and a normalized Fourier transform, the fifth power of the corresponding operator is the scalar
\[
i\,e^{i\pi r/4}e^{\frac{i\pi}{4r}(b-b^{-1})^2},
\]
which reduces to their result at $b=1$. The two blocks agree at $r=1$ and, for $0\le y\le1$, at $r=2$, where the two quantum dilogarithms differ only by a relabeling of the holonomy. For $r\ge3$ they are different.\footnote{We take $b>0$ in the operator statements. The level is positive except in section~\ref{sec:neg}. The proofs start from a domain of complex parameters and use boundary values on the real axis.}

The new block has a natural physical interpretation. The partition function of Chern-Simons theory on the lens spaces $L(p,q)$ was computed by localization and harmonic analysis on $S^3=SU(2)$ in \cite{Gang:2009qdj}. We apply this method to a chiral multiplet. For $q=1$ one obtains the standard lens block of \cite{Benini:2011nc,Imamura:2012rq}, and for $q=-1$ one obtains the new one. The label shift $-2$ in the reflection relation of the new block comes from the R-symmetry twist that keeps the Killing spinor invariant. The two Fourier transforms are the mixed Chern-Simons terms of the two backgrounds. As a result, the new identity is the equality of the $L(r,-1)$ partition functions of $\mathcal N=2$ electrodynamics with one flavor and the XYZ model.

Some of these objects appeared earlier in a different form. The new block was obtained in \cite{Closset:2018ghr} as a chiral multiplet on $L(p,q)_b$ by gluing holomorphic blocks. In \cite{Dimofte:2014zga} it appears as the $p=-1$ case of the $L(k,p)_b$ tetrahedron partition function, and an $L(k,p)$ pentagon identity is proved there by residues and the $q$-binomial theorem. The new pentagon identity (\ref{eq:pent2}) presented in this work, i.e.\ the identity for the sum-residue block, is the $p=-1$ member of this family. We write it in terms of lens hyperbolic gamma functions with two independent discrete labels, and in this form it fixes the scalar of the Alexandrov-Pioline relation.

We also compare our results with the wall-crossing construction of \cite{Alexandrov:2015xir}. Both constructions realize the same pentagon in the same representation of the level-$r$ quantum torus, and this explains why they lead to the same kernel.

Following Faddeev, we write the new five-term relation in Volkov's form, i.e.\ as a relation between the solutions of the quantum $Y$-system of type $A_2$ \cite{Volkov:2011vk,Faddeev:2011tah}. At level $r$ the quantum $Y$-system lives on $L^2(\R)\otimes\C^r$ and has the nome $q_-$ of the sum-residue block. In the quasi-classical limit the leading factor of the scalar is given by the five-term relation of the Rogers dilogarithm, divided by $r$.

In addition, we discuss the relation to the work of Teschner and Vartanov on the $6j$ symbols of the modular double \cite{Teschner:2012em,Teschner:2013tqy}. Their integral representation of the $b$-$6j$ symbols is based on the $W(E_7)$ transformation of the hyperbolic $V$-function. We present the lens version of this function on $L(r,-1)_b$ and derive its $W(E_7)$ transformation. We expect that it leads to the $6j$ symbols of a level-$r$ version of the modular double, which for $r=2$ should be related to $U_q(osp(1|2))$.

The standard lens block is the hyperbolic limit of the lens elliptic gamma function, which gives a master solution of the star-triangle relation \cite{Kels:2015bda}.\footnote{Lens partition functions and their integrability properties were studied in \cite{Gahramanov:2016ilb,Bozkurt:2020gyy,Mullahasanoglu:2021xyf,Catak:2021coz}, and Bailey pairs for the corresponding identities on $S_b^3/\Z_r$ were constructed in \cite{Gahramanov:2022jxz}.} In the companion paper \cite{Cetin:2026ell} we study the elliptic lift of the sum-residue block. There we prove the corresponding elliptic beta integral on $L(r,-1)\times S^1$ and use it to construct a new master solution of the star-triangle relation and $\tau$-functions of the elliptic Painlev\'e equation.

\begin{figure}[t]
\centering
\resizebox{\linewidth}{!}{%
\begin{tikzpicture}[font=\footnotesize,
  cell/.style={draw,rounded corners=2pt,thick,align=flush center,inner sep=3pt,minimum width=4.7cm,text width=4.5cm,minimum height=0.8cm,execute at begin node={\hyphenpenalty=10000\relax}},
  rowl/.style={align=right,anchor=east,font=\footnotesize\itshape,text width=2.3cm},
  ar/.style={-{Stealth[length=4.5pt]},thick,black}]
\node[draw,rounded corners=3pt,very thick,align=flush center,inner sep=4pt] (top) at (2.95,1.05) {chiral multiplet on $L(p,q)$, section~\ref{sec:loc}\\ residues $c-qa\equiv Y$, \ reflection shift $q-1$, \ Fourier sign $q^*$};
\node[font=\small,anchor=north,align=flush center] (hl) at (0,0.05) {$q=1$: \ $L(r,1)$\\[-1pt] {\scriptsize standard background}};
\node[font=\small,anchor=north,align=flush center] (hr) at (5.9,0.05) {$q=-1$: \ $L(r,-1)$\\[-1pt] {\scriptsize R-symmetry twist}};
\draw[ar] (top.south) ++(-1.6,0) -- (hl.north); \draw[ar] (top.south) ++(1.6,0) -- (hr.north);
\foreach \row/\yy/\lab/\L/\Rt in {
 1/-1.3/{hyperbolic block}/{$\gamma_r$, \ $a-c\equiv y$, \ $\sum y\equiv0$}/{$\widetilde\gamma_r$, \ $a+c\equiv y$, \ $\sum y\equiv-2$},
 2/-2.55/{pentagon identity}/{(\ref{eq:pent1}), \ SQED $\leftrightarrow$ XYZ}/{(\ref{eq:pent2}), \ SQED $\leftrightarrow$ XYZ},
 3/-3.8/{five-term relation}/{(\ref{eq:five1}), \ $\mathcal F_-$}/{(\ref{eq:five2}), \ $\mathcal F_+$, \ Alexandrov-Pioline},
 4/-5.35/{elliptic lift}/{lens elliptic gamma function \cite{Kels:2015bda}}/{$\mathcal G_r$, beta integral on $L(r,-1)\times S^1$ \cite{Cetin:2026ell}}}{
  \node[rowl] at (-2.45,\yy) {\lab};
  \node[cell] (l\row) at (0,\yy) {\L};
  \node[cell] (r\row) at (5.9,\yy) {\Rt};}
\foreach \a/\b in {1/2,2/3}{\draw[ar] (l\a) -- (l\b); \draw[ar] (r\a) -- (r\b);}
\draw[ar,dashed] (l4) -- node[right,font=\scriptsize]{limits} (l3); \draw[ar,dashed] (r4) -- node[right,font=\scriptsize]{limits} (r3);
\draw[{Stealth[length=4pt]}-{Stealth[length=4pt]},dashed,thick,black] (l1) -- node[above,font=\scriptsize]{$r=2$} (r1);
\node[draw,rounded corners=2pt,thick,align=flush center,inner sep=3pt] (wc) at (9.7,-3.8) {wall-crossing\\ $A_2$ pentagon\\ section~\ref{sec:wc}};
\draw[ar] (wc) -- (r3);
\end{tikzpicture}}
\caption{Localization on $L(p,q)$ gives one family of chiral blocks, and the cases $q=\pm1$ give the two columns. In each column the hyperbolic block leads to a pentagon identity and a five-term relation. The dashed vertical arrows indicate that the hyperbolic identities are limits of the elliptic ones, which are studied in \cite{Cetin:2026ell}. For $r=2$ the two columns coincide up to a relabeling of the holonomy. The wall-crossing construction gives the same five-term relation as the right column.}
\label{fig:map}
\end{figure}
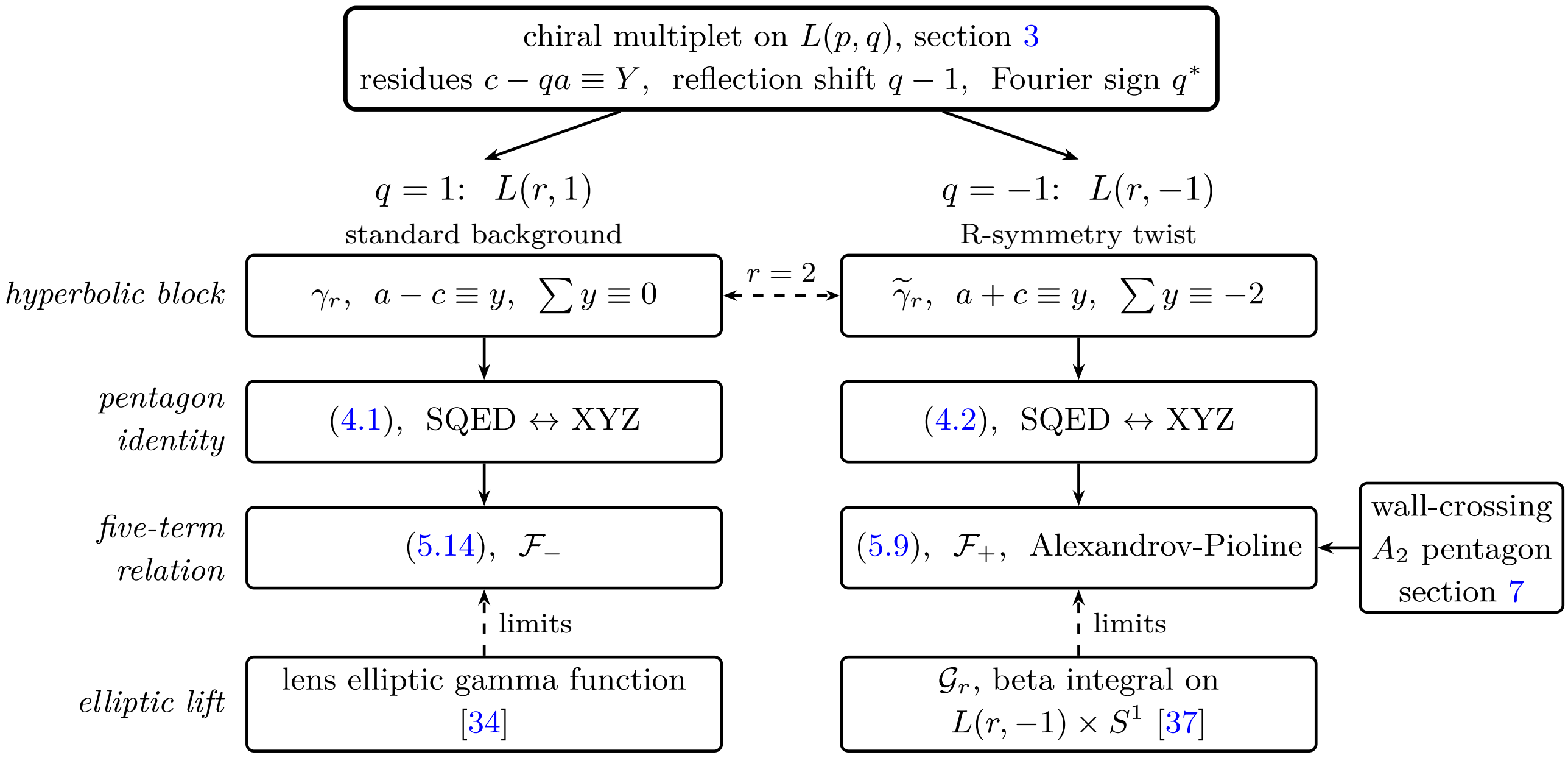

\paragraph{Main results.} Our main results are the corrected pentagon identity (\ref{eq:pent1}), the new identity (\ref{eq:pent2}) for the sum-residue block, and the five-term relation (\ref{eq:five2}) for the kernel of Alexandrov and Pioline \cite{Alexandrov:2015xir} with the exact scalar (\ref{eq:alphak}) for both signs of the level. We interpret the two blocks as chiral multiplets on $L(r,1)$ and $L(r,-1)$ and the identities as the duality between electrodynamics and the XYZ model on these backgrounds, write the new relation in Volkov's form as a quantum $Y$-system at level $r$, and compare it with the wall-crossing construction. Finally, we present the lens $V$-function on $L(r,-1)_b$ with its $W(E_7)$ transformation, the lens counterpart of the starting point of the $b$-$6j$ symbols of Teschner and Vartanov.
The two blocks and the corresponding results are compared in table~\ref{tab:summary}, and the logic of the paper is shown in figure~\ref{fig:map}.

\begin{table}[t]
\centering
\small
\renewcommand{\arraystretch}{1.25}
\begin{tabular}{@{}lll@{}}
\toprule
 & standard block $\gr$ & sum-residue block $\gtr$\\
\midrule
residue condition & $a-c\equiv y$ & $a+c\equiv y$\\
discrete label & $\gr(z,y+r)=(-1)^y\gr(z,y)$ & periodic\\
reflection & $(z,y)\mapsto(\omega-z,\,r-y)$ & $(z,y)\mapsto(\omega-z,\,-y-2)$\\
nomes & $q_+,\ \widetilde q_+$ & $q_-,\ \widetilde q_-$\\
trivial nomes at & $b^2=-1$ & $b^2=1$\\
pentagon identity & (\ref{eq:pent1}) & (\ref{eq:pent2})\\
Fourier transform & $\mathcal F_-$ & $\mathcal F_+$\\
five-term scalar & $e^{\frac{i\pi}{4r}(Q^2-r^2)}$, (\ref{eq:five1}) & $\alpha_r(b)$, (\ref{eq:five2})\\
lens space background & $L(r,1)$ & $L(r,-1)$\\
superpotential condition & $\sum y\equiv0$ & $\sum y\equiv-2$\\
related constructions & \cite{Andersen:2014aoa,Bozkurt:2020gyy,Dede:2022ofo} & \cite{Alexandrov:2015xir,Dimofte:2014zga,Closset:2018ghr}\\
\bottomrule
\end{tabular}
\caption{The two lens blocks and the results of this paper. The backgrounds refer to the convention (\ref{eq:Zp}) for the lens space $L(p,q)$.}
\label{tab:summary}
\end{table}

The rest of this paper is organized as follows. In section~\ref{sec:not} we briefly recollect basic definitions. In section~\ref{sec:loc} we derive the two lens chiral blocks from localization on $L(r,\pm1)$. Section~\ref{sec:pent} contains the two pentagon identities and their interpretation as supersymmetric dualities. In section~\ref{sec:five} we derive the two five-term relations. In section~\ref{sec:volkov} we write the new relation in Volkov's form, as a relation for the quantum $Y$-system at level $r$, and study its quasi-classical limit. In section~\ref{sec:wc} we compare our results with the wall-crossing construction. In section~\ref{sec:6j} we relate the results to two-dimensional conformal field theory and quantum groups, present the lens $V$-function and describe the expected lens $b$-$6j$ symbols. We conclude with a few remarks and open problems in section~\ref{sec:concl}. The proofs of the pentagon identity and of the five-term relation are given in appendices~\ref{app:proof} and \ref{app:five}, and appendix~\ref{app:dim} contains the comparison with \cite{Dimofte:2014zga}. The special functions used in the paper are collected in appendix~\ref{app:sf}.

\section{Notation and conventions}\label{sec:not}

Throughout the paper $r$ is a positive integer, $\omega=\omega_1+\omega_2$, $\zeta=e^{2\pi i/r}$, and $\red{y}\in\{0,\ldots,r-1\}$ denotes the residue of an integer $y$ modulo $r$. Unless otherwise stated, the integral identities are written for $\omega_1,\omega_2>0$ and continued meromorphically in the parameters. The integration contour always separates the two families of poles.

Recall the definition of the hyperbolic gamma function. For $\Re\omega_j>0$ and $0<\Re y<\Re\omega$ it is given by
\begin{equation}
\ga(y;\omega_1,\omega_2)=\exp\left(-\int_0^\infty\left[\frac{\sinh(2y-\omega_1-\omega_2)x}{2\sinh(\omega_1x)\sinh(\omega_2x)}
-\frac{2y-\omega_1-\omega_2}{2\omega_1\omega_2x}\right]\frac{dx}{x}\right).
\end{equation}
Its meromorphic continuation satisfies
\begin{equation}\label{eq:gprop}
\ga(y+\omega_1;\omega_1,\omega_2)=2\sin\frac{\pi y}{\omega_2}\,\ga(y;\omega_1,\omega_2),\qquad
\ga(y;\omega_1,\omega_2)\,\ga(\omega_1+\omega_2-y;\omega_1,\omega_2)=1 ,
\end{equation}
and $\ga(\lambda y;\lambda\omega_1,\lambda\omega_2)=\ga(y;\omega_1,\omega_2)$ for $\lambda>0$. For
$\mathrm{Im}(\omega_1/\omega_2)>0$ the hyperbolic gamma function can be written as a ratio of infinite products
\cite{Faddeev:2000if,vandeBult:2007}
\begin{equation}\label{eq:gprod}
\ga(y;\omega_1,\omega_2)=e^{-\frac{i\pi}{2}B_{2,2}(y;\omega_1,\omega_2)}\,
\frac{(e^{2\pi iy/\omega_1}\tilde q;\tilde q)_\infty}{(e^{2\pi iy/\omega_2};q)_\infty},\qquad q=e^{2\pi i\frac{\omega_1}{\omega_2}},\quad
\tilde q=e^{-2\pi i\frac{\omega_2}{\omega_1}},
\end{equation}
where
\[
B_{2,2}(y;\omega_1,\omega_2)=\frac{y^2}{\omega_1\omega_2}-\frac{y}{\omega_1}-\frac{y}{\omega_2}+\frac16\left(\frac{\omega_1}{\omega_2}+\frac{\omega_2}{\omega_1}\right)+\frac12
\]
is the multiple Bernoulli polynomial, and $(x;q)_\infty=\prod_{j\ge0}(1-xq^j)$.

For the quantum dilogarithm we set $\omega_1=b$, $\omega_2=b^{-1}$ and $Q=b+b^{-1}$ with $\Re b>0$. We use the convention of \cite{Alexandrov:2015xir},
\begin{equation}\label{eq:Phib}
\Phi_b(x)=e^{\frac{i\pi x^2}{2}+\frac{i\pi}{24}(b^2+b^{-2})}\;\ga\!\left(\tfrac Q2+ix;\,b,b^{-1}\right).
\end{equation}

The properties of these special functions, and of the multiple gamma and sine functions behind them, are collected in appendix~\ref{app:sf}.

\section{Chiral multiplets on the lens spaces \texorpdfstring{$L(r,\pm1)$}{L(r,+-1)}}\label{sec:loc}

In this section we derive the lens chiral blocks from supersymmetric localization. We follow the harmonic analysis of \cite{Gang:2009qdj}, which involves only the vector multiplet, and apply it to a chiral multiplet, whose spectrum on $S^3$ is taken from \cite{Kapustin:2009kz,Jafferis:2010un,Hama:2010av}. The logic of this section is summarized in figure~\ref{fig:map}.

The projection (\ref{eq:round}) on the round lens space follows from the rules of \cite{Gang:2009qdj} and the spectrum on $S^3$. We take the squashing from the ellipsoid computation of \cite{Hama:2011ea}. This step is supported by the agreement with \cite{Closset:2018ghr}, but we do not derive it here. Note also that one-loop determinants are defined only up to Gaussian factors and label-dependent phases. The identities themselves do not depend on this section, and they are proved in appendices~\ref{app:proof} and \ref{app:five}.

\subsection{Lens spaces and the R-symmetry twist}

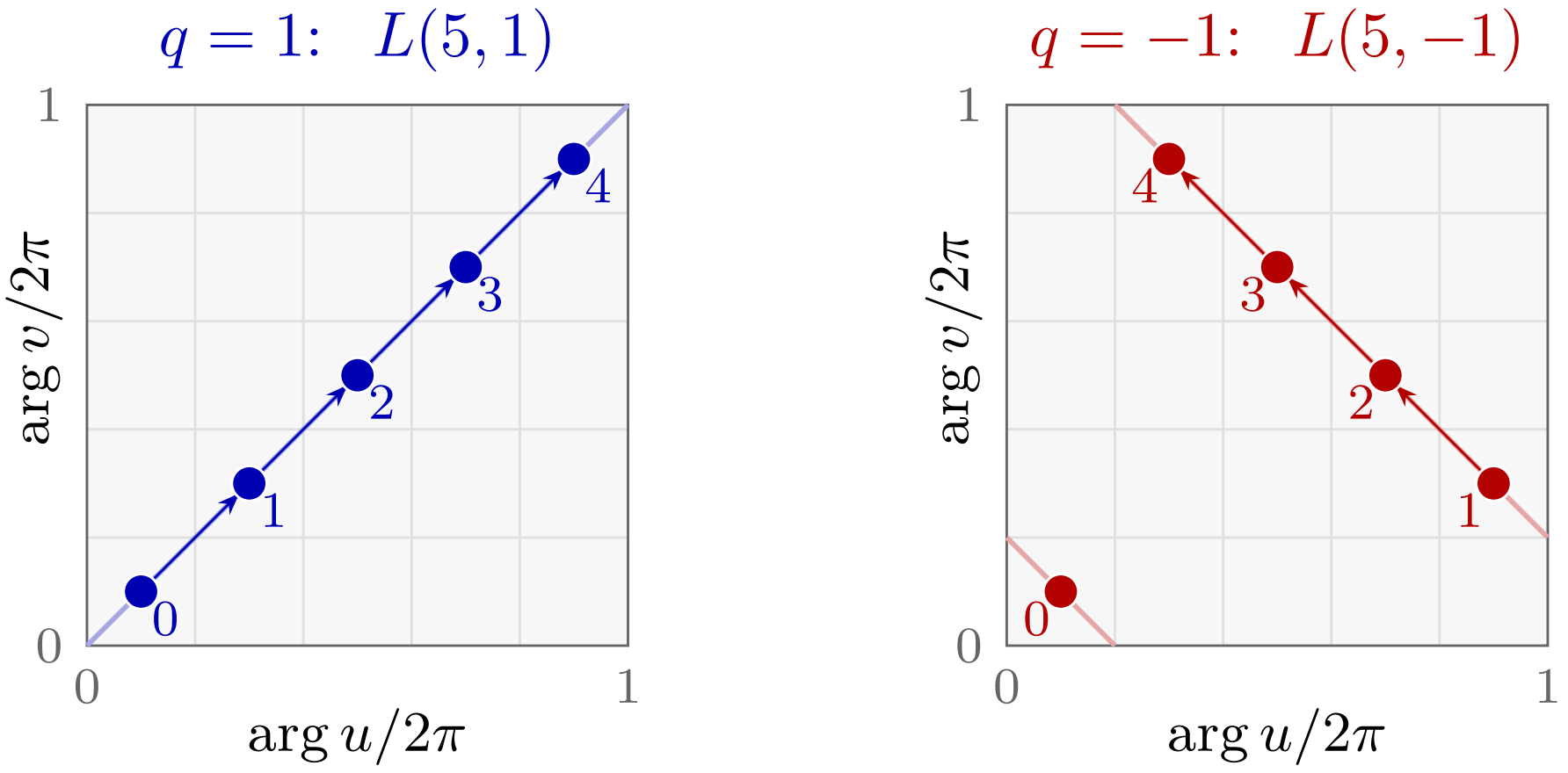
\begin{figure}[t]
\centering
\resizebox{0.7\linewidth}{!}{%
\begin{tikzpicture}[scale=3.0,font=\footnotesize]
\foreach \xs/\q/\col/\ttl in {0/1/blue!70!black/{$q=1$: \ $L(5,1)$},1.7/-1/red!70!black/{$q=-1$: \ $L(5,-1)$}}{
 \begin{scope}[xshift=\xs cm]
  \fill[black!3] (0,0) rectangle (1,1);
  \foreach \t in {0.2,0.4,0.6,0.8}{\draw[black!12] (\t,0) -- (\t,1); \draw[black!12] (0,\t) -- (1,\t);}
  \draw[black!60] (0,0) rectangle (1,1);
  \foreach \t/\l in {0/0,1/1}{\node[below,black!60,font=\scriptsize] at (\t,0) {$\l$}; \node[left,black!60,font=\scriptsize] at (0,\t) {$\l$};}
  \node[below=6pt] at (0.5,0) {$\arg u/2\pi$};
  \node[rotate=90,above=6pt] at (0,0.5) {$\arg v/2\pi$};
  \node[font=\small,\col] at (0.5,1.12) {\ttl};
  \ifnum\q=1
    \draw[\col!35,thick] (0,0) -- (1,1);
  \else
    \draw[\col!35,thick] (0.2,0) -- (0,0.2) (1,0.2) -- (0.2,1);
  \fi
  \foreach \k in {0,...,3}{
    \pgfmathsetmacro{\xa}{mod(0.1+\q*\k/5+5,1)} \pgfmathsetmacro{\ya}{mod(0.1+\k/5,1)}
    \pgfmathsetmacro{\xb}{mod(0.1+\q*(\k+1)/5+5,1)} \pgfmathsetmacro{\yb}{mod(0.1+(\k+1)/5,1)}
    \pgfmathsetmacro{\dist}{abs(\xb-\xa)}
    \ifdim\dist pt<0.5pt \draw[-{Stealth[length=3.5pt]},\col,shorten <=2.2pt,shorten >=2.2pt] (\xa,\ya) -- (\xb,\yb);\fi}
  \foreach \k in {0,...,4}{
    \pgfmathsetmacro{\x}{mod(0.1+\q*\k/5+5,1)}
    \pgfmathsetmacro{\y}{mod(0.1+\k/5,1)}
    \node[circle,fill=\col,draw=white,line width=0.4pt,inner sep=0pt,minimum size=5.5pt] at (\x,\y) {};
    \ifnum\q=1 \node[\col,font=\scriptsize,anchor=north west,inner sep=1.5pt] at (\x,\y) {$\k$};
    \else \node[\col,font=\scriptsize,anchor=north east,inner sep=1.5pt] at (\x,\y) {$\k$};\fi}
 \end{scope}}
\end{tikzpicture}}
\caption{The orbit of a point $(u,v)$ with $uv\neq0$ under the generator (\ref{eq:Zp}) for $r=5$, drawn on the torus of phases. The labels count the applications of the generator. For $q=1$ the orbit runs along the diagonal, and for $q=-1$ along the anti-diagonal. Accordingly, a monomial $u^a\bar v^c$ is invariant if $a-c\equiv0$ for $q=1$ and if $a+c\equiv0$ for $q=-1$.}
\label{fig:orbit}
\end{figure}

Let $(u,v)\in\C^2$ with $|u|^2+|v|^2=1$, and let $p,q$ be coprime integers. Following \cite{Gang:2009qdj}, we define the lens space $L(p,q)=S^3/\Z_p$ by the generator
\begin{equation}\label{eq:Zp}
(u,v)\ \mapsto\ \big(e^{2\pi iq/p}u,\ e^{2\pi i/p}v\big).
\end{equation}
Here and below $q^*$ denotes the inverse of $q$ modulo $p$. Identifying $S^3$ with $SU(2)$ via $g=\left(\begin{smallmatrix}u&v\\-\bar v&\bar u\end{smallmatrix}\right)$, one has the isometry group $SU(2)_L\times SU(2)_R$, where $L_a$ generate right translations and $R_a$ generate left translations. The coordinates $u$, $v$, $\bar u$, $\bar v$ have $(L_3,R_3)=(\frac12,-\frac12)$, $(-\frac12,-\frac12)$, $(-\frac12,\frac12)$, $(\frac12,\frac12)$, respectively. The generator (\ref{eq:Zp}) acts on functions as $e^{2\pi i\cQ/p}$, with
\begin{equation}\label{eq:Qcharge}
\cQ=(q-1)L_3-(q+1)R_3 .
\end{equation}
In particular $\Z_p\subset SU(2)_R$ for $q=1$ and $\Z_p\subset SU(2)_L$ for $q=-1$. The two actions are shown in figure~\ref{fig:orbit}.

In the left-invariant frame the Killing spinors are constant. They are scalars of $SU(2)_R$ and form a doublet of $SU(2)_L$. The spinor used in \cite{Gang:2009qdj} has $J_3=\frac12$, hence $\cQ=\frac{q-1}{2}$. For $q=1$ it is invariant, and one obtains the standard lens space background of \cite{Benini:2011nc,Imamura:2012rq}. For $q\neq1$ the invariance is restored in \cite{Gang:2009qdj} by shifting the charges of the spinors. In a theory with an R-symmetry this shift is a compensating R-symmetry rotation. Let $\sR$ denote the generator of the $U(1)$ R-symmetry, not to be confused with the generator $R_3$ of $SU(2)_R$. We normalize it so that the Killing spinor $\epsilon$ has $\sR(\epsilon)=-1$, and a chiral multiplet of R-charge $\Delta$ has $\sR=\Delta$ on its scalar component. Then the generator (\ref{eq:Zp}) acts as $e^{2\pi i\cQ_{\rm tw}/p}$, where
\begin{equation}\label{eq:Qtw}
\cQ_{\rm tw}=(q-1)J_3-(q+1)R_3+\frac{q-1}{2}\,\sR ,
\end{equation}
and $J_3=L_3+S_3$ includes the spin. For the fields of the vector multiplet, i.e.\ the gauge field with $\sR=0$ and the gauginos with $\sR=\pm1$, the charge (\ref{eq:Qtw}) reproduces the shifted charges assigned to these fields in \cite{Gang:2009qdj} for $q\neq1$. The flat connections are labeled by $m\in\Z_p$ in the Cartan subalgebra. A mode of a field of gauge weight $\rho$ survives the projection if $\cQ_{\rm tw}+\rho(m)\in p\Z$.\footnote{For $q=-1$ this requires integer R-charges in the twist. A general R-charge is obtained by mixing with a flavor symmetry, and it enters only through the continuous variable $z$ below.}

\subsection{Standard and sum-residue chiral blocks}\label{sec:blocks}

\paragraph{Chiral multiplet.} We consider a chiral multiplet of R-charge $\Delta$ in the weight $\rho$, and let $\Delta_0\in\Z$ be the R-charge used in the twist. On $S^3$ the one-loop determinant reduces to the contribution of unpaired modes \cite{Kapustin:2009kz,Jafferis:2010un,Hama:2010av}. The unpaired bosonic modes are built on the monomials $u^a\bar v^c$ with $\cQ=qa-c$. The unpaired fermionic modes are built on $v^a\bar u^c$ with $\cQ=a-qc$, and their twisted charge contains an additional $-(q-1)$ from the spin and the R-twist. Keeping only invariant modes, one finds
\begin{equation}\label{eq:round}
Z_{\rm chiral}^{L(p,q)}=\prod_{a,c\ge0}
\frac{\big(a+c+2-\Delta+i\rho(\sigma)\big)^{\delta_p(a-qc-(q-1)+Y)}}{\big(a+c+\Delta-i\rho(\sigma)\big)^{\delta_p(qa-c+Y)}},
\qquad Y=\rho(m)+\frac{q-1}{2}\,\Delta_0 ,
\end{equation}
where $\delta_p(n)=1$ if $p\,|\,n$ and $0$ otherwise.\footnote{For $p=1$ this is the well-known result $Z_{\rm chiral}^{S^3}=\prod_{n\ge1}\big(\frac{n+1-\Delta+i\rho(\sigma)}{n-1+\Delta-i\rho(\sigma)}\big)^n$ on $S^3$.}

On the squashed sphere the factor $a+c$ is replaced by $a\omega_1+c\omega_2$ for the bosonic modes and by $c\omega_1+a\omega_2$ for the fermionic modes \cite{Hama:2011ea}. With
\begin{equation}
z=\frac{\omega}{2}\,\Delta-i\sw\,\rho(\sigma),
\end{equation}
the regularized product takes the form
\begin{equation}\label{eq:gpq}
Z_{\rm chiral}^{L(p,q)_b}=\gpq(z,Y):=\prod_{\substack{a,c=0\\ c-qa\,\equiv\,Y\ (\mathrm{mod}\ p)}}^{p-1}\ga(z+a\omega_1+c\omega_2;\,p\omega_1,p\omega_2).
\end{equation}
The poles of the right-hand side are at $z=-M\omega_1-N\omega_2$ with $M,N\ge0$ and $N-qM\equiv Y$, which matches the denominator of (\ref{eq:round}). For $q=1$ and $q=-1$ the product (\ref{eq:gpq}) gives the two lens blocks $\gr$ and $\gtr$, which we define below in (\ref{eq:gr}) and (\ref{eq:gtr}). They are the building blocks of the pentagon identities (\ref{eq:pent1}) and (\ref{eq:pent2}) that we discuss in section~\ref{sec:pent}. Their main properties are collected in table~\ref{tab:summary}. Since the general projection fixes $c-qa\equiv Y$, the labels used below are $y\equiv-Y$ for $q=1$ and $y\equiv Y$ for $q=-1$.

\paragraph{Standard block.} On the standard background $L(r,1)_b=S_b^3/\Z_r$ the chiral multiplet is described by the function \cite{Imamura:2012rq,Benini:2011nc,Gahramanov:2016ilb}
\begin{equation}\label{eq:gr}
\gr(z,y)=\ga(z+\omega_1 y;\,\omega_1 r,\omega)\;\ga(z+\omega_2(r-y);\,\omega_2 r,\omega),\qquad y\in\Z .
\end{equation}
Here $z$ combines the real mass and the R-charge, and $y$ labels the holonomy. For generic periods the poles of (\ref{eq:gr}) are at $z=-M\omega_1-N\omega_2$ with $M-N\equiv y\pmod r$, and its zeros are at $z=\omega+M\omega_1+N\omega_2$ with $M-N\equiv-y\pmod r$, where $M,N\ge0$. From (\ref{eq:gprop}) one obtains
\begin{equation}\label{eq:grrefl}
\gr(z,y+r)=(-1)^y\,\gr(z,y),\qquad \gr(z,y)\,\gr(\omega-z,r-y)=1,
\end{equation}
and, for $0\le y\le r-1$, the multiplication formula
\begin{equation}\label{eq:mult}
\gr(z,y)=\prod_{\substack{a,c=0\\ a-c\,\equiv\, y\ (\mathrm{mod}\ r)}}^{r-1}\ga(z+a\omega_1+c\omega_2;\,\omega_1r,\omega_2r).
\end{equation}

\paragraph{Sum-residue block.} Replacing $a-c$ in (\ref{eq:mult}) by $a+c$, one obtains the second block
\begin{equation}\label{eq:gtr}
\gtr(z,y)=\prod_{\substack{a,c=0\\ a+c\,\equiv\, y\ (\mathrm{mod}\ r)}}^{r-1}\ga(z+a\omega_1+c\omega_2;\,\omega_1r,\omega_2r).
\end{equation}
\begin{figure}[t]
\centering
\resizebox{0.72\linewidth}{!}{%
\begin{tikzpicture}[scale=0.43]
\foreach \side/\sgn/\lab in {0/-1/{M-N\equiv 1},14/1/{M+N\equiv 1}}{
 \begin{scope}[xshift=\side cm]
  \begin{scope}
   \clip (-0.4,-0.4) rectangle (8.4,8.4);
   \foreach \j in {-4,...,6}{
     \ifnum\sgn=1
       \draw[blue!35,thin] ($(0,1+3*\j)$) -- ($(1+3*\j,0)$);
     \else
       \draw[blue!35,thin] ($(1+3*\j,0)$) -- ($(9+3*\j,8)$);
     \fi}
  \end{scope}
  \foreach \M in {0,...,8}{\foreach \N in {0,...,8}{
    \pgfmathtruncatemacro{\k}{mod(\M+\sgn*\N+30,3)}
    \ifnum\k=1 \node[pole] at (\M,\N) {}; \else \node[pt] at (\M,\N) {}; \fi}}
  \draw[-{Stealth[length=4pt]}] (-0.6,0) -- (9.2,0) node[right] {$M$};
  \draw[-{Stealth[length=4pt]}] (0,-0.6) -- (0,9.2) node[above] {$N$};
  \node at (4,-1.7) {$\lab\pmod 3$};
 \end{scope}}
\node at (4,10.6) {$\gamma_3(z,1)$};
\node at (18,10.6) {$\widetilde\gamma_3(z,1)$};
\end{tikzpicture}}
\caption{Poles $z=-M\omega_1-N\omega_2$ of the two lens blocks for $r=3$, $y=1$ (filled points). The standard block (\ref{eq:mult}) keeps every third diagonal, and the new block (\ref{eq:gtr}) keeps every third anti-diagonal. For $\omega_1=\omega_2$ the anti-diagonals $M+N=\mathrm{const}$ are complete levels of the spectrum on $S^3$.}
\label{fig:poles}
\end{figure}
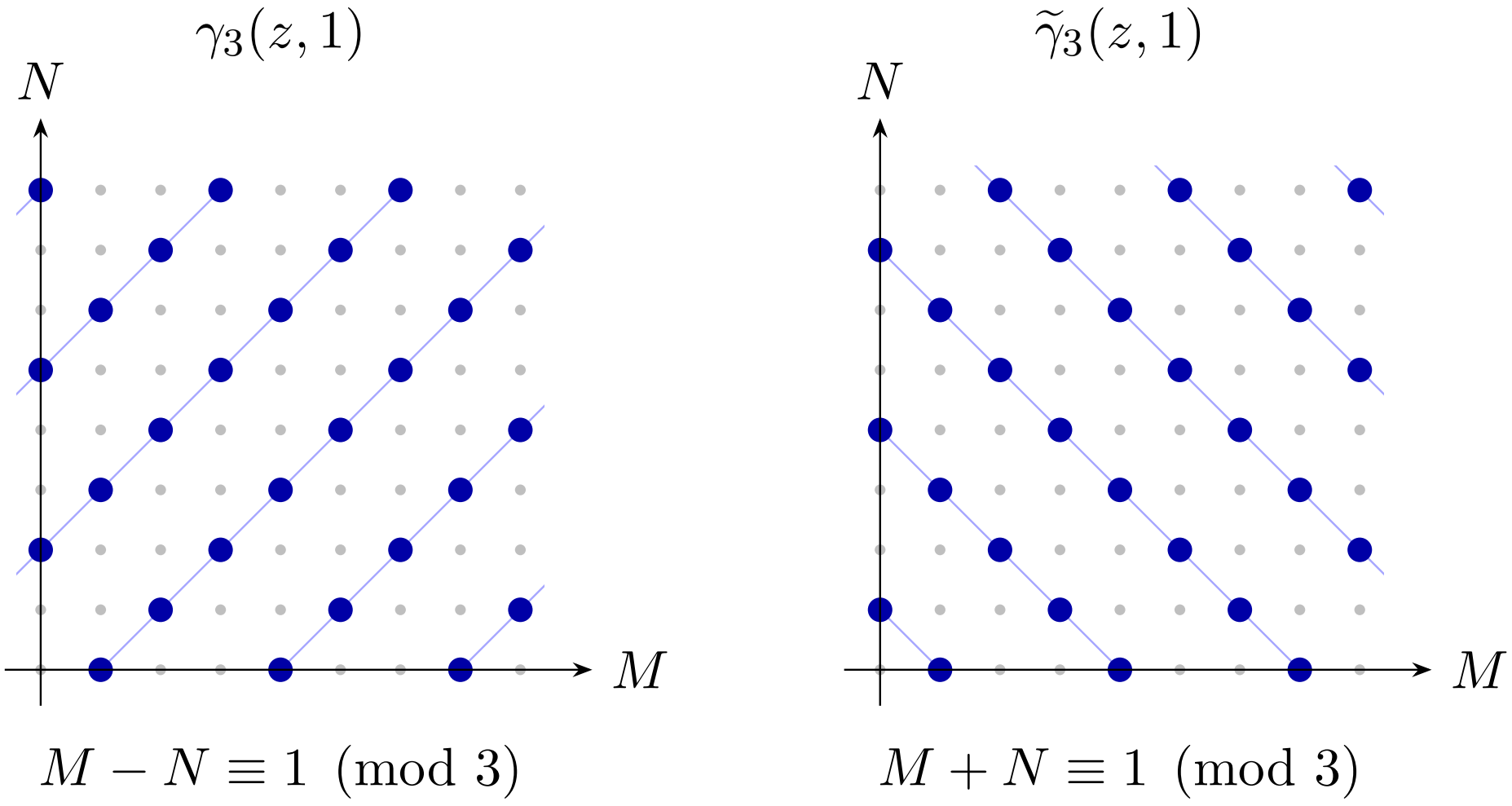
This function is periodic in $y$. Its poles are at $z=-M\omega_1-N\omega_2$ with $M+N\equiv y\pmod r$, and its zeros are at $z=\omega+M\omega_1+N\omega_2$ with $M+N\equiv-y-2\pmod r$, again with $M,N\ge0$. The two pole lattices are compared in figure~\ref{fig:poles}. It is convenient to remove a discrete phase and to define
\begin{equation}\label{eq:Gtr}
\Gtr(z,y)=e^{-\frac{i\pi}{2r}\left(\red{y}^2-(r-2)\red{y}\right)}\,\gtr(z,y).
\end{equation}
These functions satisfy the reflection relations
\begin{equation}\label{eq:gtrrefl}
\gtr(z,y)\,\gtr(\omega-z,-y-2)=1,\qquad
\Gtr(z,y)\,\Gtr(\omega-z,-y-2)=e^{-\frac{i\pi}{r}(\red{y}^2-(r-2)\red{y})}.
\end{equation}
Note that the reflection shifts the label by $-2$.\footnote{In the conventions of \cite{Dimofte:2014zga} and \cite{Closset:2018ghr}, the same function is the $p=-1$ case of the $L(k,p)_b$ tetrahedron block and of the $L(p,q)_b$ chiral multiplet, respectively.}

Comparing (\ref{eq:gpq}) with (\ref{eq:mult}) and (\ref{eq:gtr}), one finds
\begin{equation}\label{eq:ident}
\gamma_{(r,1)}(z,Y)=\gr(z,\red{-Y}),\qquad \gamma_{(r,-1)}(z,Y)=\gtr(z,Y).
\end{equation}
Thus $\gr$ describes a chiral multiplet on the standard background $L(r,1)$, and $\gtr$ describes a chiral multiplet on $L(r,-1)$, with $y=\rho(m)-\Delta_0$. As manifolds, $L(r,1)$ and $L(r,-1)$ are related by an orientation reversal. However, for $r\ge3$ the two supersymmetric backgrounds are different. For $q=-1$ the group $\Z_r$ lies in $SU(2)_L$, under which the Killing spinor is charged, and the R-symmetry twist is non-trivial.

The map $(a,c)\mapsto(p-1-a,p-1-c)$ together with (\ref{eq:gprop}) gives
\begin{equation}\label{eq:gpqrefl}
\gpq(z,Y)\,\gpq(\omega-z,q-1-Y)=1 .
\end{equation}
For $q=-1$ this is (\ref{eq:gtrrefl}). The shift $q-1$ has the following meaning. By (\ref{eq:round}), each unit of R-charge contributes $(\frac\omega2,\frac{q-1}{2})$ to the pair $(z,Y)$. A superpotential has R-charge two and is neutral under all other symmetries. Therefore it is allowed only if
\begin{equation}\label{eq:Wrule}
\sum_i z_i=\omega,\qquad \sum_i Y_i\equiv q-1\pmod p .
\end{equation}
In this case a pair of chiral multiplets with a mass term contributes trivially by (\ref{eq:gpqrefl}). On $L(r,1)$ the condition is $\sum_iY_i\equiv0$, while on $L(r,-1)$ it is $\sum_iY_i\equiv-2$.\footnote{In the language of \cite{Closset:2018ghr}, the shift is the first Chern class of the canonical line bundle, and the standard background is the only one with a topologically trivial R-symmetry bundle.}

Inserting (\ref{eq:gprod}) into (\ref{eq:gpq}), one obtains a ratio of two $q$-products with the nomes
\begin{equation}
e^{\frac{2\pi i}{p}(\tau+q)},\qquad e^{-\frac{2\pi i}{p}(\tau^{-1}+q^*)},\qquad \tau=\omega_1/\omega_2 .
\end{equation}
For $q=\pm1$ and $\tau=b^2$ these are the nomes $(q_\pm,\widetilde q_\pm)$ of (\ref{eq:q}). For $q=-1$ the product form is given in (\ref{eq:Gt-qp}). This ratio of $q$-products agrees with the $L(p,q)_b$ chiral multiplet of \cite{Closset:2018ghr}.\footnote{The integer $q$ of \cite{Closset:2018ghr} corresponds to $-q$ here.}

\subsection{Vector multiplet and Chern-Simons terms}

The vector multiplet contributes as an adjoint chiral multiplet of R-charge two, i.e.\ with $\Delta=\Delta_0=2$. One can check that this reproduces the exponents of the vector multiplet determinant of \cite{Gang:2009qdj}, including the measure on the unbroken gauge group. With $u_\alpha=-i\sw\,\alpha(\sigma)$, the relation (\ref{eq:gpqrefl}) gives
\begin{equation}
Z_{\rm vec}=\prod_{\alpha>0}\frac{1}{\gpq(u_\alpha,\alpha(m))\,\gpq(-u_\alpha,-\alpha(m))} .
\end{equation}
The difference equations (\ref{eq:gprop}) reduce this expression to a product of sines. For $q=-1$ and $\omega_1\omega_2=1$ one finds, up to a sign depending on $\alpha(m)$,
\begin{equation}\label{eq:vec}
Z_{\rm vec}^{L(r,-1)_b}=\prod_{\alpha>0}4\sinh\frac{\pi\big(b\,\alpha(\sigma)+i\alpha(m)\big)}{r}\,\sinh\frac{\pi\big(b^{-1}\alpha(\sigma)+i\alpha(m)\big)}{r}.
\end{equation}
At $b=1$ the expression (\ref{eq:vec}) agrees with the vector multiplet determinant of \cite{Gang:2009qdj} for $q=-1$.\footnote{On the standard background the second factor contains $-i\alpha(m)$ instead \cite{Benini:2011nc,Imamura:2012rq}.}

The classical action of \cite{Gang:2009qdj} at level $k$ gives the weight $\exp\big[-\frac{i\pi k}{p}\big(\sigma^2-q^*m^2\big)\big]$. Only the discrete part involves $q^*$.\footnote{For odd $k$ the diagonal discrete term depends on the representative of $q^*$ modulo $2p$. We do not analyze this sign here.} The corresponding mixed term at level one is
\begin{equation}\label{eq:mixed}
\exp\Big[-\frac{2\pi i}{p}\big(\sigma\sigma'-q^*mm'\big)\Big].
\end{equation}
For $q=1$ and $q=-1$ these are the kernels of $\mathcal F_-$ and $\mathcal F_+$ in (\ref{eq:Fpm}), respectively.

\section{Lens pentagon identities and mirror symmetry}\label{sec:pent}

In this section we present the two integral identities and interpret them as supersymmetric dualities.

\subsection{Standard and sum-residue pentagon identities}

\paragraph{Corrected identity.}\label{sec:pent1} The identity obtained in \cite{Bag:2022kla} describes the mirror pair consisting of $\mathcal N=2$ supersymmetric electrodynamics with one flavor and the XYZ model. Its corrected form reads
\begin{multline}\label{eq:pent1}
\sum_{y=0}^{r-1}\int_{\varepsilon-i\infty}^{\varepsilon+i\infty} e^{\frac{2\pi iz}{\omega_1\omega_2r}\left(\frac{g_1+2g_2-\omega}{2}\right)+\frac{i\pi y}{r}(t_1+2t_2-r)}
\,\gr(z,y)\,\gr(g_1-z,t_1-y)\,\frac{dz}{ir\sqrt{\omega_1\omega_2}}\\
=e^{\frac{2\pi i}{\omega_1\omega_2r}\left(\frac{g_1}{2}\right)\left(\frac{g_1+2g_2-\omega}{2}\right)+\frac{i\pi}{r}\left(\frac{t_1}{2}\right)(t_1+2t_2-r)}
\,\gr(\omega-g_1-g_2,r-t_1-t_2)\,\gr(g_2,t_2)\,\gr(g_1,t_1),
\end{multline}
where $t_1,t_2\in\Z$ and
\[
0<\varepsilon<\Re g_1,\qquad \Re g_2>0,\qquad \Re(g_1+g_2)<\omega.
\]
Relative to the formula there, the coefficient of $z$ is $(g_1+2g_2-\omega)/2$, the discrete phase on the right-hand side contains $+t_1/2$, and the sum runs over $y=0,\ldots,r-1$ without a multiplicity weight. The complete summand is periodic in $y$ by (\ref{eq:grrefl}). The contour passes to the right of the pole at $z=0$.

By the reflection formula,
\[
\gr(g_1-z,t_1-y)=\frac{(-1)^{y-t_1}}{\gr(z+\omega-g_1,y-t_1)}.
\]
Thus (\ref{eq:pent1}) is a Fourier-type identity for a ratio of chiral blocks, including this discrete sign. It is related to the level-$N$ summation formula of \cite{Andersen:2014aoa}.\footnote{The version in \cite{Andersen:2016ugz} assumes odd $N$. The even-level case follows from the direct residue calculation, if one keeps the phases of the integer labels.} For $r=1$ the identity (\ref{eq:pent1}) reduces to the usual hyperbolic pentagon identity \cite{Bozkurt:2018xno,Bozkurt:2020gyy}.

\paragraph{Sum-residue identity.}\label{sec:pent2} The integral identity for the sum-residue block has the following form
\begin{multline}\label{eq:pent2}
\sum_{y=0}^{r-1}e^{\frac{2\pi i n y}{r}}\int_{\varepsilon-i\infty}^{\varepsilon+i\infty}
e^{\frac{2\pi iz}{\omega_1\omega_2r}\left(\frac{g_1+2g_2-\omega}{2}\right)}\,
\frac{\Gtr(z,y)}{\Gtr(z+\omega-g_1,y-d)}\,\frac{dz}{ir\sqrt{\omega_1\omega_2}}\\
=e^{\frac{2\pi i}{\omega_1\omega_2r}\left(\frac{g_1}{2}\right)\left(\frac{g_1+2g_2-\omega}{2}\right)}\;
\frac{\Gtr(\omega-g_1-g_2,n-d)}{\Gtr(\omega-g_1,-d)\,\Gtr(\omega-g_2,n-2)} ,
\end{multline}
where $n,d\in\Z_r$, and the contour and the parameters are as in (\ref{eq:pent1}). We prove this identity in appendix~\ref{app:proof}. There we write $\Gtr$ as a ratio of $q$-products and evaluate the two residue sums by the $q$-binomial theorem. This is the method of \cite{Dimofte:2014zga}, and (\ref{eq:pent2}) is the $p=-1$ case of the $L(k,p)$ pentagon identity proved there. In appendix~\ref{app:dim} we show that the two forms agree, including the constant.

The phase in (\ref{eq:Gtr}) is essential when $d\ne0$. For $d=0$ the reflection relation rewrites the integrand as $\gtr(z,y)\gtr(g_1-z,-y-2)$. On the right-hand side the corresponding product is
\[
C_n\,\gtr(\omega-g_1-g_2,n)\,\gtr(g_2,-n)\,\gtr(g_1,-2),
\]
where $C_0=1$ and $C_n=-e^{-2\pi in/r}$ for $1\le n<r$.

\subsection{Electrodynamics and the XYZ model on \texorpdfstring{$L(r,\pm1)_b$}{L(r,+-1)b}}\label{sec:dual}

Let $\varphi(y)=\frac{\pi}{2r}\big(\red{y}^2-(r-2)\red{y}\big)$, so that $\Gtr=e^{-i\varphi(y)}\gtr$. Using (\ref{eq:gtrrefl}) to move all functions to the numerator, one can rewrite (\ref{eq:pent2}) as
\begin{multline}\label{eq:dualform}
\sum_{y=0}^{r-1}e^{\frac{2\pi i}{r}ny+i(\varphi(y-d)-\varphi(y))}\int_{\varepsilon-i\infty}^{\varepsilon+i\infty}
e^{\frac{2\pi i z\lambda}{\omega_1\omega_2r}}\,\gtr(z,y)\,\gtr(g_1-z,d-2-y)\,\frac{dz}{ir\sqrt{\omega_1\omega_2}}\\
=e^{\frac{2\pi i}{\omega_1\omega_2r}\frac{g_1}{2}\lambda+i(\varphi(-d)+\varphi(n-2)-\varphi(n-d))}\ \gtr(g_1,d-2)\,\gtr(g_2,-n)\,\gtr(\omega-g_1-g_2,n-d),
\end{multline}
\begin{figure}[t]
\centering
\resizebox{0.92\linewidth}{!}{%
\begin{tikzpicture}[font=\small]
\node[circle,draw,very thick,minimum size=1.05cm] (G) at (0,0) {$U(1)$};
\node[draw,very thick,minimum size=0.8cm] (F) at (3.4,0) {$1$};
\draw[-{Stealth[length=5.5pt]},very thick] (G) to[bend left=30] node[above,font=\footnotesize] {$Q:\ (z,\,y)$} (F);
\draw[-{Stealth[length=5.5pt]},very thick] (F) to[bend left=30] node[below,font=\footnotesize] {$\widetilde Q:\ (g_1-z,\,d-2-y)$} (G);
\node[font=\footnotesize,black] at (1.7,0) {FI $\lambda$};
\node at (1.7,-1.6) {\textbf{Theory A}: SQED};
\node at (5.1,0) {\Large$\Longleftrightarrow$};
\coordinate (c) at (8.9,0);
\coordinate (M) at ($(c)+(0,1.05)$); \coordinate (Vp) at ($(c)+(-1.9,-0.6)$); \coordinate (Vm) at ($(c)+(1.9,-0.6)$);
\draw[dashed,thick,black] (M) -- (Vp) -- (Vm) -- cycle;
\foreach \v in {M,Vp,Vm}{\node[circle,fill=black,inner sep=0pt,minimum size=6pt] at (\v) {};}
\node[above,font=\footnotesize] at (M) {$M:\ (g_1,\,d-2)$};
\node[below,font=\footnotesize] at (Vp) {$V_+:\ (g_2,\,-n)$};
\node[below,font=\footnotesize] at (Vm) {$V_-:\ (\omega-g_1-g_2,\,n-d)$};
\node[font=\footnotesize,black] at ($(c)+(0,-0.05)$) {$W=MV_+V_-$};
\node at ($(c)+(0,-1.6)$) {\textbf{Theory B}: XYZ};
\end{tikzpicture}}
\caption{The dual theories behind (\ref{eq:dualform}). Each chiral multiplet carries the pair $(z,y)$ of its continuous and discrete labels on $L(r,-1)_b$. The dashed triangle denotes the superpotential $W=MV_+V_-$. Its labels satisfy $\sum z=\omega$ and $\sum y=-2$. On $L(r,1)_b$ the same picture holds with $\sum y\equiv0$.}
\label{fig:duality}
\end{figure}
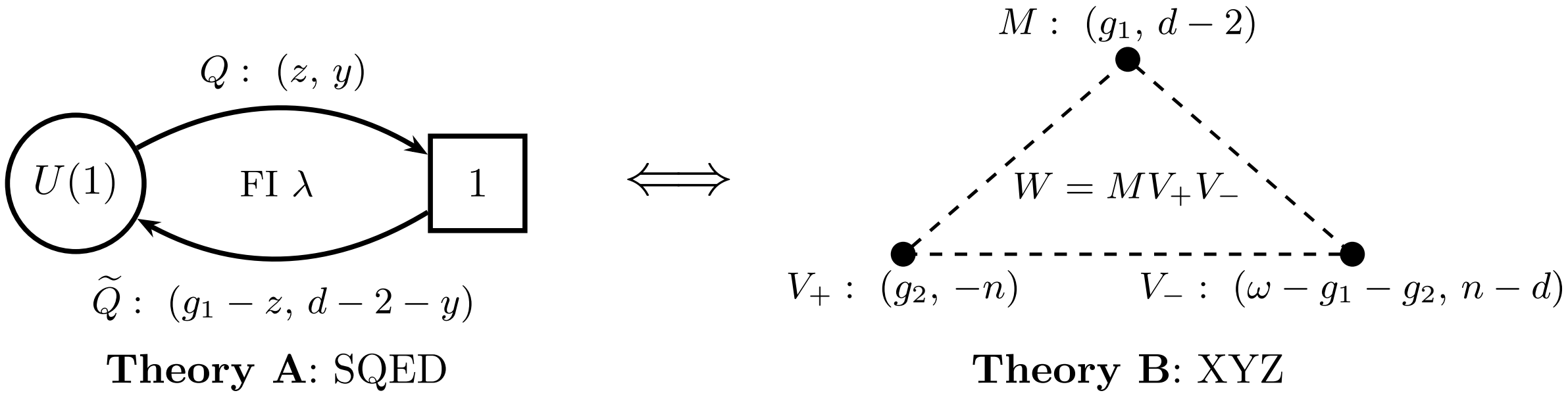
with $\lambda=\frac{g_1+2g_2-\omega}{2}$. This is the equality of the $L(r,-1)_b$ partition functions of the following dual theories, see figure~\ref{fig:duality}:
\begin{itemize}
\item \textbf{Theory A}: $\mathcal N=2$ electrodynamics with chiral multiplets $Q$ and $\widetilde Q$ of gauge charges $\pm1$ and labels $(z,y)$ and $(g_1-z,d-2-y)$. The pair $(g_1-\omega,d)$ describes the axial symmetry, and $\lambda$ is the Fayet-Iliopoulos parameter.
\item \textbf{Theory B}: the XYZ model with the meson $M=Q\widetilde Q$ and the monopoles $V_\pm$, with labels $(g_1,d-2)$, $(g_2,-n)$ and $(\omega-g_1-g_2,n-d)$, and the superpotential $W=MV_+V_-$.
\end{itemize}
The labels of $Q$ and $\widetilde Q$ add up to those of $M$. The superpotential satisfies (\ref{eq:Wrule}) with $q=-1$, i.e.\ $\sum z=\omega$ and $\sum y=-2$. The continuous Fayet-Iliopoulos parameter is $\lambda=\frac12(z_{V_+}-z_{V_-})$. For $0\le d,y\le r-1$ one has
\begin{equation}\label{eq:mixedphase}
e^{i(\varphi(y-d)-\varphi(y))}=e^{\frac{i\pi}{2r}d(d+r-2)}\,e^{-\frac{i\pi}{r}yd}\,\varepsilon_d(y),\qquad
\varepsilon_d(y)=\begin{cases}1,&y\ge d,\\(-1)^{y+d+1},&y<d.\end{cases}
\end{equation}
Up to $\varepsilon_d(y)$ and a constant, the discrete factor of the integrand is $e^{-\frac{2\pi i}{r}y\nu}$ with $\nu=\frac d2-n=\frac12(y_{V_+}-y_{V_-})$. Therefore the kernel is the mixed term (\ref{eq:mixed}) with $q^*=-1$ between the gauge variables $(z,y)$ and the topological variables $(\lambda,\nu)$. The factor $e^{-\frac{i\pi}{r}yd}$ is a half-integer mixed Chern-Simons term between the gauge and axial symmetries. The sign $\varepsilon_d(y)$ depends on $y$ because the $U(1)$ flavor symmetry of $Q$ and $\widetilde Q$ is gauged in theory A. The label $y$ is then the holonomy of the gauge field, which is summed over, and the label $y-d$ of $\widetilde Q$ enters the phase only through its residue $\red{y-d}$ modulo $r$. For $y<d$ this residue is $y-d+r$, and the shift by $r$ produces the sign.

In the same way, (\ref{eq:pent1}) is the equality of the partition functions of the same dual theories on the standard background $L(r,1)_b$. In this case the superpotential condition is $\sum y\equiv0$, and the kernel is (\ref{eq:mixed}) with $q^*=1$.

\section{Five-term relations for lens quantum dilogarithms}\label{sec:five}

In this section we write the two blocks on the line $z=\frac Q2+ix$ as lens quantum dilogarithms and derive the corresponding five-term relations from the pentagon identities. The main result is the five-term relation (\ref{eq:five2}) for the kernel of Alexandrov and Pioline \cite{Alexandrov:2015xir} with its exact scalar.

\subsection{Lens quantum dilogarithms}

On the line $z=Q/2+ix$ the two blocks are products of $r$ quantum dilogarithms. This follows from (\ref{eq:Phib}), (\ref{eq:mult}), (\ref{eq:gtr}) and the homogeneity of $\ga$. We define
\begin{align}
\Phi_{b,r}(x,m)&=\prod_{a=0}^{r-1}\Phi_b\!\left(\frac{x+i\left[\frac{(r-1)Q}{2}-ab-\red{a-m}\,b^{-1}\right]}{r}\right),\label{eq:Phibr}\\
\Pt(x,l)&=\prod_{a=0}^{r-1}\Phi_b\!\left(\frac{x+i\left[\frac{(r-1)Q}{2}-ab-\red{l-1-a}\,b^{-1}\right]}{r}\right).\label{eq:Phitbr}
\end{align}
Both functions are periodic in the discrete variable, tend to $1$ as $x\to-\infty$, and reduce to $\Phi_b(x)$ for $r=1$. For
$\mathrm{Im}\,b^2>0$ they have the following product forms:
\begin{align}
\Phi_{b,r}(x,m)&=\frac{\big(e^{\frac{i\pi}{r}(b^2+1)}\,e^{\frac{2\pi}{r}(bx+im)};\,e^{\frac{2\pi i}{r}(b^2+1)}\big)_\infty}
{\big(e^{-\frac{i\pi}{r}(b^{-2}+1)}\,e^{\frac{2\pi}{r}(b^{-1}x-im)};\,e^{-\frac{2\pi i}{r}(b^{-2}+1)}\big)_\infty},\label{eq:Pl-qp}\\
\Pt(x,l)&=\frac{\big(e^{\frac{i\pi}{r}(b^2-1)}\,e^{\frac{2\pi}{r}(bx-il)};\,e^{\frac{2\pi i}{r}(b^2-1)}\big)_\infty}
{\big(e^{-\frac{i\pi}{r}(b^{-2}-1)}\,e^{\frac{2\pi}{r}(b^{-1}x-il)};\,e^{-\frac{2\pi i}{r}(b^{-2}-1)}\big)_\infty}.\label{eq:Pt-qp}
\end{align}
For $r=1$ these expressions reduce to Faddeev's formula \cite{Faddeev:1995nb,Faddeev:2000if}
\begin{equation}
\Phi_b(x)=\frac{(-qe^{2\pi bx};q^2)_\infty}{(-\tilde qe^{2\pi b^{-1}x};\tilde q^2)_\infty},\qquad q=e^{i\pi b^2},\quad \tilde q=e^{-i\pi b^{-2}}.
\end{equation}

The shift relations of $\Phi_b$ show that the kernel $A^{(r)}_{b^2}$ of \cite{Alexandrov:2015xir} is
\begin{equation}\label{eq:APkernel}
\big(A^{(r)}_{b^2}(t,l)\big)^{-1}=\Pt(rt/b,l).
\end{equation}
Therefore (\ref{eq:Pt-qp}) gives a two-product expression for this kernel. The two functions involve the nomes
\begin{equation}\label{eq:q}
(q_+,\widetilde q_+)=\left(e^{\frac{2\pi i}{r}(b^2+1)},e^{-\frac{2\pi i}{r}(b^{-2}+1)}\right),\qquad
(q_-,\widetilde q_-)=\left(e^{\frac{2\pi i}{r}(b^2-1)},e^{-\frac{2\pi i}{r}(b^{-2}-1)}\right).
\end{equation}
Both nomes in each pair have modulus less than one for $\Im b^2>0$.

\subsection{The Alexandrov-Pioline relation and its scalar}

On the Hilbert space $\mathcal H_r=L^2(\R)\otimes\C^r$ with the usual scalar product we define the Fourier transforms
\begin{equation}\label{eq:Fpm}
(\mathcal F_\pm f)(x,m)=\frac1r\sum_{m'=0}^{r-1}\int_{-\infty}^{\infty}dx'\,e^{-\frac{2\pi i}{r}(xx'\pm mm')}\,f(x',m').
\end{equation}
These transforms are unitary and satisfy $\mathcal F_\pm^2f(x,m)=f(-x,-m)$. The functions (\ref{eq:Phibr}) and (\ref{eq:Phitbr}) act as multiplication operators.

For $b>0$ the operator $K=\mathcal F_+\Pt$ satisfies the following five-term relation
\begin{equation}\label{eq:five2}
K^5=\alpha_r(b)\,I,\qquad \alpha_r(b)=i\,e^{\frac{i\pi r}{4}}\,e^{\frac{i\pi}{4r}(b-b^{-1})^2}.
\end{equation}
We derive this relation in appendix~\ref{app:five} by evaluating the kernels of $K^2$ and $K^{-3}$ with the help of (\ref{eq:pent2}).

We now compare this normalization with \cite{Alexandrov:2015xir}. Let $t_{\rm AP}=bx/r$, and let $\mathcal U$ be the unitary change of variable
\[
(\mathcal Uf)(x,l)=\sqrt{b/r}\,f(bx/r,l).
\]
Their operator, with the measure $dt'_{\rm AP}$ used there, obeys
\begin{equation}\label{eq:APnorm}
\mathcal UK_{\rm AP}\mathcal U^{-1}=bK,\qquad K_{\rm AP}^{\,5}=b^5\alpha_r(b)I.
\end{equation}
Thus (\ref{eq:five2}) gives the normalized form of their conjecture at positive level. The scalar of unit modulus belongs to $b^{-1}K_{\rm AP}$, or equivalently to the measure $dt'_{\rm AP}/b$. At $b=1$ it agrees with their result $i\,e^{i\pi r/4}$.

\paragraph{Negative level.}\label{sec:neg} Alexandrov and Pioline state their relation at $b=1$ for both signs of the level \cite{Alexandrov:2015xir}, while their deformed relation is written for positive level. The negative level follows from (\ref{eq:five2}) by complex conjugation.

For $b>0$ the quantum dilogarithm satisfies $\overline{\Phi_b(w)}=\Phi_b(\bar w)^{-1}$. Denote by $s_a(l)$ the imaginary shifts in (\ref{eq:Phitbr}). Replacing $a$ by $r-1-a$ and using $\red{m}+\red{-m-1}=r-1$, one finds $-s_a(l)=s_{r-1-a}(-l)$. Therefore, for real $x$,
\begin{equation}\label{eq:conj}
\overline{\Pt(x,l)}=\Pt(x,-l)^{-1}.
\end{equation}
Let $\mathcal C$ be the complex conjugation, $(\mathcal Cf)(x,l)=\overline{f(x,l)}$. It is antiunitary, and $\mathcal C\mathcal F_+\mathcal C=\overline{\mathcal F}_+$ is the transform with the kernel $\frac1re^{\frac{2\pi i}{r}(xx'+ll')}$. By (\ref{eq:conj}) we have
\[
\mathcal C K\mathcal C=K_-:=\overline{\mathcal F}_+\,\Pt^{\,-},\qquad \Pt^{\,-}(x,l)=\Pt(x,-l)^{-1}.
\]
Since $\mathcal C\alpha\mathcal C=\bar\alpha$, the relation (\ref{eq:five2}) gives
\begin{equation}\label{eq:five2neg}
K_-^5=\overline{\alpha_r(b)}\,I=-i\,e^{-\frac{i\pi r}{4}}e^{-\frac{i\pi}{4r}(b-b^{-1})^2}\,I .
\end{equation}
The operator $K_-$ is the natural deformation of the negative-level operator of \cite{Alexandrov:2015xir}. At level $k=-r$ their Fourier kernel $e^{-2\pi ill'/k}e^{-2\pi iktt'/\hbar}$ is the complex conjugate of the kernel at level $r$, and their kernel at $\hbar=1$ satisfies $A^{(-r)}(x,l)=A^{(r)}(x,-l)^{-1}$. At $b=1$ the relation (\ref{eq:five2neg}) reproduces their scalar $\mathrm{sign}(k)\,i\,e^{i\pi k/4}$ for $k=-r$. Together with (\ref{eq:five2}), the scalar for any non-zero level $k$ is
\begin{equation}\label{eq:alphak}
\alpha_k(b)=\mathrm{sign}(k)\,i\,e^{\frac{i\pi k}{4}}\,e^{\frac{i\pi}{4k}(b-b^{-1})^2}.
\end{equation}

\subsection{The standard five-term relation and the case \texorpdfstring{$r=2$}{r=2}}

In the same way, the identity (\ref{eq:pent1}) leads to the following lens five-term relation:\footnote{The computation is parallel to appendix~\ref{app:five}, and we do not reproduce it here.}
\begin{equation}\label{eq:five1}
\big(\mathcal F_-\,\Phi_{b,r}\big)^5=e^{\frac{i\pi}{4r}\left((b+b^{-1})^2-r^2\right)}\;I .
\end{equation}
Here the Fourier transform has the opposite discrete sign. For $r=1$ both formulas give $e^{i\pi(Q^2-1)/4}I$.

For $r=2$ one has $\mathcal F_+=\mathcal F_-=:F$ and $\widetilde\Phi_{b,2}(x,l)=\Phi_{b,2}(x,l+1)$. We introduce $Sf(x,l)=f(x,l+1)$ and $Df(x,l)=(-1)^lf(x,l)$. Then
\[
SFS=-DFD,\qquad S(F\widetilde\Phi_{b,2})S=-D(F\Phi_{b,2})D.
\]
Therefore the two fifth-power constants differ by a sign, in agreement with (\ref{eq:five1}) and (\ref{eq:five2}).

For $r\ge3$ the residue conditions and the nomes (\ref{eq:q}) distinguish the two kernels. This comparison is made at fixed $b$ and with fixed Fourier conventions.\footnote{This does not exclude other operator equivalences between the two kernels.} The two kernels are tetrahedron blocks on two different supersymmetric backgrounds, $L(r,1)$ and $L(r,-1)$.

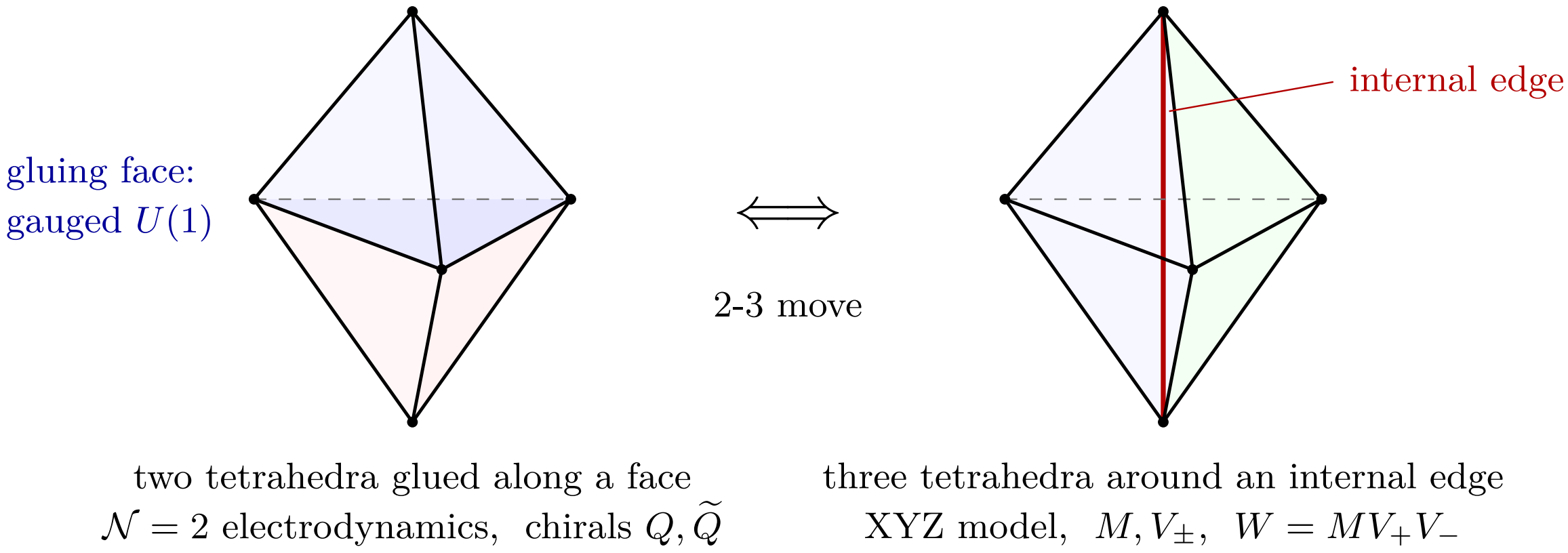
\begin{figure}[t]
\centering
\resizebox{0.9\linewidth}{!}{%
\begin{tikzpicture}[font=\footnotesize,line join=round]
\foreach \xs/\three in {0/0,6.4/1}{
\begin{scope}[xshift=\xs cm]
 \coordinate (T) at (0,1.75); \coordinate (B) at (0,-1.75);
 \coordinate (E1) at (-1.35,0.15); \coordinate (E2) at (1.35,0.15); \coordinate (E3) at (0.25,-0.45);
 \ifnum\three=0
  \fill[blue!12] (E1) -- (E2) -- (E3) -- cycle;
  \fill[blue!5,opacity=0.6] (T) -- (E1) -- (E3) -- cycle; \fill[blue!8,opacity=0.6] (T) -- (E3) -- (E2) -- cycle;
  \fill[red!5,opacity=0.6] (B) -- (E1) -- (E3) -- cycle; \fill[red!8,opacity=0.6] (B) -- (E3) -- (E2) -- cycle;
 \else
  \fill[blue!5,opacity=0.6] (T) -- (E1) -- (E3) -- cycle; \fill[green!8,opacity=0.6] (T) -- (E3) -- (E2) -- cycle;
  \fill[blue!5,opacity=0.6] (B) -- (E1) -- (E3) -- cycle; \fill[green!8,opacity=0.6] (B) -- (E3) -- (E2) -- cycle;
  \draw[very thick,red!70!black] (T) -- (B);
 \fi
 \draw[dashed,black!55] (E1) -- (E2);
 \draw[thick] (T) -- (E1) -- (B) -- (E2) -- cycle; \draw[thick] (T) -- (E3) -- (B); \draw[thick] (E1) -- (E3) -- (E2);
 \foreach \P in {T,B,E1,E2,E3}{\fill (\P) circle (1.3pt);}
\end{scope}}
\node at (3.2,0) {\Large$\Longleftrightarrow$};
\node[align=flush center] at (3.2,-0.75) {2-3 move};
\node[align=flush center] at (0,-2.45) {two tetrahedra glued along a face\\ $\mathcal N=2$ electrodynamics, \ chirals $Q,\widetilde Q$};
\node[align=flush center] at (6.4,-2.45) {three tetrahedra around an internal edge\\ XYZ model, \ $M,V_\pm$, \ $W=MV_+V_-$};
\node[blue!60!black,align=left,anchor=west] at (-3.6,0.15) {gluing face:\\ gauged $U(1)$};
\node[red!70!black,anchor=west] at (7.85,1.15) {internal edge}; \draw[red!70!black,thin] (7.85,1.15) -- (6.45,0.9);
\end{tikzpicture}}
\caption{The 2-3 move behind the pentagon identities. Each tetrahedron carries the partition function of the tetrahedron theory, i.e.\ $\Phi_{b,r}$ on $L(r,1)_b$ and $\Pt$ on $L(r,-1)_b$. Gluing two tetrahedra along a face gauges a $U(1)$ symmetry, which gives the sum and integral over $(z,y)$ with the mixed Chern-Simons kernel (\ref{eq:mixed}). The internal edge of the three tetrahedra imposes the superpotential $W=MV_+V_-$ and hence the condition (\ref{eq:Wrule}). The equality of the two sides is (\ref{eq:pent1}) on $L(r,1)_b$ and (\ref{eq:pent2}) on $L(r,-1)_b$ \cite{Dimofte:2014zga}.}
\label{fig:tetra}
\end{figure}

\paragraph{Tetrahedron theory.} By (\ref{eq:Phib}) and the homogeneity of $\ga$, the quantum dilogarithms of section~\ref{sec:five} are, up to Gaussian factors,
\begin{equation}\label{eq:tetprop}
\Phi_{b,r}(x,m)\ \propto\ \gr\big(\tfrac Q2+ix,\,m\big),\qquad
\Pt(x,l)\ \propto\ \gtr\big(\tfrac Q2+ix,\,l-1\big).
\end{equation}
They are the partition functions of a chiral multiplet of R-charge one, i.e.\ of the tetrahedron theory, on $L(r,1)_b$ and $L(r,-1)_b$, respectively. In each five-term relation the Fourier transform is the mixed term (\ref{eq:mixed}) of the same background, namely $\mathcal F_-$ for $\Phi_{b,r}$ and $\mathcal F_+$ for $\Pt$. The relations (\ref{eq:five1}) and (\ref{eq:five2}) are the 2-3 moves of the tetrahedron theory on the two backgrounds \cite{Dimofte:2014zga}, see figure~\ref{fig:tetra}, and the scalars are background contact terms. The identification of $\Pt$ with the tetrahedron partition function at $p=-1$ is discussed in appendix~\ref{app:dim}. For $r=2$ the generators (\ref{eq:Zp}) with $q=1$ and $q=-1$ coincide, and the two backgrounds differ only by the factor $(-1)^{\Delta_0}$ of the twist. This factor is absorbed in the holonomy and explains the relabeling $\widetilde\Phi_{b,2}(x,l)=\Phi_{b,2}(x,l+1)$ above.

\section{Volkov's pentagon and the quantum \texorpdfstring{$Y$}{Y}-system at level \texorpdfstring{$r$}{r}}\label{sec:volkov}

Volkov observed that the pentagon relation for the quantum dilogarithm can be written as a relation between the five solutions of the quantum $Y$-system of type $A_2$ \cite{Volkov:2011vk}. In the classical limit this form becomes the five-term relation of the Rogers dilogarithm with the arguments $x_i$ and $1/x_i$ of the classical $Y$-system. Faddeev derived Volkov's relation for the modular quantum dilogarithm in the Hilbert space framework \cite{Faddeev:2011tah}. He showed that it is equivalent to the statement that the evolution operator, the product of the Fourier transform and the multiplication by $\Phi_b$, has a scalar fifth power. He also computed the scalar and recovered the Rogers identity from the stationary phase approximation of the kernel of the fifth power. In this section we repeat these steps for the operator $K=\mathcal F_+\Pt$ of section~\ref{sec:five}. All three ingredients have a natural level-$r$ version, and the constants match the scalar $\alpha_r(b)$ of (\ref{eq:five2}).

\subsection{Quantum \texorpdfstring{$Y$}{Y}-system on \texorpdfstring{$L^2(\R)\otimes\C^r$}{L2(R)xCr}}

Let us introduce the following operators on $\mathcal H_r=L^2(\R)\otimes\C^r$,
\begin{equation}\label{eq:UV}
(\mathsf Uf)(x,l)=e^{\frac{2\pi}{r}(bx-il)}f(x,l),\qquad (\mathsf Vf)(x,l)=f(x+ib,\,l+1),
\end{equation}
initially acting on Gaussian test functions and their translates. In deriving the recurrence below we use the algebra of meromorphic difference operators. A conjugation involving $\mathsf M$ or a reciprocal multiplier is interpreted in this algebra; an $L^2$ realization requires each successive factor to lie in the domain of the next. For example, at $b=r=1$ the reciprocal in (\ref{eq:MV}) has a pole at $x=0$, so a generic shifted Gaussian is outside its multiplication domain. The bounded operator identity (\ref{eq:five2}) is established separately in appendix~\ref{app:five}. They form a Weyl pair with the nome $q_-$ of (\ref{eq:q}),
\begin{equation}\label{eq:Weyl}
\mathsf V\mathsf U=q_-\,\mathsf U\mathsf V,\qquad q_-=e^{\frac{2\pi i}{r}(b^2-1)} .
\end{equation}
Here the continuous phase $e^{2\pi ib^2/r}$ comes from the shift of $x$ and the discrete phase $e^{-2\pi i/r}$ comes from the shift of $l$. The dual pair $\mathsf U_\star$, $\mathsf V_\star$ is obtained by $b\to b^{-1}$. It commutes with $\mathsf U$ and $\mathsf V$ and satisfies $\mathsf V_\star\mathsf U_\star=\widetilde q_-^{\,-1}\mathsf U_\star\mathsf V_\star$. At $b=1$ the two phases in (\ref{eq:Weyl}) cancel and the torus becomes commutative, as in section~\ref{sec:wc}.

The Fourier transform $\mathcal F_+$ of (\ref{eq:Fpm}) rotates the Weyl pair. Shifting the integration contour, one finds
\begin{equation}\label{eq:FUV}
\mathcal F_+\mathsf U\mathcal F_+^{-1}=\mathsf V,\qquad \mathcal F_+\mathsf V\mathcal F_+^{-1}=\mathsf U^{-1}.
\end{equation}
Both relations use the sign $q^*=-1$ of the discrete part of the kernel. Denote by $\mathsf M$ the multiplication by $\Pt(x,l)$. The first difference equation for $\Pt$, see (\ref{eq:Ptdiff}), states that $\Pt(x+ib,l+1)=\Pt(x,l)\big(1-q_-^{1/2}e^{\frac{2\pi}{r}(bx-il)}\big)^{-1}$. In operator form it reads
\begin{equation}\label{eq:MV}
\mathsf M^{-1}\mathsf V\mathsf M=\big(1-q_-^{1/2}\,\mathsf U\big)^{-1}\mathsf V .
\end{equation}

Now let $K=\mathcal F_+\mathsf M$ and define
\begin{equation}
\mathsf X_1=\mathsf U,\qquad \mathsf X_{i+1}=K^{-1}\mathsf X_iK .
\end{equation}
By (\ref{eq:FUV}) and (\ref{eq:MV}) one has $K^{-1}\mathsf VK=\mathsf M^{-1}\mathsf U\mathsf M=\mathsf U$, so that $\mathsf X_0=\mathsf V$, and
\[
\mathsf X_2=K^{-1}\mathsf UK=\mathsf M^{-1}\mathsf V^{-1}\mathsf M=\mathsf V^{-1}\big(1-q_-^{1/2}\mathsf U\big).
\]
Thus $\mathsf X_0\mathsf X_2=1-q_-^{1/2}\mathsf X_1$. Since $\mathsf X_1\mathsf X_0=\mathsf U\mathsf V=q_-^{-1}\mathsf V\mathsf U$, conjugating both relations by powers of $K$ gives the quantum $Y$-system
\begin{equation}\label{eq:qY}
\mathsf X_{i-1}\mathsf X_{i+1}=1-q_-^{1/2}\,\mathsf X_i,\qquad \mathsf X_{i+1}\mathsf X_i=q_-^{-1}\,\mathsf X_i\mathsf X_{i+1}.
\end{equation}
With $\mathsf Y_i=-\mathsf X_i$ this is the quantum $Y$-system of type $A_2$ in the form of \cite{Volkov:2011vk,Faddeev:2011tah}, $\mathsf Y_{i-1}\mathsf Y_{i+1}=1+q_-^{1/2}\mathsf Y_i$, with the level-$r$ nome $q_-$. The same computation with the second relation in (\ref{eq:Ptdiff}) gives the dual $Y$-system for $\mathsf X_{\star,i}=K^{-i+1}\mathsf U_\star K^{i-1}$ with $q_-^{1/2}$ replaced by $\widetilde q_-^{\,-1/2}$. The five-term relation (\ref{eq:five2}) implies $\mathsf X_{i+5}=\mathsf X_i$. In other words, $K$ is the evolution operator of the quantum $A_2$ system at level $r$, and its period five is the statement $K^5=\alpha_r(b)\,I$. The structure is shown in figure~\ref{fig:Ysys}.

\begin{figure}[t]
\centering
\resizebox{0.95\linewidth}{!}{%
\begin{tikzpicture}[font=\small]
\def\R{1.75}
\foreach \i/\ang in {1/90,2/18,3/-54,4/-126,5/162}{\node[circle,draw,thick,minimum size=0.95cm] (X\i) at (\ang:\R) {$\mathsf X_{\i}$};}
\foreach \i/\j in {1/2,2/3,3/4,4/5,5/1}{\draw[-{Stealth[length=5pt]},thick,black] (X\i) to[bend left=18] (X\j);}
\node[black,font=\footnotesize] at (0,0.05) {$K^{-1}(\cdot)K$};
\node[black,font=\footnotesize] at (0,-0.4) {$K^5=\alpha_r(b)$};
\begin{scope}[xshift=3.6cm,font=\footnotesize]
\node[anchor=west] at (0,1.2) {$\mathsf X_1=\mathsf U,\quad \mathsf X_0=\mathsf X_5=\mathsf V$};
\node[anchor=west] at (0,0.55) {$\mathsf X_{i-1}\mathsf X_{i+1}=1-q_-^{1/2}\mathsf X_i$};
\node[anchor=west] at (0,-0.1) {$\mathsf X_{i+1}\mathsf X_i=q_-^{-1}\,\mathsf X_i\mathsf X_{i+1}$};
\node[anchor=west] at (0,-0.75) {$\Pt(\mathsf X_1)\Pt(\mathsf X_2)=\Pt(\mathsf X_5^{-1})\Pt(\mathsf X_4^{-1})\Pt(\mathsf X_3^{-1})$};
\node[anchor=west,black] at (0,-1.4) {saddle equations, $b\to0$: \ $x_{i-1}x_{i+1}=1+x_i$};
\end{scope}
\end{tikzpicture}}
\caption{The quantum $Y$-system at level $r$. Conjugation by $K=\mathcal F_+\Pt$ moves $\mathsf X_i$ to $\mathsf X_{i+1}$, and the five-term relation (\ref{eq:five2}) closes the cycle. Volkov's form (\ref{eq:Volkov}) of the pentagon is a relation between the five vertices.}
\label{fig:Ysys}
\end{figure}

\subsection{Volkov's form of the pentagon}

The operator $\mathsf M$ is a function of the commuting pair $(\mathsf U,\mathsf U_\star)$. By (\ref{eq:Pt-qp}),
\[
\Pt(\mathsf U,\mathsf U_\star)=\frac{(q_-^{1/2}\mathsf U;q_-)_\infty}{(\widetilde q_-^{\,1/2}\mathsf U_\star;\widetilde q_-)_\infty},
\]
and the same function of the conjugated pair gives $\Pt(\mathsf X_i)=K^{-i+1}\mathsf MK^{i-1}$, where we write $\Pt(\mathsf X_i)$ for $\Pt(\mathsf X_i,\mathsf X_{\star,i})$. Since $\mathsf U^{-1}$ is the multiplication by $e^{\frac{2\pi}{r}(b(-x)-i(-l))}$, the operator $\widehat{\mathsf M}=\Pt(\mathsf U^{-1})$ is the multiplication by $\Pt(-x,-l)$, and $\Pt(\mathsf X_i^{-1})=K^{-i+1}\widehat{\mathsf M}K^{i-1}$. The level-$r$ version of Volkov's relation has the following form
\begin{equation}\label{eq:Volkov}
\Pt(\mathsf X_1)\,\Pt(\mathsf X_2)=\Pt(\mathsf X_5^{-1})\,\Pt(\mathsf X_4^{-1})\,\Pt(\mathsf X_3^{-1}).
\end{equation}
For $r=1$ it is the relation of \cite{Volkov:2011vk,Faddeev:2011tah}. In the classical limit the arguments $x_1,x_2$ on the left and $1/x_5,1/x_4,1/x_3$ on the right are exactly the arguments of the Rogers five-term relation written in terms of the $Y$-system.

We need two further facts. The first is the inversion formula. The quantum dilogarithm satisfies $\Phi_b(w)\Phi_b(-w)=e^{i\pi w^2}e^{\frac{i\pi}{12}(b^2+b^{-2})}$. Applying this to each factor of (\ref{eq:Phitbr}), one finds
\begin{equation}\label{eq:Ptinv}
\Pt(x,l)\,\Pt(-x,-l)=c_r(b)\,\mathcal E(x,l),\qquad
\mathcal E(x,l)=e^{\frac{i\pi}{r}x^2}\,e^{\frac{i\pi}{r}\left(L^2-(r-2)L\right)},\quad L=\red{l-1},
\end{equation}
with the constant
\begin{equation}\label{eq:cr}
c_r(b)=\exp\Big[\frac{i\pi}{12r}\Big((b-b^{-1})^2+2r^2-12r+12\Big)\Big].
\end{equation}
Here the imaginary shifts in (\ref{eq:Phitbr}) add up to zero, so there is no term linear in $x$, and the dependence on $l$ comes from the sum $\sum_a a\red{l-1-a}$, which is quadratic in $L$.\footnote{The discrete Gaussian in (\ref{eq:Ptinv}) is the inverse square of the phase of (\ref{eq:Gtr}) with $y=l-1$.} The second fact is the level-$r$ version of the relation $(TS)^3=S^2$ in the Weil representation. Let $\mathcal P f(x,l)=f(-x,-l)$, so that $\mathcal F_+^2=\mathcal P$. The continuous part of $\mathcal E\mathcal F_+$ is a rescaling of $e^{i\pi x^2}\mathcal F$, and the discrete part is an $r\times r$ matrix. One finds
\begin{equation}\label{eq:Weil}
(\mathcal E\mathcal F_+)^3=\lambda_r\,\mathcal P,\qquad \lambda_r=e^{i\pi\left(\frac32-\frac r4-\frac3r\right)},
\end{equation}
where the continuous part contributes $e^{i\pi/4}$ as for $r=1$ \cite{Faddeev:2011tah}, and the discrete part is a Gauss sum.
Indeed, put $d_l=\exp[i\pi(l^2/r-l)]$ and $F_{lm}=r^{-1/2}\zeta^{-lm}$. The discrete part of $\mathcal E$ is $e^{i\pi(r-1)/r}D$ with $D=\mathrm{diag}(d_l)$. The identity $d_{l+m}=d_l d_m\zeta^{lm}$ and a finite Fourier sum give $(DF)^3=G_r P_d$, where $P_d$ is discrete parity and $G_r=r^{-1/2}\sum_{l=0}^{r-1}d_l$. To evaluate $G_r$, apply Poisson summation to $e^{-\pi(\epsilon-i/r)t^2-i\pi t}$, $\epsilon>0$. Grouping the original integer sum modulo $r$ gives $G_r/\sqrt{r\epsilon}$ to leading order. On the dual side the prefactor tends to $\sqrt r\,e^{i\pi/4}$ and the phase $e^{-i\pi r(n+1/2)^2}=e^{-i\pi r/4}$ is independent of $n$. The remaining Gaussian sum is asymptotic to $1/(r\sqrt\epsilon)$, giving $G_r=e^{i\pi(1-r)/4}$. Multiplying by the cube of the constant discrete phase and by the continuous factor gives (\ref{eq:Weil}) for every $r$.

We now derive (\ref{eq:Volkov}). By definition its left-hand side is $\mathsf MK^{-1}\mathsf MK=\mathcal F_+^{-1}\mathsf MK$, and its right-hand side is $K^{-4}\widehat{\mathsf M}K\widehat{\mathsf M}K\widehat{\mathsf M}K^2$. By (\ref{eq:Ptinv}) one has $\widehat{\mathsf M}=c_r\,\mathcal E\mathsf M^{-1}$, hence $K\widehat{\mathsf M}=c_r\mathcal F_+\mathcal E$. Multiplying (\ref{eq:Volkov}) by $K^4$ from the left and using $K^4=\alpha_r(b)K^{-1}=\alpha_r(b)\mathsf M^{-1}\mathcal F_+^{-1}$, one finds that (\ref{eq:Volkov}) is equivalent to
\[
\alpha_r(b)\,\mathcal F_+^{-2}=c_r(b)^3\,(\mathcal E\mathcal F_+)^3 .
\]
By (\ref{eq:Weil}) and $\mathcal F_+^{-2}=\mathcal P$ this is the scalar identity
\begin{equation}\label{eq:alphacheck}
\alpha_r(b)=c_r(b)^3\,\lambda_r .
\end{equation}
This identity holds, since $c_r^3=e^{\frac{i\pi}{4r}(b-b^{-1})^2}e^{i\pi(\frac r2-3+\frac3r)}$ and the product with $\lambda_r$ is $e^{\frac{i\pi}{4r}(b-b^{-1})^2}e^{i\pi(\frac r4-\frac32)}=\alpha_r(b)$. Thus Volkov's relation (\ref{eq:Volkov}) and the five-term relation (\ref{eq:five2}) are equivalent, and the three constants $\alpha_r$, $c_r$ and $\lambda_r$ are consistent.\footnote{For $r=1$ one recovers the relation $\alpha=3\beta+\pi/4$ between the phases of \cite{Faddeev:2011tah}.}

\subsection{Quasi-classical limit and the Rogers dilogarithm}

Finally, we consider the limit $b\to0$ with $p=2\pi bx$ fixed. Each factor of (\ref{eq:Phitbr}) has the asymptotics $\Phi_b(w)\approx\exp\big(\frac{1}{2\pi ib^2}\mathrm{Li}_2(-e^{2\pi bw})\big)$. The imaginary shifts in (\ref{eq:Phitbr}) contain the terms $-\red{l-1-a}/b$, so the arguments $e^{2\pi bw}$ of the $r$ factors are $e^{p/r}$ times all $r$-th roots of $-(-1)^r$. By the distribution relation $\sum_{k=0}^{r-1}\mathrm{Li}_2(\zeta^kz)=\frac1r\mathrm{Li}_2(z^r)$ one obtains
\begin{equation}\label{eq:Ptqc}
\Pt\Big(\frac{p}{2\pi b},l\Big)\approx\exp\Big(\frac{1}{2\pi ib^2r}\,\mathrm{Li}_2\big(-e^{p}\big)\Big),\qquad b\to0 .
\end{equation}
At this order the discrete label drops out. In the same variables the Fourier kernel is $e^{-\frac{2\pi i}{r}xx'}=\exp\big(\frac{1}{2\pi ib^2r}\,pp'\big)$. Therefore the kernel of $K^5$, written as in appendix~\ref{app:five}, has the leading exponent
\[
\frac{1}{2\pi ib^2r}\sum_{i=1}^5\Big(\mathrm{Li}_2\big(-e^{p_i}\big)+p_ip_{i+1}\Big),\qquad p_6=p_1 .
\]
This is the exponent of \cite{Faddeev:2011tah} divided by $r$. Using $\frac{d}{dp}\mathrm{Li}_2(-e^p)=-\log(1+e^p)$, the stationary phase equations become
\[
\log\big(1+e^{p_i}\big)=p_{i-1}+p_{i+1},
\]
i.e.\ the classical $Y$-system $x_{i-1}x_{i+1}=1+x_i$ for $x_i=e^{p_i}$. In these variables $\mathsf U^r=e^{2\pi bx}=e^p$. As $b\to0$ the Weyl phase $q_-$ tends to $e^{-2\pi i/r}$, so the $r$-th powers of $\mathsf U$ and $\mathsf V$ commute in the limit, and the classical recurrence describes the saddle variables. At the stationary point the exponent takes the value
\[
\frac{1}{2\pi ib^2r}\sum_{i=1}^5\Big(\mathrm{Li}_2(-x_i)+\frac12\log x_i\log(1+x_i)\Big)=\frac{1}{2\pi ib^2r}\Big(-\frac{\pi^2}{2}\Big)=\frac{i\pi}{4rb^2},
\]
where we used the five-term relation of the Rogers dilogarithm in the form used by Faddeev. This reproduces the leading factor $e^{\frac{i\pi}{4rb^2}}$ of $\alpha_r(b)=i\,e^{\frac{i\pi r}{4}}e^{-\frac{i\pi}{2r}}e^{\frac{i\pi b^2}{4r}}e^{\frac{i\pi}{4rb^2}}$. As in the case $r=1$, the Euler dilogarithm in (\ref{eq:Ptqc}) becomes the Rogers dilogarithm at the stationary point.

The remaining factors of $\alpha_r(b)$ are of order one. They come from the Gaussian integration around the stationary point and from the sums over the discrete labels, which enter at the next order of (\ref{eq:Ptqc}). We expect that this subleading order gives a cyclic quantum dilogarithm on $\C^r$ and a finite-dimensional pentagon, in analogy with the $\Z_{rN}$ models of the lens master solutions \cite{Kels:2017vbc}, but we do not pursue this here. At the elliptic level the corresponding order is computed in \cite{Cetin:2026ell}, where the discrete labels form a $\Z_r$ model on the classical background.

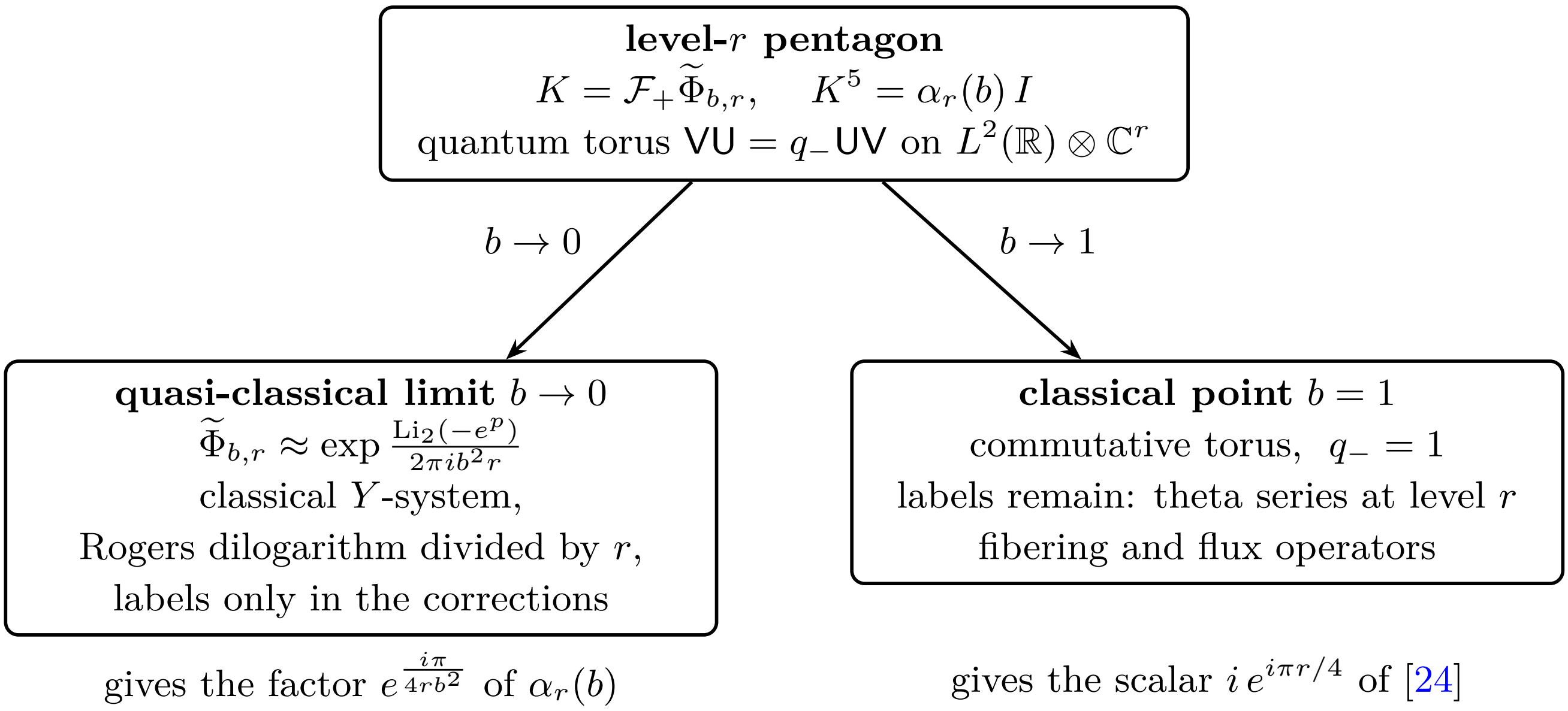
\begin{figure}[t]
\centering
\resizebox{\linewidth}{!}{%
\begin{tikzpicture}[font=\footnotesize,
  bx/.style={draw,rounded corners=3pt,thick,align=flush center,inner sep=4pt,text width=5.6cm},
  ar/.style={-{Stealth[length=5pt]},thick}]
\node[bx,text width=6.4cm] (K) at (0,0) {\textbf{level-$r$ pentagon}\\ $K=\mathcal F_+\Pt$, \quad $K^5=\alpha_r(b)\,I$\\ quantum torus $\mathsf V\mathsf U=q_-\mathsf U\mathsf V$ on $L^2(\R)\otimes\C^r$};
\node[bx,anchor=north] (Q) at (-3.5,-2.2) {\textbf{quasi-classical limit} $b\to0$\\ $\Pt\approx\exp\frac{\mathrm{Li}_2(-e^{p})}{2\pi ib^2r}$\\ classical $Y$-system,\\ Rogers dilogarithm divided by $r$,\\ labels only in the corrections};
\node[bx,anchor=north] (W) at (3.5,-2.2) {\textbf{classical point} $b=1$\\ commutative torus, \ $q_-=1$\\ labels remain: theta series at level $r$\\ fibering and flux operators};
\draw[ar] (K) -- node[above left]{$b\to0$} (Q);
\draw[ar] (K) -- node[above right]{$b\to1$} (W);
\path (Q.south) ++(0,-0.35) node {gives the factor $e^{\frac{i\pi}{4rb^2}}$ of $\alpha_r(b)$}; \path (Q.south -| W.south) ++(0,-0.35) node {gives the scalar $i\,e^{i\pi r/4}$ of \cite{Alexandrov:2015xir}};
\end{tikzpicture}}
\caption{Two classical limits of the level-$r$ pentagon. For $b\to0$ the discrete labels drop out in the leading order, and the classical action is the one of $r=1$ divided by $r$. At $b=1$ the quantum torus becomes commutative, but the discrete labels remain, and the five-term relation reduces to the relation proved in \cite{Alexandrov:2015xir}.}
\label{fig:climits}
\end{figure}

The level $r$ thus enters the quasi-classical limit in two ways. The classical action is the one of $r=1$ divided by $r$, and the discrete labels appear only in the corrections. This should be contrasted with the classical point $b=1$ of section~\ref{sec:wc}, where the quantum torus (\ref{eq:Weyl}) becomes commutative but the discrete labels remain, and the kernel becomes the product of the fibering and flux operators. The two limits are different classical limits of the same level-$r$ pentagon, see figure~\ref{fig:climits}.

\section{Wall-crossing and the supersymmetric pentagon}\label{sec:wc}

Alexandrov and Pioline arrived at the five-term relation (\ref{eq:five2}) from a different direction \cite{Alexandrov:2015xir}. Their starting point is the wall-crossing formula of Kontsevich and Soibelman \cite{Kontsevich:2008fj} for the $A_2$ Argyres-Douglas theory. In this section we review their construction and compare it with sections~\ref{sec:five} and \ref{sec:loc}. We start with level one, where all ingredients are standard, and then pass to level $r$.

\subsection{The \texorpdfstring{$A_2$}{A2} pentagon at level one}

Let us briefly recall the setting. We consider a four-dimensional $\mathcal N=2$ theory on its Coulomb branch. The electric and magnetic charges $\gamma$ form a lattice with an integer antisymmetric pairing $\langle\gamma,\gamma'\rangle$. A BPS state of charge $\gamma$ has the central charge $Z_\gamma\in\C$, which is linear in $\gamma$, and the mass $|Z_\gamma|$. The numbers of BPS states are locally constant on the Coulomb branch, but they jump across walls of marginal stability, where the phases of two central charges align.

The jumps are governed by the wall-crossing formula of Kontsevich and Soibelman \cite{Kontsevich:2008fj}. One associates to each charge a function $X_\gamma$ on a torus, with $X_\gamma X_{\gamma'}=\sigma(\gamma,\gamma')X_{\gamma+\gamma'}$ for a sign $\sigma$, and the transformation
\begin{equation}\label{eq:KSmap}
U_\gamma:\ X_{\gamma'}\ \mapsto\ X_{\gamma'}\,(1-X_\gamma)^{\langle\gamma,\gamma'\rangle}.
\end{equation}
The product of the $U_\gamma$ over all BPS states, ordered by the phase of $Z_\gamma$, is the same on both sides of a wall.\footnote{A physical derivation of this statement was given in \cite{Gaiotto:2010okc}.}

\begin{figure}[t]
\centering
\resizebox{0.85\linewidth}{!}{%
\begin{tikzpicture}[font=\small,>={Stealth[length=5.5pt]}]
\begin{scope}
\fill[blue!5] (0,0) -- (30:1.6) arc (30:140:1.6) -- cycle;
\draw[black!40] (-2.2,0) -- (2.2,0);
\draw[->,very thick,blue!70!black] (0,0) -- (30:1.9) node[right] {$Z_{\gamma_2}$};
\draw[->,very thick,blue!70!black] (0,0) -- (140:1.9) node[left] {$Z_{\gamma_1}$};
\fill (0,0) circle (1.3pt);
\node at (0,-0.6) {two BPS states};
\node[blue!70!black] at (0,-1.15) {\textbf{theory A}: $Q,\ \widetilde Q$};
\end{scope}
\draw[dashed,black!50,thick] (3.5,-1.5) -- (3.5,1.75);
\node[font=\footnotesize,black!60,fill=white,inner sep=1pt] at (3.5,0.25) {wall};
\draw[->,black!50] (2.9,2.15) -- node[above,font=\scriptsize]{crossing the wall} (4.1,2.15);
\begin{scope}[xshift=7cm]
\fill[red!5] (0,0) -- (30:1.6) arc (30:140:1.6) -- cycle;
\draw[black!40] (-2.2,0) -- (2.2,0);
\draw[->,very thick,red!70!black] (0,0) -- (30:1.9) node[right] {$Z_{\gamma_1}$};
\draw[->,very thick,red!70!black] (0,0) -- (85:1.9) node[above] {$Z_{\gamma_1+\gamma_2}$};
\draw[->,very thick,red!70!black] (0,0) -- (140:1.9) node[left] {$Z_{\gamma_2}$};
\fill (0,0) circle (1.3pt);
\node at (0,-0.6) {three BPS states};
\node[red!70!black] at (0,-1.15) {\textbf{theory B}: $M,\ V_+,\ V_-$};
\end{scope}
\end{tikzpicture}}
\caption{The two chambers of the $A_2$ Argyres-Douglas theory. The arrows are the central charges of the BPS states. Across the wall the phase order of $Z_{\gamma_1}$ and $Z_{\gamma_2}$ is reversed and the bound state $\gamma_1+\gamma_2$ appears. The wall-crossing formula (\ref{eq:KS}) equates the ordered products of $U_\gamma$ over the two sets of rays. After the reduction of \cite{Cecotti:2011iy} each BPS state gives a chiral multiplet, and the two chambers give the dual theories of figure~\ref{fig:duality}.}
\label{fig:chambers}
\end{figure}
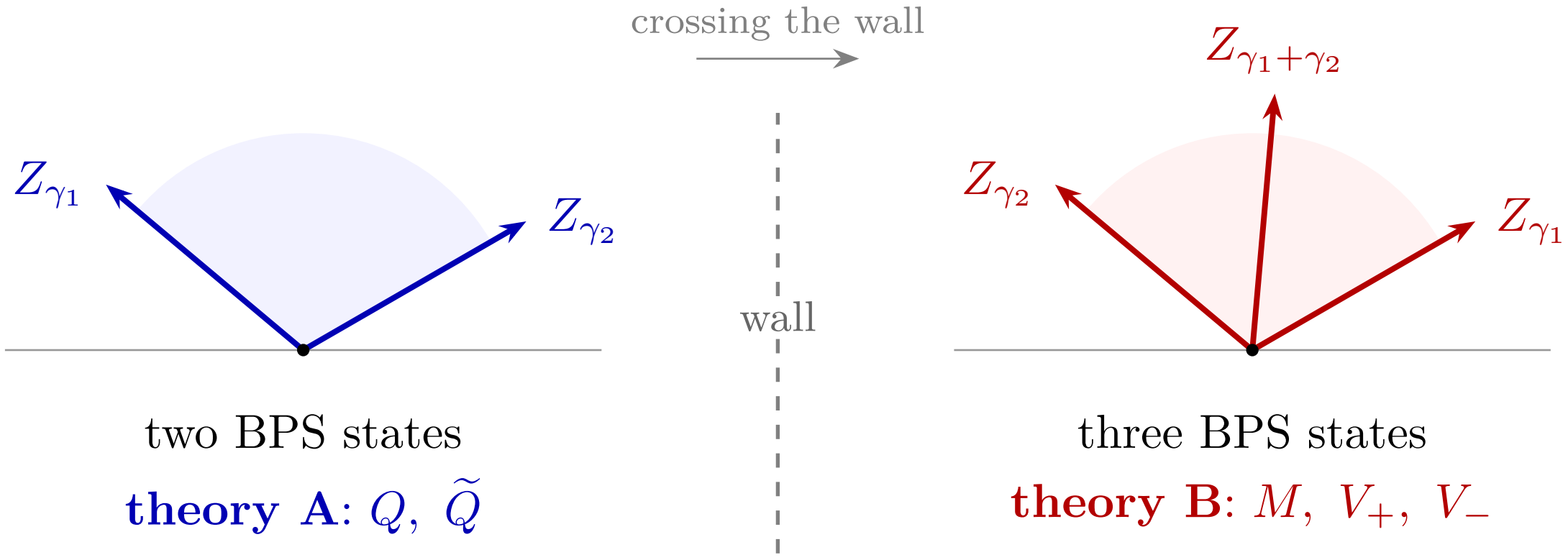

The simplest example is the $A_2$ Argyres-Douglas theory. Let $\gamma=(p,q)\in\Z^2$ with $\langle\gamma,\gamma'\rangle=qp'-q'p$. On one side of the wall there are two BPS states $\gamma_1,\gamma_2$ with $\langle\gamma_1,\gamma_2\rangle=1$. On the other side there are three states $\gamma_1,\gamma_1+\gamma_2,\gamma_2$, see figure~\ref{fig:chambers}. The wall-crossing formula is the pentagon\footnote{With $\gamma_1=(0,1)$, $\gamma_2=(1,0)$ and the products composed in the opposite order, it takes the form $U_{0,1}^{-1}U_{1,0}^{-1}U_{0,1}U_{1,1}U_{1,0}=1$ used in \cite{Alexandrov:2015xir}.}
\begin{equation}\label{eq:KS}
U_{\gamma_1}U_{\gamma_2}=U_{\gamma_2}\,U_{\gamma_1+\gamma_2}\,U_{\gamma_1}.
\end{equation}
Classically, (\ref{eq:KS}) is equivalent to the five-term relation of the Rogers dilogarithm. It reflects the periodicity of the $A_2$ $Y$-system. The recursion $X_{i-1}X_{i+1}=1-X_i$ with the initial values $X_1=u$ and $X_2=v$ gives
\begin{equation}\label{eq:Y5}
X_3=\frac{1-v}{u},\qquad X_4=\frac{u+v-1}{uv},\qquad X_5=\frac{1-u}{v},\qquad X_6=u,\qquad X_7=v,
\end{equation}
so the sequence has period five. Each step is a mutation, i.e.\ one of the transformations (\ref{eq:KSmap}) followed by a relabeling of the charges, and five steps return to the original chamber. The corresponding identity for the Rogers dilogarithm $L(x)=\mathrm{Li}_2(x)+\frac12\log x\log(1-x)$ is Abel's five-term relation
\begin{equation}\label{eq:Rogers5}
L(u)+L(v)=L(uv)+L\Big(\frac{u(1-v)}{1-uv}\Big)+L\Big(\frac{v(1-u)}{1-uv}\Big),\qquad 0<u,v<1 .
\end{equation}
In section~\ref{sec:volkov} the same five-term relation appears as the leading term of the level-$r$ pentagon in the quasi-classical limit, with the quantum $Y$-system (\ref{eq:qY}) as the quantization of (\ref{eq:Y5}).

\paragraph{Quantum dilogarithm.} When the angular momentum of the BPS states is taken into account, the torus is replaced by the quantum torus $\hat X_\gamma\hat X_{\gamma'}=\mathsf q^{\langle\gamma,\gamma'\rangle}\hat X_{\gamma'}\hat X_\gamma$ with $\mathsf q=e^{2\pi ib^2}$, and $U_\gamma$ becomes the conjugation by a quantum dilogarithm. Let $\hat x,\hat p$ be self-adjoint operators on $L^2(\R)$ with $[\hat p,\hat x]=\frac{1}{2\pi i}$, and let $\hat X_{(0,1)}=e^{2\pi b\hat x}$, $\hat X_{(1,0)}=e^{2\pi b\hat p}$. The quantum version of (\ref{eq:KS}) is the pentagon identity of Faddeev and Kashaev \cite{Faddeev:1993rs,Faddeev:2000if}
\begin{equation}\label{eq:FKpent}
\Phi_b(\hat p)\,\Phi_b(\hat x)=\Phi_b(\hat x)\,\Phi_b(\hat p+\hat x)\,\Phi_b(\hat p),
\end{equation}
in a suitable convention for $\Phi_b$.\footnote{For $q$-commuting variables such product formulas are closely related to the $q$-binomial theorem. Schlosser obtained a weight-dependent generalization of the binomial theorem for noncommuting variables \cite{Schlosser:2011nc}.} The function $\Phi_b$ implements the transformation (\ref{eq:KSmap}) on two tori at once, generated by $e^{2\pi b\hat x},e^{2\pi b\hat p}$ and by $e^{2\pi b^{-1}\hat x},e^{2\pi b^{-1}\hat p}$. These tori commute with each other and form the modular double of Faddeev \cite{Faddeev:1999fe}. In terms of Weyl-ordered generators the quantum torus reads $\hat X_\gamma\hat X_{\gamma'}=\mathsf q^{\frac12\langle\gamma,\gamma'\rangle}\hat X_{\gamma+\gamma'}$, and the conjugation by the quantum dilogarithm acts as the quantum version of (\ref{eq:KSmap}), in which the factor $(1-X_\gamma)^{\langle\gamma,\gamma'\rangle}$ is replaced by an ordered product of $\langle\gamma,\gamma'\rangle$ factors $(1-\mathsf q^{j-\frac12}\hat X_\gamma)$. At level $r$ the corresponding statement is (\ref{eq:MV}), in which the conjugation by $\Pt$ produces the factor $(1-q_-^{1/2}\mathsf U)^{-1}$ with the level-$r$ nome $q_-$.

The Fourier transform maps $\hat x$ to $\hat p$ and $\hat p$ to $-\hat x$. Therefore all factors in (\ref{eq:FKpent}) can be expressed through the multiplication operator $\Phi_b(\hat x)$, and the pentagon becomes the statement that $\mathcal F\Phi_b$ has a scalar fifth power \cite{Faddeev:2000if,Faddeev:2011tah}. In integral form this is the Fourier transform of a ratio of quantum dilogarithms, i.e.\ the case $r=1$ of (\ref{eq:pent1}) and (\ref{eq:pent2}). In gauge theory the same identity is the equality of the $S_b^3$ partition functions of electrodynamics with one flavor and the XYZ model \cite{Dimofte:2011ju}. In other words, at level one there is the chain of equivalences
\[
\text{wall-crossing for }A_2\ \Longleftrightarrow\ \text{pentagon (\ref{eq:FKpent})}\ \Longleftrightarrow\ (\mathcal F\Phi_b)^5\propto I\ \Longleftrightarrow\ Z^{S_b^3}_{\rm SQED}=Z^{S_b^3}_{\rm XYZ}.
\]
Below we extend this chain to level $r$.

\subsection{Theta series at level \texorpdfstring{$k$}{k} and the lens space \texorpdfstring{$L(r,-1)$}{L(r,-1)}}

Alexandrov and Pioline \cite{Alexandrov:2015xir} consider theta series of level $k$. Such theta series appear in the hypermultiplet moduli space of type II strings in the presence of $k$ five-brane instantons. Their Fourier modes are sections of the $k$-th power of a line bundle on a torus, i.e.\ functions $f(\xi,l)$ of a continuous variable $\xi$ and a discrete label $l\in\Z_k$. The Hilbert space is therefore $L^2(\R)\otimes\C^k$. In their physical picture, $k$ is the five-brane or NUT charge, $l$ is the D4-brane charge modulo $k$, and the deformation parameter $\hbar$ is conjugate to the angular momentum.

The torus generators are \cite{Alexandrov:2015xir}
\begin{equation}\label{eq:APX}
\hat X_\gamma=\sigma(\gamma)\,e^{-2\pi iq(\hat\xi+l/k)}\,e^{2\pi ip\hat{\tilde\xi}},\qquad [\hat\xi,\hat{\tilde\xi}]=\frac{i}{2\pi k},
\end{equation}
where $\sigma(\gamma)=(-1)^{qp}$ is a quadratic refinement and $e^{2\pi ip\hat{\tilde\xi}}$ acts by $f(\xi,l)\mapsto f(\xi+p/k,\,l-p)$. The shift by $l/k$ in the first exponential is essential. For $\hat X_{(0,1)}$ and $\hat X_{(1,0)}$ one has
\[
(\hat X_{(0,1)}f)(\xi,l)=e^{-2\pi i(\xi+l/k)}f(\xi,l),\qquad (\hat X_{(1,0)}f)(\xi,l)=f\big(\xi+\tfrac1k,l-1\big).
\]
Moving $\hat X_{(1,0)}$ through $\hat X_{(0,1)}$ shifts $\xi$ by $\frac1k$ and $l$ by $-1$, and the two phases $e^{-2\pi i/k}$ and $e^{2\pi i/k}$ cancel. Hence the operators (\ref{eq:APX}) commute, and they realize the classical torus of (\ref{eq:KSmap}) in a non-trivial representation. The transformation $U_{(0,1)}$ is then the multiplication by the kernel $A^{(k)}$, and the wall-crossing formula (\ref{eq:KS}) becomes an operator identity, which they proved for all $k\neq0$.

The deformation to $\hbar=b^2$ acts only on the continuous variable. In terms of $t=-i\xi$ the generators are \cite{Alexandrov:2015xir}
\[
\hat X=e^{2\pi(t-il/k)},\qquad \hat Y f(t,l)=f\big(t-\tfrac{i\hbar}{k},\,l-1\big),
\]
together with $\hat X_\star=e^{2\pi(t/\hbar-il/k)}$ and $\hat Y_\star f(t,l)=f(t-\frac ik,l-1)$. The same computation now gives the continuous phase $e^{2\pi i\hbar/k}$ and the discrete phase $e^{-2\pi i/k}$, and one finds
\begin{equation}\label{eq:APnome}
\hat X\hat Y=e^{\frac{2\pi i}{k}(\hbar-1)}\,\hat Y\hat X,\qquad \hat X_\star\hat Y_\star=e^{\frac{2\pi i}{k}(1-\hbar)/\hbar}\,\hat Y_\star\hat X_\star .
\end{equation}
For $\hbar=b^2$ and $k=r$ the two phases in this ordering are $q_-$ and $\widetilde q_-^{-1}$ of (\ref{eq:q}). On the lens space $L(r,q)$ the same computation gives the continuous phase $e^{2\pi ib^2/r}$ and the discrete phase $\zeta^{q}$, i.e.\ the nome $e^{\frac{2\pi i}{r}(b^2+q)}$ of section~\ref{sec:loc}. For $r\ge3$ the two phases cancel at $b=1$ only if $q=-1$. Thus the classical point $\hbar=1$ of the wall-crossing construction is the round lens space $L(r,-1)$. On the standard background the classical point is at $b^2=-1$. The situation is summarized in table~\ref{tab:nomes}. For $r=2$ one has $q_+=q_-$, and both $b^2=1$ and $b^2=-1$ are classical points of both backgrounds. This is consistent with the coincidence of the two lens blocks at $r=2$ in section~\ref{sec:five}. For $r\ge3$ the two backgrounds are distinguished already by their classical points.

\begin{table}[t]
\centering
\small
\renewcommand{\arraystretch}{1.3}
\begin{tabular}{@{}lll@{}}
\toprule
 & $L(r,1)_b$, standard block $\gr$ & $L(r,-1)_b$, sum-residue block $\gtr$\\
\midrule
continuous phase of $\mathsf V\mathsf U\mathsf V^{-1}\mathsf U^{-1}$ & $e^{2\pi ib^2/r}$ & $e^{2\pi ib^2/r}$\\
discrete phase & $\zeta=e^{2\pi i/r}$ & $\zeta^{-1}=e^{-2\pi i/r}$\\
nome & $q_+=e^{\frac{2\pi i}{r}(b^2+1)}$ & $q_-=e^{\frac{2\pi i}{r}(b^2-1)}$\\
classical point & $b^2=-1$ & $b^2=1$, round lens space\\
wall-crossing construction & level-$k$ quantum dilogarithm \cite{Andersen:2014aoa} & theta series of level $k$ \cite{Alexandrov:2015xir}\\
$r=2$ & \multicolumn{2}{c}{$q_+=q_-$, classical points $b^2=\pm1$ for both}\\
\bottomrule
\end{tabular}
\caption{The quantum tori of the two lens backgrounds and their classical points.}
\label{tab:nomes}
\end{table}

\paragraph{From BPS states to chiral multiplets.} The relation between the two sides of (\ref{eq:KS}) and three-dimensional dualities was explained in \cite{Cecotti:2011iy}. There a four-dimensional $\mathcal N=2$ theory is reduced to three dimensions along a flow of the central charges that preserves their phase order. Each four-dimensional BPS state gives a three-dimensional chiral multiplet, and the pairings $\langle\gamma,\gamma'\rangle$ give Chern-Simons couplings. Different chambers lead to dual three-dimensional theories. For the $A_2$ theory the chamber with two BPS states gives electrodynamics with one flavor, and the chamber with three BPS states gives the XYZ model, see figures~\ref{fig:chambers} and \ref{fig:duality}. In the language of \cite{Dimofte:2011ju}, $U_\gamma$ corresponds to the tetrahedron theory and (\ref{eq:KS}) is the 2-3 move. The partition function of the tetrahedron theory is $\Phi_b$ on $S_b^3$, $\Phi_{b,r}$ on $L(r,1)_b$, and $\Pt$ on $L(r,-1)_b$.

\subsection{Dictionary and uniqueness of the kernel}

The discussion above leads to the dictionary of table~\ref{tab:dict}. We now explain its entries one by one.
\begin{itemize}
\item \emph{Level and NUT charge.} In \cite{Alexandrov:2015xir} the level $k$ of the theta series is the five-brane or NUT charge. The theta series are sections of the $k$-th power of a line bundle on a torus, so the Hilbert space is $L^2(\R)\otimes\C^k$. On the lens space side, $L(r,-1)$ at $b=1$ is the circle bundle of degree $r$ over $S^2$, see section~\ref{sec:Amodel}, and the group $\Z_r$ has order $r$. The same Hilbert space $\mathcal H_r=L^2(\R)\otimes\C^r$ appears in section~\ref{sec:five}, with $\C^r$ spanned by the holonomies of the flat connections. This gives $k=r$. Alexandrov and Pioline suggested a relation to lens spaces through the 3d-3d correspondence, since a $k$-centered Taub-NUT space looks asymptotically like $\R\times L(k,1)$ \cite{Alexandrov:2015xir}. As manifolds $L(k,1)$ and $L(k,-1)$ differ only by orientation. Our results indicate that the relevant supersymmetric background is $L(r,-1)$ in the convention (\ref{eq:Zp}), i.e.\ the background with the R-symmetry twist.
\item \emph{Discrete label and holonomy.} The label $l\in\Z_k$ is the D4-brane charge modulo $k$. On the lens space the corresponding label is the holonomy of the flat connection. For a chiral multiplet on $L(r,-1)$ it is $y=\rho(m)-\Delta_0$, i.e.\ the holonomy shifted by the R-symmetry twist, see section~\ref{sec:blocks}. In the kernel the two labels differ by one, since $\Pt(x,l)\propto\gtr(\frac Q2+ix,l-1)$ by (\ref{eq:tetprop}). This shift comes from the R-charge one of the tetrahedron theory.
\item \emph{Deformation parameter and classical point.} The parameter $\hbar$ of \cite{Alexandrov:2015xir} is conjugate to the angular momentum of the BPS states. On the lens space it is the squashing, $\hbar=b^2$. By (\ref{eq:APnome}) the operators $\hat X$ and $\hat Y$ commute at $\hbar=1$. On the lens space side this is the round metric $b=1$, where the continuous phase $e^{2\pi ib^2/r}$ and the discrete phase $e^{-2\pi i/r}$ of the Weyl pair (\ref{eq:Weyl}) cancel. The cancellation requires $q=-1$ for $r\ge3$, see table~\ref{tab:nomes}.
\item \emph{Nomes and holomorphic variables.} For $\hbar=b^2$ and $k=r$ the two phases in (\ref{eq:APnome}) are $q_-$ and $\widetilde q_-^{\,-1}$ of (\ref{eq:q}). These are the nomes of the product form (\ref{eq:Pt-qp}) of the sum-residue block. With $t=bx/r$ the generators $\hat X$ and $\hat X_\star$ become
\[
\hat X=e^{\frac{2\pi}{r}(bx-il)},\qquad \hat X_\star=e^{\frac{2\pi}{r}(b^{-1}x-il)},
\]
which are the two variables of (\ref{eq:Pt-qp}). The discrete label enters both variables with the same sign. For the standard block (\ref{eq:Pl-qp}) it enters with opposite signs. This is the linking form of the lens space, $q^*=-1$ for $L(r,-1)$ and $q^*=1$ for $L(r,1)$.
\item \emph{Modular double.} As noted in \cite{Alexandrov:2015xir}, the pair (\ref{eq:APnome}) differs from the pair $(e^{2\pi ib^2},e^{2\pi ib^{-2}})$ of the standard modular double. In appendix~\ref{app:proof} the two nomes $q_-$ and $\widetilde q_-$ are related by the element $\left(\begin{smallmatrix}1&0\\ r&1\end{smallmatrix}\right)\in\Gamma_0(r)$, and this relation fixes the constant $\kappa_0$. Therefore the two quantum tori generated by $(\hat X,\hat Y)$ and $(\hat X_\star,\hat Y_\star)$ form the modular double of $L(r,-1)_b$.\footnote{A lens version of the hyperbolic modular double, whose intertwining operator gives a lens hyperbolic solution of the Yang-Baxter equation, was introduced in \cite{Bulbul:2025ryz}.}
\item \emph{Fourier transform and mixed Chern-Simons term.} The Fourier transform of \cite{Alexandrov:2015xir} has the kernel $e^{-2\pi i(ll'/k+ktt'/\hbar)}$. With $k=r$, $\hbar=b^2$ and $t=bx/r$ one has $ktt'/\hbar=xx'/r$, so the kernel becomes $e^{-\frac{2\pi i}{r}(xx'+ll')}$. This is $\mathcal F_+$ of (\ref{eq:Fpm}), i.e.\ the mixed Chern-Simons term (\ref{eq:mixed}) with $q^*=-1$. In gauge theory it couples the gauge variables $(z,y)$ to the topological variables $(\lambda,\nu)$, as in section~\ref{sec:dual}. The continuous and discrete parts enter with the same sign. On $L(r,1)$ they enter with opposite signs, which gives $\mathcal F_-$.
\item \emph{$T$-transformation and level-one Chern-Simons term.} The $T$-transformation of \cite{Alexandrov:2015xir} multiplies by $(-1)^le^{\pi i(kt^2+l^2/k)}$, where $\xi=it$. Up to the sign $(-1)^l$ and the overall normalization, this is the level-one Chern-Simons weight $\exp\big[-\frac{i\pi}{p}(\sigma^2-q^*m^2)\big]$ of section~\ref{sec:loc} with $q^*=-1$. Again the continuous and discrete parts enter with the same sign.
\item \emph{Kernel and tetrahedron block.} The transformation $U_{(0,1)}$ acts as the multiplication by the kernel $A^{(k)}_\hbar$. By (\ref{eq:APkernel}) its inverse is the sum-residue quantum dilogarithm $\Pt(rt/b,l)$, and by (\ref{eq:tetprop}) this is the partition function of the tetrahedron theory, a chiral multiplet of R-charge one, on $L(r,-1)_b$. The difference equations (\ref{eq:APdiff}) of the kernel are the relations (\ref{eq:Ptdiff}), i.e.\ the Ward identities of the two line operators $\hat X$ and $\hat X_\star$.
\item \emph{Pentagon and 2-3 move.} The wall-crossing formula (\ref{eq:KS}) at level $k$ is an operator identity on $\mathcal H_r$. In terms of $K=\mathcal F_+\Pt$ it becomes the statement $K^5\propto I$, i.e.\ the five-term relation (\ref{eq:five2}). By section~\ref{sec:five} this relation is equivalent to the pentagon identity (\ref{eq:pent2}), which is the equality of the partition functions of theory A and theory B on $L(r,-1)_b$, see (\ref{eq:dualform}). Geometrically it is the 2-3 move of the tetrahedron theory, see figure~\ref{fig:tetra}.
\item \emph{Chambers and chiral multiplets.} After the reduction of \cite{Cecotti:2011iy} each BPS state gives a chiral multiplet. The chamber with the two states $\gamma_1,\gamma_2$ gives the chiral multiplets $Q$ and $\widetilde Q$ of electrodynamics, and the chamber with the three states $\gamma_1,\gamma_1+\gamma_2,\gamma_2$ gives the fields $M$, $V_+$ and $V_-$ of the XYZ model, see figures~\ref{fig:chambers} and \ref{fig:duality}. It is natural to associate the bound state $\gamma_1+\gamma_2$ with the meson $M=Q\widetilde Q$, whose labels are the sums of the labels of $Q$ and $\widetilde Q$.
\item \emph{Classical kernel and A-model operators.} At $\hbar=1$ the kernel is $A^{(k)}=(1-e^{2\pi i(x+l/k)})^{-l}F_1^{\,k}$. In the three-dimensional A-model on the round lens space this is the $l$-th power of the flux operator times the $k$-th power of the fibering operator of a chiral multiplet, evaluated at the shifted variable $u=x+l/k$. This identification is discussed in section~\ref{sec:Amodel}.
\item \emph{Quadratic refinement.} The sign $\sigma(\gamma)=(-1)^{qp}$ in (\ref{eq:APX}) is a quadratic refinement of the pairing $\langle\gamma,\gamma'\rangle$. It produces the factor $(-1)^l$ in the $T$-transformation, which makes the Gaussian $e^{i\pi l^2/k}$ well defined on $\Z_k$ for odd $k$. On the lens space side the same issue appears in the diagonal discrete Chern-Simons term, which for odd level depends on the representative of $q^*$ modulo $2p$, see section~\ref{sec:loc}. We suggest that the two signs are related, but we do not derive this.
\item \emph{Scalar.} At $b=1$ the scalar of \cite{Alexandrov:2015xir} is $\mathrm{sign}(k)\,i\,e^{i\pi k/4}$, which is $\alpha_k(1)$ of (\ref{eq:alphak}). For $b\neq1$ the scalar is $\alpha_k(b)$, with the normalization of the measure explained in (\ref{eq:APnorm}). In gauge theory it is a background contact term. Its $b$-dependent part contains the factor $e^{\frac{i\pi}{4rb^2}}$, which comes from the Rogers dilogarithm in the quasi-classical limit, see section~\ref{sec:volkov}.
\item \emph{The other level-$r$ dilogarithm.} Alexandrov and Pioline \cite{Alexandrov:2015xir} remark that their function resembles the level-$k$ quantum dilogarithm of complex Chern-Simons theory \cite{Andersen:2014aoa}, except that the classical limit is at $b=\pm1$ rather than at $b^2=-1$. By (\ref{eq:APnome}) the latter belongs to the standard background $L(r,1)$, whose classical point is $b^2=-1$, see table~\ref{tab:nomes}.\footnote{In the same spirit, the weights of the generalized Faddeev-Volkov model built from the non-compact quantum dilogarithm on $\R\times\Z/N\Z$ agree, up to a constant, with the lens weights of \cite{Bozkurt:2020gyy}, which are built from $\gr$ \cite{Dede:2022ofo}.}
\end{itemize}

\begin{table}[t]
\centering
\small
\renewcommand{\arraystretch}{1.25}
\begin{tabular}{@{}ll@{}}
\toprule
wall-crossing \cite{Alexandrov:2015xir} & lens space $L(r,-1)_b$, sections~\ref{sec:loc} and \ref{sec:wc}\\
\midrule
level $k$ of the theta series, NUT charge & order $r$ of $\Z_r$, degree of the circle bundle\\
$l\in\Z_k$ & holonomy label $y$\\
$\hbar$ & $b^2$\\
classical point $\hbar=1$ & round lens space, $b=1$\\
nomes $e^{2\pi i(\hbar-1)/k}$, $e^{2\pi i(1-\hbar)/(k\hbar)}$ & $q_-$, $\widetilde q_-^{-1}$\\
$\hat X=e^{2\pi(t-il/k)}$, $\hat X_\star=e^{2\pi(t/\hbar-il/k)}$ & $e^{\frac{2\pi}{r}(bx-il)}$, $e^{\frac{2\pi}{r}(b^{-1}x-il)}$\\
Fourier kernel $e^{-2\pi ill'/k}e^{-2\pi iktt'/\hbar}$ & mixed Chern-Simons term with $q^*=-1$, $\mathcal F_+$\\
$T$-transformation $(-1)^le^{\pi i(kt^2+l^2/k)}$ & level-one Chern-Simons term with $q^*=-1$\\
$U_{(0,1)}=A^{(k)}_\hbar$ & tetrahedron block $\Pt^{-1}$\\
pentagon (\ref{eq:KS}) for $A_2$ & 2-3 move, theory A $=$ theory B\\
chambers with two and three BPS states & two and three chiral multiplets\\
$A^{(k)}=(1-e^{2\pi i(x+l/k)})^{-l}F_1^{\,k}$ at $\hbar=1$ & flux and fibering operators, $\Pi^{\,l}\mathcal F^{\,k}$\\
quadratic refinement $\sigma(\gamma)$ & signs of discrete Chern-Simons terms\\
scalar $\mathrm{sign}(k)\,i\,e^{i\pi k/4}$ & $\alpha_r(1)$\\
\bottomrule
\end{tabular}
\caption{Dictionary between the wall-crossing construction of \cite{Alexandrov:2015xir} and the lens space $L(r,-1)_b$. The second-to-last line is a suggestion, not a derivation.}
\label{tab:dict}
\end{table}

\paragraph{Uniqueness of the kernel.} The two kernels satisfy the same pair of difference equations, which determine the kernel up to a constant for real $b>0$ with $b^2$ irrational. The kernel of Alexandrov and Pioline satisfies \cite{Alexandrov:2015xir}
\begin{equation}\label{eq:APdiff}
\begin{aligned}
A^{(r)}_{b^2}(t,l)&=\Big(1-e^{2\pi\left(t-\frac{il}{r}-\frac{i(b^2-1)}{2r}\right)}\Big)\,A^{(r)}_{b^2}\big(t-\tfrac{ib^2}{r},\,l-1\big)\\
&=\Big(1-e^{\frac{2\pi}{b^2}\left(t-\frac{ib^2l}{r}+\frac{i(b^2-1)}{2r}\right)}\Big)\,A^{(r)}_{b^2}\big(t-\tfrac{i}{r},\,l-1\big).
\end{aligned}
\end{equation}
These relations mean that conjugation by $A^{(r)}_{b^2}$ implements the Kontsevich-Soibelman transformation \cite{Kontsevich:2008fj} on both quantum tori generated by $\hat X,\hat Y$ and $\hat X_\star,\hat Y_\star$. On the other hand, the difference equations (\ref{eq:gprop}), or the product form (\ref{eq:Pt-qp}), give
\begin{equation}\label{eq:Ptdiff}
\Pt(x+ib,\,l+1)=\frac{\Pt(x,l)}{1-q_-^{1/2}\,e^{\frac{2\pi}{r}(bx-il)}},\qquad
\Pt(x+ib^{-1},\,l+1)=\frac{\Pt(x,l)}{1-\widetilde q_-^{\,-1/2}\,e^{\frac{2\pi}{r}(b^{-1}x-il)}} .
\end{equation}
With $t=bx/r$ these are exactly the relations (\ref{eq:APdiff}) for $1/\Pt$. In the gauge theory they are the Ward identities of the two supersymmetric line operators $e^{\frac{2\pi}{r}(bx-il)}$ and $e^{\frac{2\pi}{r}(b^{-1}x-il)}$ of section~\ref{sec:loc}.

Fix $b>0$ with $b^2$ irrational. Let $h(x,l)$ be meromorphic in $x$ with $h(x+ib,l+1)=h(x,l)=h(x+ib^{-1},l+1)$. Then $h$ has the periods $i(b-b^{-1})$ and $irb$ in $x$. For $b^2\notin\mathbb Q$ these periods generate a dense subgroup of $i\R$, so $h$ is constant along vertical lines, hence independent of $x$, and then also of $l$. Therefore $A^{(r)}_{b^2}(t,l)^{-1}=c\,\Pt(rt/b,l)$ for every such $b$. Both sides tend to one as $t\to-\infty$, fixing $c=1$.\footnote{At rational $b^2$ the periods are commensurate and periodic multipliers are possible.} Continuity in $b$ extends the equality of the two normalized families in (\ref{eq:APkernel}) to every $b>0$. Since the operator $U_{(0,1)}$ commutes with $\hat X$, it is a multiplication operator, and the same argument shows that it is the inverse of the tetrahedron block up to a constant.

The structure of (\ref{eq:Ptdiff}) singles out the background. Both equations shift the discrete label in the same direction. For the standard block the corresponding equations read $\Phi_{b,r}(x+ib,m+1)\propto\Phi_{b,r}(x,m)$ and $\Phi_{b,r}(x+ib^{-1},m-1)\propto\Phi_{b,r}(x,m)$, with opposite shifts. This is the sign $q^*=-1$ of section~\ref{sec:loc}. In the wall-crossing construction this sign is forced by the requirement that the quantum torus becomes commutative at $\hbar=1$. In the gauge theory it is the linking form of $L(r,-1)$. Once the kernel is fixed, the pentagon (\ref{eq:KS}) is the same operator identity on both sides up to a scalar. The scalar is supplied by the integral identity (\ref{eq:pent2}).

\subsection{Round lens space and the three-dimensional A-model}\label{sec:Amodel}

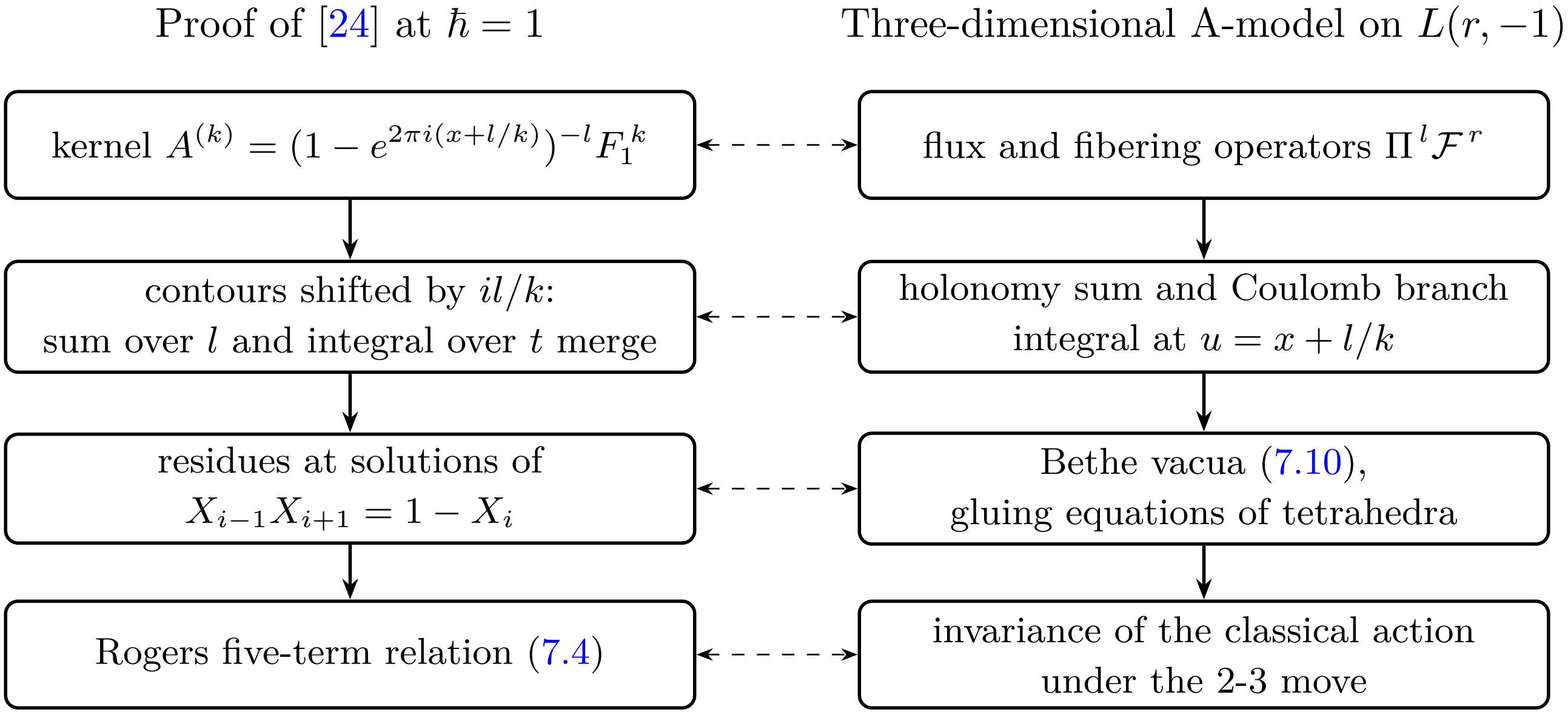
\begin{figure}[t]
\centering
\resizebox{\linewidth}{!}{%
\begin{tikzpicture}[font=\footnotesize,
  bx/.style={draw,rounded corners=3pt,thick,align=flush center,inner sep=3pt,text width=5.6cm,minimum height=0.9cm},
  ar/.style={-{Stealth[length=5pt]},thick},cr/.style={{Stealth[length=4pt]}-{Stealth[length=4pt]},dashed,black}]
\node[font=\small] at (-3.6,1.0) {Proof of \cite{Alexandrov:2015xir} at $\hbar=1$};
\node[font=\small] at (3.6,1.0) {Three-dimensional A-model on $L(r,-1)$};
\node[bx] (a1) at (-3.6,0) {kernel $A^{(k)}=(1-e^{2\pi i(x+l/k)})^{-l}F_1^{\,k}$};
\node[bx] (a2) at (-3.6,-1.45) {contours shifted by $il/k$:\\ sum over $l$ and integral over $t$ merge};
\node[bx] (a3) at (-3.6,-2.9) {residues at solutions of\\ $X_{i-1}X_{i+1}=1-X_i$};
\node[bx] (a4) at (-3.6,-4.3) {Rogers five-term relation (\ref{eq:Rogers5})};
\node[bx] (b1) at (3.6,0) {flux and fibering operators $\Pi^{\,l}\mathcal F^{\,r}$};
\node[bx] (b2) at (3.6,-1.45) {holonomy sum and Coulomb branch\\ integral at $u=x+l/k$};
\node[bx] (b3) at (3.6,-2.9) {Bethe vacua (\ref{eq:Bethe}),\\ gluing equations of tetrahedra};
\node[bx] (b4) at (3.6,-4.3) {invariance of the classical action\\ under the 2-3 move};
\foreach \i/\j in {1/2,2/3,3/4}{\draw[ar] (a\i) -- (a\j); \draw[ar] (b\i) -- (b\j);}
\foreach \i in {1,2,3,4}{\draw[cr] (a\i) -- (b\i);}
\end{tikzpicture}}
\caption{The steps of the proof of Alexandrov and Pioline \cite{Alexandrov:2015xir} at $\hbar=1$ and their expected counterparts in the three-dimensional A-model on the round lens space $L(r,-1)$. The first line is the identification of the kernel with the flux and fibering operators. The other lines are expectations.}
\label{fig:Amodel}
\end{figure}

We expect that the proof of \cite{Alexandrov:2015xir} at $\hbar=1$ has a natural interpretation in gauge theory. We first recall the relevant facts about the three-dimensional A-model \cite{Closset:2017zgf}. A three-dimensional $\mathcal N=2$ theory on $\Sigma_g\times S^1$, or on a circle bundle over $\Sigma_g$, can be reduced to a two-dimensional theory on $\Sigma_g$ with the twisted superpotential $\mathcal W(u)$. Its vacua are the Bethe vacua $\hat u$, i.e.\ the solutions of the Bethe equations
\begin{equation}\label{eq:Bethe}
\Pi(\hat u)=\exp\Big(2\pi i\,\frac{\partial\mathcal W}{\partial u}\Big)\Big|_{u=\hat u}=1 .
\end{equation}
The function $\Pi$ is the flux operator. Two further operators are needed. The handle-gluing operator $\mathcal H$ inserts a handle on $\Sigma_g$, and the fibering operator $\mathcal F$ changes the degree of the circle bundle by one. The partition function on the circle bundle of degree $p$ over $\Sigma_g$ is then
\begin{equation}\label{eq:AmodelZ}
Z_{\mathcal M_{g,p}}=\sum_{\hat u}\mathcal F(\hat u)^p\,\mathcal H(\hat u)^{g-1}.
\end{equation}
At $b=1$, $L(r,-1)$ is the circle bundle of degree $r$ over $S^2$ along the supersymmetric fiber, so its partition function is (\ref{eq:AmodelZ}) with $g=0$ and $p=r$. For a chiral multiplet the fibering operator is
\begin{equation}
\mathcal F_\Phi(u)=\exp\Big(\frac{1}{2\pi i}\,\mathrm{Li}_2\big(e^{2\pi iu}\big)+u\log\big(1-e^{2\pi iu}\big)\Big),
\end{equation}
which is the function $F_1(2\pi iu)$ of Alexandrov and Pioline \cite{Alexandrov:2015xir}. Their kernel at $\hbar=1$,
\[
A^{(k)}(x,l)=\big(1-e^{2\pi i(x+l/k)}\big)^{-l}F_1\big(2\pi i(x+l/k)\big)^k,
\]
has the form of the $k$-th power of the fibering operator times the $l$-th power of the flux operator $\Pi_\Phi(u)=(1-e^{2\pi iu})^{-1}$, evaluated at the shifted variable $u=x+l/k$. In their proof the contours are shifted by $il/k$, so that the sum over $l$ and the integral over $t$ combine into a single contour integral. This is possible because only the combination $\xi+l/k$ appears. The integrals are then evaluated by residues at the solutions of $X_i=1-X_{i-1}X_{i+1}$, which is the $A_2$ $Y$-system of period five, and the result follows from the five-term relation of the Rogers dilogarithm. In the gauge theory these steps appear to correspond to the A-model evaluation (\ref{eq:AmodelZ}). The pole equations would be the Bethe equations (\ref{eq:Bethe}), or the gluing equations of the five tetrahedra, and the Rogers relation (\ref{eq:Rogers5}) would express the invariance of the classical Chern-Simons action under the 2-3 move. The comparison is shown in figure~\ref{fig:Amodel}.

\section{Quantum groups and lens \texorpdfstring{$b$}{b}-6j symbols}\label{sec:6j}

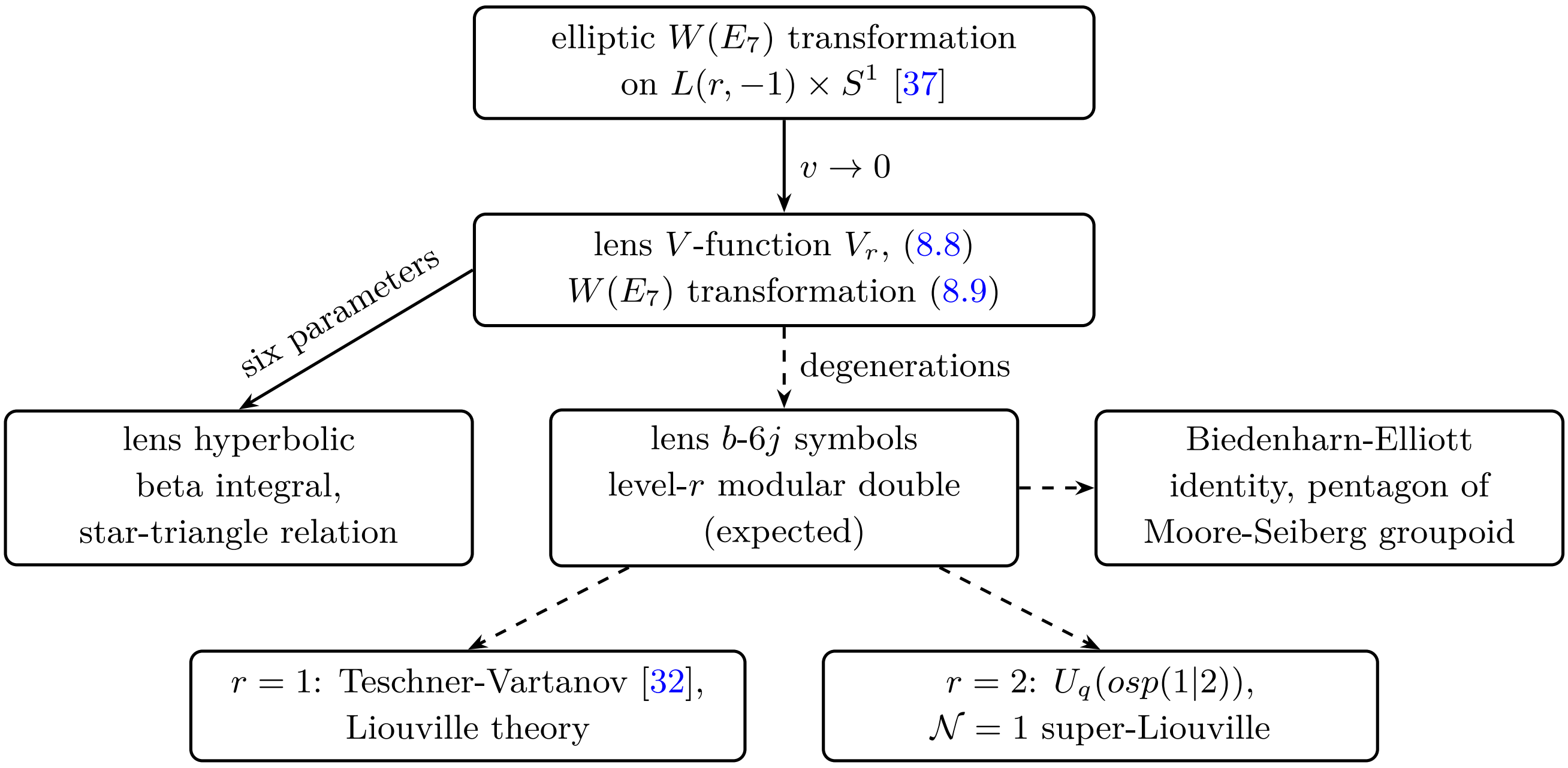
\begin{figure}[t]
\centering
\resizebox{\linewidth}{!}{%
\begin{tikzpicture}[font=\footnotesize,
  bx/.style={draw,rounded corners=3pt,thick,align=flush center,inner sep=4pt,text width=4.0cm},
  ar/.style={-{Stealth[length=5pt]},thick},dar/.style={-{Stealth[length=5pt]},thick,dashed,black}]
\node[bx,text width=5.4cm] (E) at (0,0) {elliptic $W(E_7)$ transformation\\ on $L(r,-1)\times S^1$ \cite{Cetin:2026ell}};
\node[bx,text width=5.4cm] (V) at (0,-1.9) {lens $V$-function $V_r$, (\ref{eq:Vr})\\ $W(E_7)$ transformation (\ref{eq:VrWE7})};
\node[bx] (B) at (-5.0,-3.9) {lens hyperbolic\\ beta integral,\\ star-triangle relation};
\node[bx] (S) at (0,-3.9) {lens $b$-$6j$ symbols\\ level-$r$ modular double\\ (expected)};
\node[bx] (P) at (5.0,-3.9) {Biedenharn-Elliott\\ identity, pentagon of\\ Moore-Seiberg groupoid};
\node[bx,text width=4.8cm] (R) at (-2.9,-5.9) {$r=1$: Teschner-Vartanov \cite{Teschner:2012em},\\ Liouville theory};
\node[bx,text width=4.8cm] (R2) at (2.9,-5.9) {$r=2$: $U_q(osp(1|2))$,\\ $\mathcal N=1$ super-Liouville};
\draw[ar] (E) -- node[right]{$v\to0$} (V);
\draw[ar] (V.west) -- node[above,sloped]{six parameters} (B.north);
\draw[dar] (V) -- node[right]{degenerations} (S);
\draw[dar] (S) -- (P);
\draw[dar] (S) -- (R.north); \draw[dar] (S) -- (R2.north);
\end{tikzpicture}}
\caption{The lens $V$-function and the expected lens $b$-$6j$ symbols. Solid arrows denote statements of this paper and of \cite{Cetin:2026ell}, and dashed arrows denote the expected generalization of the construction of Teschner and Vartanov to level $r$.}
\label{fig:6j}
\end{figure}

In this section we discuss the meaning of the level-$r$ pentagons for two-dimensional conformal field theory and quantum groups. We first recall the situation for $r=1$ and $r=2$, where the lens pentagons are related to Liouville and $\mathcal N=1$ super-Liouville theory. Then we turn to the work of Teschner and Vartanov on the $6j$ symbols of the modular double \cite{Teschner:2012em,Teschner:2013tqy}. We present the lens version of the hyperbolic $V$-function on $L(r,-1)_b$ and its $W(E_7)$ transformation, which is the starting point of their integral representation of the $b$-$6j$ symbols. Finally, we comment on the expected lens $6j$ symbols. The logic of the section is shown in figure~\ref{fig:6j}.

\subsection{Liouville theory and quantum groups}\label{sec:cft}

Quantum dilogarithm identities also govern the fusion of conformal blocks in Liouville theory. It is therefore natural to ask what the level-$r$ pentagons mean in two dimensions. The situation is summarized in figure~\ref{fig:cft}.

At level one the relevant algebra is the modular double of $U_q(sl(2,\R))$ \cite{Faddeev:1999fe}. The Clebsch-Gordan and Racah-Wigner coefficients of its self-dual continuous series of representations give the fusion matrix of Liouville theory \cite{Ponsot:2000mt}. These $b$-$6j$ symbols are related to partition functions of supersymmetric gauge theories on $S_b^3$ and to quantum hyperbolic geometry \cite{Teschner:2012em}. The pentagon (\ref{eq:FKpent}) is the basic identity behind this picture, and it also plays a central role in quantum Teichm\"uller theory.

At level two the two lens blocks coincide, $\widetilde\gamma_2(z,y)=\gamma_2(z,y)$ for $0\le y\le1$, and so do the two pentagons up to relabeling (section~\ref{sec:five}). The self-dual continuous series of $U_q(osp(1|2))$ was constructed in \cite{Hadasz:2013bwa}, where the orthogonality and completeness of its Clebsch-Gordan coefficients were proved using the functions $S_\nu$, $\nu\in\Z_2$. These are the blocks $\gamma_2$ in a different normalization. The corresponding Racah-Wigner symbol was obtained by Pawelkiewicz, Schomerus and Suchanek, who showed that it describes the fusion in $\mathcal N=1$ supersymmetric Liouville theory \cite{Pawelkiewicz:2013wga}. In \cite{Bozkurt:2020gyy} the star-triangle relation underlying their proof was obtained from a lens integral identity at $r=2$. With the full summation over $\nu\in\Z_2$, which was used in section~\ref{sec:pent1}, the sign factor in that identity takes the form of the fusion matrix of the $\mathcal N=1$ Neveu-Schwarz blocks \cite{Hadasz:2007wi}. Therefore the level-two Alexandrov-Pioline relation and the lens pentagon at $r=2$ are statements about $U_q(osp(1|2))$ and $\mathcal N=1$ super-Liouville theory.

For $r\ge3$ the two pentagons are different, and the corresponding quantum algebra is not known. This problem was already raised in \cite{Bozkurt:2020gyy}. One possible starting point is the lens hyperbolic modular double of \cite{Bulbul:2025ryz}, and it would be interesting to see which of the two backgrounds it corresponds to. On the conformal field theory side, a natural candidate comes from the AGT correspondence on $\C^2/\Z_r$, where the instanton counting is related to $\Z_r$ parafermionic Liouville theories, with $\mathcal N=1$ super-Liouville theory at $r=2$ \cite{Belavin:2011pp,Nishioka:2011jk,Bonelli:2011jx}. It would be interesting to understand whether one of the two level-$r$ pentagons, or both, describe the fusion in these theories, and how the sign $q^*=\pm1$ appears on the conformal field theory side.

\begin{figure}[t]
\centering
\resizebox{\linewidth}{!}{%
\begin{tikzpicture}[font=\small,
  fb/.style={draw,rounded corners=3pt,thick,align=flush center,inner sep=5pt,minimum width=5.0cm},
  da/.style={{Stealth[length=5pt]}-{Stealth[length=5pt]},thick}]
\node[fb] (A) at (0,2.6) {four-dimensional wall-crossing\\ $A_2$ pentagon (\ref{eq:KS}) at level $k$};
\node[fb] (B) at (-4.2,0) {three-dimensional $\mathcal N=2$ theories\\ on $L(r,\pm1)_b$, \ (\ref{eq:pent1}) and (\ref{eq:pent2})};
\node[fb] (C) at (4.2,0) {two-dimensional CFT\\ and quantum groups};
\draw[da] ($(A.south west)+(0.6,0)$) -- node[midway,left=6pt,font=\footnotesize]{\cite{Cecotti:2011iy}, section~\ref{sec:wc}} (B.north);
\draw[da] (B) -- node[below,font=\footnotesize]{\cite{Teschner:2012em,Bozkurt:2020gyy}} (C);
\draw[da,dashed,black] ($(A.south east)+(-0.6,0)$) -- node[midway,right=6pt,font=\footnotesize]{open question} (C.north);
\node[font=\footnotesize,anchor=north] at (0,-1.15) {%
\renewcommand{\arraystretch}{1.25}%
\begin{tabular}{@{}lll@{}}
\toprule
 & three dimensions & two dimensions\\
\midrule
$r=1$ & $S_b^3$, \ $\Phi_b$ & Liouville, \ $U_q(sl(2,\R))$ modular double\\
$r=2$ & $S_b^3/\Z_2$, \ $\gamma_2=\widetilde\gamma_2$ & $\mathcal N=1$ super-Liouville, \ $U_q(osp(1|2))$\\
$r\ge3$ & $L(r,1)_b$ and $L(r,-1)_b$ & $\Z_r$ parafermionic Liouville (?), \ algebra unknown\\
\bottomrule
\end{tabular}};
\end{tikzpicture}}
\caption{Three faces of the lens pentagon. The solid arrows are discussed in this section, and the dashed arrow is an open question. The entries for $r\ge3$ on the conformal field theory side are a conjecture.}
\label{fig:cft}
\end{figure}

\subsection{The \texorpdfstring{$b$}{b}-6j symbols of the modular double}

The $b$-$6j$ symbols were introduced by Ponsot and Teschner as the Racah-Wigner coefficients of the self-dual continuous series of representations of the modular double of $U_q(sl(2,\R))$ \cite{Ponsot:2000mt}. They describe the fusion of conformal blocks in Liouville theory, see section~\ref{sec:cft}. The representations $\mathcal P_\alpha$ are labeled by $\alpha\in\frac Q2+i\R$ and realized on functions of one real variable. The tensor product of two of them decomposes as
\begin{equation}\label{eq:CG}
\mathcal P_{\alpha_2}\otimes\mathcal P_{\alpha_1}\simeq\int^\oplus_{\frac Q2+i\R_+}d\mu(\alpha_3)\,\mathcal P_{\alpha_3},\qquad d\mu(\alpha)=|S_b(2\alpha)|^2d\alpha .
\end{equation}
The Clebsch-Gordan maps realizing (\ref{eq:CG}) are integral operators whose kernels are products of double sine functions. Their invariance under the Weyl reflections $\alpha\to Q-\alpha$ of the three representations is equivalent to the star-triangle relation of Faddeev-Volkov type. A product of three representations can be decomposed in two ways, by first coupling $(\alpha_1,\alpha_2)$ to $\alpha_s$ or $(\alpha_2,\alpha_3)$ to $\alpha_t$. The $b$-$6j$ symbol $\left\{\begin{smallmatrix}\alpha_1&\alpha_2&\alpha_s\\ \alpha_3&\alpha_4&\alpha_t\end{smallmatrix}\right\}_b$ is the kernel of the change of basis between the two decompositions. It satisfies the orthogonality relation
\begin{equation}\label{eq:6jorth}
\int_{\frac Q2+i\R_+}d\mu(\alpha_s)\left\{\begin{matrix}\alpha_1&\alpha_2&\alpha_s\\ \alpha_3&\alpha_4&\alpha_t\end{matrix}\right\}_b\left\{\begin{matrix}\alpha_1&\alpha_2&\alpha_s\\ \alpha_3&\alpha_4&\alpha_{t'}\end{matrix}\right\}_b^*=\frac{\delta(\alpha_t-\alpha_{t'})}{|S_b(2\alpha_t)|^2},
\end{equation}
and the Biedenharn-Elliott identity
\begin{equation}\label{eq:BE}
\int d\mu(\delta_1)\left\{\begin{matrix}\alpha_1&\alpha_2&\beta_1\\ \alpha_3&\beta_2&\delta_1\end{matrix}\right\}_b\left\{\begin{matrix}\alpha_1&\delta_1&\beta_2\\ \alpha_4&\alpha_5&\gamma_2\end{matrix}\right\}_b\left\{\begin{matrix}\alpha_2&\alpha_3&\delta_1\\ \alpha_4&\gamma_2&\gamma_1\end{matrix}\right\}_b=\left\{\begin{matrix}\beta_1&\alpha_3&\beta_2\\ \alpha_4&\alpha_5&\gamma_1\end{matrix}\right\}_b\left\{\begin{matrix}\alpha_1&\alpha_2&\beta_1\\ \gamma_1&\alpha_5&\gamma_2\end{matrix}\right\}_b ,
\end{equation}
which is the pentagon relation for the change of basis in a product of four representations. The quantum dilogarithm and its pentagon (\ref{eq:FKpent}) are the building blocks of this structure. The explicit form of the $b$-$6j$ symbols depends on the normalization of the Clebsch-Gordan maps. Teschner and Vartanov identified natural normalization conditions for these maps and found a new integral representation for the normalized $b$-$6j$ symbols \cite{Teschner:2012em}. It has the following form
\begin{equation}\label{eq:TV6j}
\left\{\begin{matrix}\alpha_1&\alpha_2&\alpha_s\\ \alpha_3&\alpha_4&\alpha_t\end{matrix}\right\}_b=\prod_{a=1}^4\Delta(F_a)\int_{\mathcal C}du\,\prod_{a=1}^4S_b(u-f_a)\prod_{k=1}^4S_b(g_k-u),
\end{equation}
where $S_b(x)=\gamma^{(2)}(x;b,b^{-1})=1/S_2(x|b,b^{-1})$ is the double sine function in the convention of \cite{Ponsot:2000mt,Teschner:2012em}, $\Delta(F_a)$ are explicit normalization factors, and
\[
(f_a)=(\alpha_{12s},\alpha_{s34},\alpha_{23t},\alpha_{1t4}),\qquad (g_k)=(\alpha_{1234},\alpha_{st13},\alpha_{st24},2Q),
\]
with $\alpha_{ijk}=\alpha_i+\alpha_j+\alpha_k$ and $\alpha_{ijkl}=\alpha_i+\alpha_j+\alpha_k+\alpha_l$. The four $f_a$ correspond to the faces and the four $g_k$ to the quadrilaterals of a tetrahedron, and $\sum_kg_k-\sum_af_a=2Q$. The structure of (\ref{eq:TV6j}) is the same as that of the Racah formula for the classical $6j$ symbols. Teschner and Vartanov derived (\ref{eq:TV6j}) from the hyperbolic $V$-function, the hyperbolic limit of Spiridonov's elliptic hypergeometric $V$-function,
\begin{equation}\label{eq:Ih}
I_h(\mu)=\frac12\int_{-i\infty}^{i\infty}\frac{\prod_{j=1}^8S_b(\mu_j\pm u)}{S_b(\pm2u)}\,du,\qquad \sum_{j=1}^8\mu_j=2Q,
\end{equation}
and its $W(E_7)$ symmetry transformation \cite{Spiridonov:2003theta,Rains:2005lkc,vandeBult:2007}. As a consequence, the semiclassical limit of the $b$-$6j$ symbols is given by the volume of a non-ideal hyperbolic tetrahedron. For real $\alpha_k\in(0,\frac Q2)$ and $b\to0$ the integral (\ref{eq:TV6j}) is dominated by two saddle points, and its value there is $\exp\big(\frac{1}{2\pi ib^2}W_\pm\big)$, where $W_\pm$ is built from dilogarithms of $e^{-2\pi ib\alpha_k}$. The imaginary part of $W_\pm$ is the volume of the tetrahedron whose dihedral angles are determined by the six labels $\alpha_k$.\footnote{In a second derivation, Teschner and Vartanov identify the $b$-$6j$ symbol with the kernel of a change of Darboux coordinates for the moduli space of flat connections, whose generating function is the volume of the tetrahedron.}

In gauge theory, (\ref{eq:Ih}) is the partition function on $S_b^3$ of the three-dimensional $\mathcal N=2$ $SU(2)$ theory with eight chiral multiplets, which is obtained by reduction of the four-dimensional theory with four flavors \cite{Dolan:2011rp,Gahramanov:2013gpo}. The $W(E_7)$ transformation is the three-dimensional form of the dualities of \cite{Spiridonov:2009za}. In \cite{Teschner:2013tqy} Teschner and Vartanov showed that the $b$-$6j$ symbols are the kernels of the F-move in the quantization of the moduli space $\mathcal M_{\rm flat}$ of flat $SL(2,\R)$ connections on Riemann surfaces. The pentagon equation of the Moore-Seiberg groupoid is then the Biedenharn-Elliott identity of the $b$-$6j$ symbols. This quantization was proposed there as a derivation of the relation between the gauge theories of class $\mathcal S$ and Liouville theory discovered by Alday, Gaiotto and Tachikawa \cite{Alday:2009aq}.

\subsection{Lens \texorpdfstring{$V$}{V}-function on \texorpdfstring{$L(r,-1)_b$}{L(r,-1)b}}

We now replace $S_b$ by the sum-residue block. We use the signed block
\begin{equation}\label{eq:ghat}
\widehat\gamma_r(z,y)=\epsilon_r(y)\,\gtr(z,y),\qquad \epsilon_r(Y+kr)=(-1)^{k(Y+1)+rk(k-1)/2},\quad 0\le Y\le r-1,
\end{equation}
which satisfies $\widehat\gamma_r(z,y+r)=(-1)^{y+1}\widehat\gamma_r(z,y)$. It is the hyperbolic limit of the elliptic block of \cite{Cetin:2026ell}. For $\mu_j\in\C$ with $\Re\mu_j>0$ and labels $n_j\in\Z+\nu$, $\nu\in\{0,\frac12\}$, satisfying
\begin{equation}\label{eq:Vbal}
\sum_{j=1}^8\mu_j=2\omega,\qquad \sum_{j=1}^8n_j=-4,
\end{equation}
we define the lens $V$-function
\begin{equation}\label{eq:Vr}
V_r(\mu,n)=\sum_{m\in\nu+\{0,\ldots,r-1\}}\int_{-i\infty}^{i\infty}\frac{\prod_{j=1}^8\widehat\gamma_r(\mu_j\pm z,n_j\pm m)}{\widehat\gamma_r(\pm2z,\pm2m)}\,\frac{dz}{i\sw} .
\end{equation}
As in the elliptic case, the discrete balancing condition holds exactly, not only modulo $r$. It is the superpotential condition (\ref{eq:Wrule}) with the R-symmetry twist of $L(r,-1)$. The lens $V$-function satisfies the following transformation
\begin{equation}\label{eq:VrWE7}
V_r(\mu,n)=\prod_{1\le i<j\le4}\widehat\gamma_r(\mu_i+\mu_j,n_i+n_j)\,\widehat\gamma_r(\mu_{i+4}+\mu_{j+4},n_{i+4}+n_{j+4})\;V_r(\widetilde\mu,\widetilde n),
\end{equation}
where
\begin{equation}\label{eq:Vtilde}
\widetilde\mu_i=\mu_i+\xi,\quad \widetilde\mu_{i+4}=\mu_{i+4}-\xi,\quad \widetilde n_i=n_i+\eta,\quad \widetilde n_{i+4}=n_{i+4}-\eta,\qquad i=1,\ldots,4,
\end{equation}
with $2\xi=\omega-\sum_{i\le4}\mu_i$ and $2\eta=-2-\sum_{i\le4}n_i$. If $\sum_{i\le4}n_i$ is odd, then $\eta\in\Z+\frac12$ and (\ref{eq:VrWE7}) relates the two sectors $\nu=0$ and $\nu=\frac12$.

The identity (\ref{eq:VrWE7}) is the hyperbolic limit of the $W(E_7)$ transformation of the eight-parameter sum/integral on $L(r,-1)\times S^1$ in \cite{Cetin:2026ell}. It can also be derived directly from the lens hyperbolic beta integral on $L(r,-1)_b$ obtained there,
\begin{equation}\label{eq:hypbetaI}
\sum_{m\in\nu+\{0,\ldots,r-1\}}\int_{-i\infty}^{i\infty}\frac{\prod_{j=1}^6\widehat\gamma_r(g_j\pm z,k_j\pm m)}{\widehat\gamma_r(\pm2z,\pm2m)}\,\frac{dz}{i\sw}=(-1)^{2\nu+1}\,2r\prod_{1\le j<l\le6}\widehat\gamma_r(g_j+g_l,k_j+k_l),
\end{equation}
where $\sum_jg_j=\omega$ and $\sum_jk_j=-2$. Choose $(\alpha,\bar\alpha)$ such that $2\alpha+\sum_{i\le4}\mu_i=\omega$ and $2\bar\alpha+\sum_{i\le4}n_i=-2$, and consider the double sum/integral
\[
\sum_{m,m'}\iint\widehat\gamma_r(\alpha\pm z\pm w,\bar\alpha\pm m\pm m')\,\frac{\prod_{i=1}^4\widehat\gamma_r(\mu_i\pm z,n_i\pm m)\,\widehat\gamma_r(\mu'_i\pm w,n'_i\pm m')}{\widehat\gamma_r(\pm2z,\pm2m)\,\widehat\gamma_r(\pm2w,\pm2m')}\,\frac{dz\,dw}{-\omega_1\omega_2},
\]
with $2\alpha+\sum_i\mu'_i=\omega$ and $2\bar\alpha+\sum_in'_i=-2$. Each of the two sum/integrals has six parameters and satisfies the balancing conditions of (\ref{eq:hypbetaI}). Evaluating first the sum/integral over $(z,m)$ and then over $(w,m')$, or in the opposite order, one obtains the two sides of (\ref{eq:VrWE7}) for the eight parameters $(\alpha+\mu_i,\mu'_i)$. Let $\nu_z,\nu_w$ be the sectors of $m,m'$. Integrality of the four mixed labels gives $\bar\alpha+\nu_z+\nu_w\in\Z$. Thus the ratio of the two beta constants is $(-1)^{2\bar\alpha}$. To compare the prefactors one reflects the six pair sums in one group of four. From (\ref{eq:ghat}) and (\ref{eq:gtrrefl}) the signed reflection factor is $\epsilon_r(y)\epsilon_r(-2-y)=(-1)^{y+1}$: this follows directly for $0\le y<r$, and shifting $y$ by $r$ multiplies both sides by $(-1)^r$. For a quartet of auxiliary labels $a_i$ with $\sum_i a_i=-2-2\bar\alpha$, the product of the six signs is $(-1)^{3\sum_i a_i+6}=(-1)^{2\bar\alpha}$. It cancels the ratio of beta constants, including when the transformation exchanges sectors. For $r=1$ the labels drop out up to signs, and (\ref{eq:VrWE7}) is the transformation of \cite{vandeBult:2007} used in \cite{Teschner:2012em}.

A second transformation is the lens version of the symmetry $V(s)=\prod_{i<j}\Gamma(s_is_j)V(\sqrt{pq}/s)$ of the elliptic $V$-function \cite{Spiridonov:2003theta},
\begin{equation}\label{eq:VrRefl}
V_r(\mu,n)=\prod_{1\le i<j\le8}\widehat\gamma_r(\mu_i+\mu_j,n_i+n_j)\;V_r\Big(\frac\omega2-\mu,\,-1-n\Big).
\end{equation}
The new parameters again satisfy (\ref{eq:Vbal}). In the lens case the half of the R-charge-two unit $(\omega,-2)$ is $(\frac\omega2,-1)$, which is an integer label. This is another manifestation of the R-symmetry twist. Together with the permutations of the eight parameters, (\ref{eq:VrWE7}) generates an action of the Weyl group $W(E_7)$ on $V_r$, and (\ref{eq:VrRefl}) can be identified with the action of its central element. Since $|W(E_7)|/|S_8|=72$, one obtains $72$ different expressions for $V_r$, as for the $72$ dual descriptions of the four-dimensional $SU(2)$ theory with four flavors found by Spiridonov and Vartanov \cite{Spiridonov:2008zr}.\footnote{Extended global symmetries of these dual theories and of their reductions were discussed in \cite{Gahramanov:2013xsa}.}

The gauge theory meaning of (\ref{eq:VrWE7}) is the same as for $r=1$. We have the following dual theories:
\begin{itemize}
\item \textbf{Theory A}: $SU(2)$ gauge theory with eight chiral multiplets $Q_j$ in the fundamental representation, with the labels $(\mu_j,n_j)$.
\item \textbf{Theory B}: $SU(2)$ gauge theory with eight chiral multiplets $\widetilde Q_j$ with the labels $(\widetilde\mu_j,\widetilde n_j)$ of (\ref{eq:Vtilde}), and twelve singlets $M_{ij}$ with the labels $(\mu_i+\mu_j,n_i+n_j)$ for $i<j$ in the same half, coupled through the superpotential $W=\sum M_{ij}\widetilde Q_k\widetilde Q_l$, where $\{i,j,k,l\}$ is a half.
\end{itemize}
Each term of $W$ carries the labels $(\omega,-2)$, since $\mu_i+\mu_j+\widetilde\mu_k+\widetilde\mu_l=\omega$ and $n_i+n_j+\widetilde n_k+\widetilde n_l=-2$. This is the condition (\ref{eq:Wrule}) with $q=-1$. The six-parameter case, i.e.\ the lens hyperbolic beta integral, is the $L(r,-1)_b$ partition function of the $SU(2)$ theory with six chiral multiplets. For $r=1$ the corresponding identity expresses the Weyl invariance of the Clebsch-Gordan maps of the modular double, i.e.\ the star-triangle relation \cite{Teschner:2012em}. On $L(r,-1)_b$ the lens hyperbolic beta integral gives the star-triangle relation of Faddeev-Volkov type with additional $\Z_r$ spins \cite{Cetin:2026ell}.

\subsection{Towards lens \texorpdfstring{$b$}{b}-6j symbols}

In \cite{Teschner:2012em} the representation (\ref{eq:TV6j}) is obtained from the transformation of (\ref{eq:Ih}) by a sequence of degenerations, in which some of the parameters are sent to infinity.\footnote{Other limits of hyperbolic hypergeometric integral identities, which lead to ordinary hypergeometric identities, were studied in \cite{Mullahasanoglu:2024stv}.} The same degenerations can be applied to (\ref{eq:VrWE7}). They lead to integrals of eight lens blocks over $z$ together with a sum over a $\Z_r$ label, with the continuous balancing condition $\sum g-\sum f=2\omega$ and a discrete balancing condition shifted by the R-symmetry twist. For the first degeneration we propose the following relation up to a discrete sign. Let
\begin{equation}\label{eq:Jr}
J_r(\mu,k;\nu,l)=\sum_{y=0}^{r-1}\int_{-i\infty}^{i\infty}\prod_{i=1}^4\widehat\gamma_r(\mu_i-z,k_i-y)\,\widehat\gamma_r(\nu_i+z,l_i+y)\,\frac{dz}{i\sw},
\end{equation}
with $\Re\mu_i,\Re\nu_i>0$ and the balancing conditions $\sum_i(\mu_i+\nu_i)=2\omega$ and $\sum_i(k_i+l_i)=-4$. This is the partition function on $L(r,-1)_b$ of a $U(1)$ gauge theory with four chiral multiplets of charge $+1$ and four of charge $-1$. Let $I_r(\rho,\bar\rho)$ be the six-parameter sum/integral on the left-hand side of (\ref{eq:hypbetaI}) without the balancing conditions. Then
\begin{equation}\label{eq:JI}
J_r(\mu,k;\nu,l)=\pm\frac12\prod_{i=1}^3\widehat\gamma_r(\mu_i+\nu_4,k_i+l_4)\,\widehat\gamma_r(\nu_i+\mu_4,l_i+k_4)\;I_r(\rho,\bar\rho),
\end{equation}
where
\[
\rho=(\mu_i+\xi,\ \nu_i-\xi)_{i=1,2,3},\qquad \bar\rho=(k_i+\eta,\ l_i-\eta)_{i=1,2,3},\qquad 2\xi=\omega-\nu_4-\sum_{i\le3}\mu_i,\quad 2\eta=-2-l_4-\sum_{i\le3}k_i,
\]
where we conjecture that the remaining sign depends only on the discrete labels. Its value in the convention of (\ref{eq:ghat}) and a general derivation of the degeneration remain open. For $r=1$ this is Corollary~2 of \cite{Teschner:2012em}, which is the main step in the derivation of (\ref{eq:TV6j}) from the Ponsot-Teschner formula. The proposed relation (\ref{eq:JI}) suggests that the $U(1)$ integral (\ref{eq:Jr}), with a sum over a $\Z_r$ label, has the same structure as the lens $SU(2)$ integrals. By analogy with (\ref{eq:TV6j}), a natural candidate for the lens $b$-$6j$ symbol is the integral (\ref{eq:Jr}) with the parameters
\[
(\mu_i,k_i)=(-f_a,-\phi_a)+(u_0,y_0),\qquad (\nu_i,l_i)=(g_k,\gamma_k)-(u_0,y_0),
\]
where each representation carries a continuous label $\alpha$ and a discrete label in $\Z_r$, $\phi_a$ and $\gamma_k$ are the sums of the discrete labels over the faces and the quadrilaterals of the tetrahedron, and $(u_0,y_0)$ sets the origin of the integration and summation variables. Its contributions cancel between the two groups in both balancing equations. The continuous shift must allow a separating contour, and the discrete shift must place the labels in the specified sector. The discrete balancing condition $\sum\gamma-\sum\phi=-4$ accompanies $\sum g-\sum f=2Q$, in the same way as the R-charge-two unit $(\omega,-2)$ replaces $\omega$.

We expect that these integrals are the $6j$ symbols of a level-$r$ version of the modular double, whose Clebsch-Gordan maps are governed by the star-triangle relation of the previous subsection. We make three remarks on this expectation.

\begin{itemize}
\item For $r=2$ the two lens blocks coincide for $0\le y\le1$, and $\gamma_2$ is the function $S_\nu$, $\nu\in\Z_2$, used in the harmonic analysis of $U_q(osp(1|2))$, see section~\ref{sec:cft}. The Racah-Wigner symbol of $U_q(osp(1|2))$ was obtained by Pawelkiewicz, Schomerus and Suchanek \cite{Pawelkiewicz:2013wga}. The representations of $U_q(osp(1|2))$ that enter there are labeled by a continuous label $\alpha$ and a parity in $\Z_2$, which is exactly the data of a representation with a discrete label for $r=2$. Therefore the case $r=2$ of the lens $V$-function should contain the $6j$ symbols of $U_q(osp(1|2))$ and the fusion matrix of $\mathcal N=1$ super-Liouville theory.
\item In the quasi-classical limit of section~\ref{sec:volkov} the leading term of $\log\gtr$ does not depend on the label, and it is the leading term for $r=1$ divided by $r$. By the distribution relation of the dilogarithm the $r$ factors of (\ref{eq:gtr}) combine into $\exp\big(\frac{1}{2\pi ib^2r}\mathrm{Li}_2(\cdot)\big)$, as in (\ref{eq:Ptqc}). Therefore the leading semiclassical asymptotics of (\ref{eq:Vr}) and of its degenerations are those of $r=1$ divided by $r$, while the discrete labels enter only at the next order. We thus expect the semiclassical limit of the lens $b$-$6j$ symbols to be given by the volume of the non-ideal tetrahedron of \cite{Teschner:2012em} divided by $r$.
\item In \cite{Teschner:2013tqy} the quantum dilogarithm and its pentagon are the basic building blocks of the quantization of $\mathcal M_{\rm flat}$. At level $r$ the same role is played by the quantum torus (\ref{eq:Weyl}) on $L^2(\R)\otimes\C^r$ and by the level-$r$ pentagon (\ref{eq:five2}). The theta series of level $k$ of section~\ref{sec:wc} are sections of the $k$-th power of a line bundle on a torus. This suggests a quantization of $\mathcal M_{\rm flat}$ with an additional $\Z_r$ structure, which should be related to the gauge theories on $\C^2/\Z_r$ and to the $\Z_r$ parafermionic Liouville theories \cite{Belavin:2011pp,Nishioka:2011jk,Bonelli:2011jx}.
\end{itemize}

\section{Concluding remarks}\label{sec:concl}

We corrected the lens pentagon identity of \cite{Bag:2022kla} and proved a second identity (\ref{eq:pent2}) for the sum-residue block by residues and the $q$-binomial theorem. Using (\ref{eq:pent2}) we proved the normalized five-term relation of Alexandrov and Pioline \cite{Alexandrov:2015xir} for $b>0$ and both signs of the level, with the scalar (\ref{eq:alphak}).

Using localization on $L(p,q)$ we identified the two blocks with chiral multiplets on $L(r,1)$ and $L(r,-1)$. The two identities then express the duality between electrodynamics with one flavor and the XYZ model on these backgrounds. The residue condition, the label shift $-2$ and the Fourier sign of the new identity come from the charge (\ref{eq:Qcharge}), the R-symmetry twist and the classical action of the same background. Following Faddeev, we wrote the new five-term relation in Volkov's form, as a relation for the quantum $Y$-system at level $r$. In the quasi-classical limit $b\to0$ its leading term is the Rogers five-term relation divided by $r$. The wall-crossing construction realizes the same pentagon in the same representation of the level-$r$ quantum torus, and its classical point $\hbar=1$ is the round lens space $L(r,-1)$. Finally, we presented the lens $V$-function on $L(r,-1)_b$ with its $W(E_7)$ transformation, the lens counterpart of the starting point of the work of Teschner and Vartanov on the $b$-$6j$ symbols. The elliptic lift of the sum-residue block, the corresponding elliptic beta integral and its applications to integrable models are studied in the companion paper \cite{Cetin:2026ell}.

It would be interesting to carry out the degenerations of (\ref{eq:VrWE7}) explicitly and to identify the resulting integrals as the $6j$ symbols of a level-$r$ modular double. One would then like to check the Biedenharn-Elliott identity and the orthogonality relations, to compare the case $r=2$ with the Racah-Wigner symbol of $U_q(osp(1|2))$, and to confirm that the semiclassical limit is given by the volume of a non-ideal tetrahedron divided by $r$. In the spirit of \cite{Teschner:2013tqy}, these symbols should appear as the kernels of the F-move in a quantization of $\mathcal M_{\rm flat}$ with an additional $\Z_r$ structure.

For $r=1$ and $r=2$ the lens pentagons are related to Liouville and $\mathcal N=1$ super-Liouville theory through the quantum groups $U_q(sl(2,\R))$ and $U_q(osp(1|2))$. It would be interesting to identify the quantum algebra and the two-dimensional conformal field theory behind the two level-$r$ pentagons for $r\ge3$.

\acknowledgments
We thank Mustafa Mullahasanoglu for discussions on several topics related to this paper. I.~Gahramanov is grateful to Hatice K\"ubra Ba\u{g} for many stimulating discussions and for the computations at an early stage of this project. This work is supported in part by the Istanbul Integrability and Stringy Topics Initiative (istringy.org). Parts of the symbolic computations and of the drafting of this paper were carried out with the assistance of AI systems. We thank Anthropic and OpenAI for access to their models through the Claude Team plan for scientists and the ChatGPT for Academic Researchers program.

\appendix
\section{Special functions}\label{app:sf}

In this appendix we collect the special functions used in the main text and their main properties. The trigonometric and $q$-functions are the building blocks of the hyperbolic gamma function, which is in turn the building block of the lens hyperbolic gamma functions. Their elliptic analogues are discussed in \cite{Cetin:2026ell}.

\subsection{\texorpdfstring{$q$}{q}-Pochhammer symbols and theta functions}

For $|q|<1$ the $q$-Pochhammer symbols are defined by
\begin{equation}
(a;q)_k=\prod_{l=0}^{k-1}(1-aq^l),\qquad (a;q)_\infty=\prod_{l=0}^{\infty}(1-aq^l),\qquad (a_1,\ldots,a_n;q)_\infty=\prod_{i=1}^n(a_i;q)_\infty .
\end{equation}
They satisfy $(a;q)_\infty=(a;q)_k\,(aq^k;q)_\infty$ and
\begin{equation}\label{eq:qpocrev}
(aq^{-M};q)_\infty=(-a)^M q^{-\frac{M(M+1)}{2}}\,(a^{-1}q;q)_M\,(a;q)_\infty .
\end{equation}
The basic hypergeometric series is \cite{Gasper:2004}
\begin{equation}
{}_{n+1}\phi_n\!\left(\begin{matrix}a_1,\ldots,a_{n+1}\\ b_1,\ldots,b_n\end{matrix};q,z\right)=\sum_{k=0}^\infty\frac{(a_1;q)_k\cdots(a_{n+1};q)_k}{(b_1;q)_k\cdots(b_n;q)_k\,(q;q)_k}\,z^k .
\end{equation}
In appendix~\ref{app:proof} we use the $q$-binomial theorem
\begin{equation}\label{eq:qbinom}
\sum_{k=0}^\infty\frac{(a;q)_k}{(q;q)_k}\,z^k=\frac{(az;q)_\infty}{(z;q)_\infty},\qquad |z|<1,
\end{equation}
and its special cases $\sum_k z^k/(q;q)_k=1/(z;q)_\infty$ and $\sum_k(-1)^kq^{k(k-1)/2}z^k/(q;q)_k=(z;q)_\infty$.\footnote{Multivariable extensions of these summations, associated with root systems, are reviewed in \cite{Schlosser:2017ixz}.}

The theta function $\theta(x;p)=(x;p)_\infty(p/x;p)_\infty$ satisfies
\begin{equation}
\theta(px;p)=\theta(x^{-1};p)=-x^{-1}\theta(x;p),\qquad (p;p)_\infty\,\theta(x;p)=\sum_{n\in\Z}(-1)^np^{\frac{n(n-1)}{2}}x^n ,
\end{equation}
where the second relation is the Jacobi triple product identity. The Dedekind eta function is $\eta(\tau)=e^{\frac{i\pi\tau}{12}}(e^{2\pi i\tau};e^{2\pi i\tau})_\infty$ for $\Im\tau>0$. For $\left(\begin{smallmatrix}a&b\\ c&d\end{smallmatrix}\right)\in SL(2,\Z)$ with $c>0$ it transforms as \cite{Apostol:1990}
\begin{equation}\label{eq:etatr}
\eta\Big(\frac{a\tau+b}{c\tau+d}\Big)=e^{i\pi\left(\frac{a+d}{12c}+s(-d,c)\right)}\sqrt{-i(c\tau+d)}\;\eta(\tau),\qquad
s(h,k)=\sum_{n=1}^{k-1}\frac nk\Big(\frac{hn}{k}-\Big\lfloor\frac{hn}{k}\Big\rfloor-\frac12\Big),
\end{equation}
where $s(h,k)$ is the Dedekind sum and the square root is the principal branch. For example, $s(1,r)=\frac{(r-1)(r-2)}{12r}$. In appendix~\ref{app:proof} we use (\ref{eq:etatr}) with $\left(\begin{smallmatrix}1&0\\ r&1\end{smallmatrix}\right)$.

\subsection{Multiple gamma and multiple sine functions}

Let $\vec\omega=(\omega_1,\ldots,\omega_n)$ with $\Re\omega_i>0$, and $|\vec\omega|=\omega_1+\ldots+\omega_n$. The multiple gamma function is defined by the zeta-regularized product
\begin{equation}
\Gamma_n(z|\vec\omega)\sim\prod_{m_1,\ldots,m_n\ge0}\big(z+m_1\omega_1+\ldots+m_n\omega_n\big)^{-1},
\end{equation}
and the multiple sine function by
\begin{equation}
S_n(z|\vec\omega)=\Gamma_n(z|\vec\omega)^{-1}\,\Gamma_n(|\vec\omega|-z|\vec\omega)^{(-1)^n} .
\end{equation}
These functions satisfy
\begin{equation}\label{eq:Snshift}
S_n(z+\omega_i|\vec\omega)=S_{n-1}(z|\vec\omega_i')^{-1}\,S_n(z|\vec\omega),
\end{equation}
where $\vec\omega_i'$ is $\vec\omega$ with $\omega_i$ removed. For $n=1$ one finds $S_1(z|\omega)=2\sin\frac{\pi z}{\omega}$. For $n=2$ the hyperbolic gamma function of section~\ref{sec:not} is
\begin{equation}\label{eq:gS2}
\ga(z;\omega_1,\omega_2)=\frac{1}{S_2(z|\omega_1,\omega_2)}=\frac{\Gamma_2(z|\omega_1,\omega_2)}{\Gamma_2(\omega_1+\omega_2-z|\omega_1,\omega_2)} .
\end{equation}
Then (\ref{eq:Snshift}) is the first relation in (\ref{eq:gprop}). The function $\ga(z;\omega_1,\omega_2)$ is symmetric under $\omega_1\leftrightarrow\omega_2$. It has poles at $z=-m_1\omega_1-m_2\omega_2$ and zeros at $z=\omega+m_1\omega_1+m_2\omega_2$ with $m_1,m_2\ge0$, and
\begin{equation}\label{eq:gres}
\lim_{z\to0}z\,\ga(z;\omega_1,\omega_2)=\frac{\sw}{2\pi}.
\end{equation}
For $\Im(\omega_1/\omega_2)>0$ the product formula (\ref{eq:gprod}) gives the asymptotics
\begin{equation}\label{eq:gasym}
\ga(z;\omega_1,\omega_2)\ \approx\ e^{\mp\frac{i\pi}{2}B_{2,2}(z;\omega_1,\omega_2)},
\end{equation}
where the upper sign holds for $\Im(z/\omega_1),\Im(z/\omega_2)\to+\infty$ and the lower sign for $\Im(z/\omega_1),\Im(z/\omega_2)\to-\infty$. The two cases are related by the reflection relation, since $B_{2,2}(\omega-z)=B_{2,2}(z)$. These asymptotics control the convergence of the integrals in section~\ref{sec:pent}.

For $\omega_1=b$ and $\omega_2=b^{-1}$ the hyperbolic gamma function is the double sine function \cite{Kharchev:2001rs}
\begin{equation}\label{eq:sb}
s_b(x)=\ga\Big(\frac Q2+ix;b,b^{-1}\Big)=\prod_{m,n\ge0}\frac{mb+nb^{-1}+\frac Q2-ix}{mb+nb^{-1}+\frac Q2+ix},
\end{equation}
which satisfies
\[
s_b(x)\,s_b(-x)=1,\qquad \frac{s_b(x-\frac{ib}{2})}{s_b(x+\frac{ib}{2})}=2\cosh\pi bx .
\]
For $z=\frac Q2+ix$ the integral representation of section~\ref{sec:not} becomes
\[\log s_b(x)=-i\int_0^\infty\Big(\frac{\sin2xt}{2\sinh bt\,\sinh b^{-1}t}-\frac xt\Big)\frac{dt}{t}.\]
 Our quantum dilogarithm (\ref{eq:Phib}) is $\Phi_b(x)=e^{\frac{i\pi x^2}{2}+\frac{i\pi}{24}(b^2+b^{-2})}s_b(x)$. For $b>0$ and real $x$ one has $|s_b(x)|=1$.

\subsection{Lens hyperbolic gamma functions}

The chiral multiplet on $L(p,q)_b$ is described by the product (\ref{eq:gpq}) of hyperbolic gamma functions with the periods $(p\omega_1,p\omega_2)$. In terms of the double sine function
\begin{equation}
\gpq(z,Y)=\prod_{\substack{a,c=0\\ c-qa\,\equiv\,Y\ (\mathrm{mod}\ p)}}^{p-1}\frac{1}{S_2(z+a\omega_1+c\omega_2|p\omega_1,p\omega_2)} .
\end{equation}
The two cases used in this paper are $\gr$ and $\gtr$, see (\ref{eq:ident}). Their properties are collected in table~\ref{tab:sflens}. The shift relations follow from (\ref{eq:gprop}). For example, for $0\le y\le r-1$
\begin{equation}\label{eq:gtrshift}
\gtr(z+\omega_1,y)=2\sin\frac{\pi(z+\red{y+1}\,\omega_2)}{r\omega_2}\,\gtr(z,y+1),\qquad
\gtr(z+\omega_2,y)=2\sin\frac{\pi(z+\red{y+1}\,\omega_1)}{r\omega_1}\,\gtr(z,y+1).
\end{equation}
After the relabeling $a+1\to a$ only the factor with $a=r$ leaves the range of the product (\ref{eq:gtr}), and it gives the sine function. Thus both shifts raise the label, while for $\gr$ the shift by $\omega_1$ raises it and the shift by $\omega_2$ lowers it. For $\omega_1=b$, $\omega_2=b^{-1}$ and $\Im b^2>0$ both blocks are ratios of two $q$-Pochhammer symbols with the nomes (\ref{eq:q}), see (\ref{eq:Gt-qp}) and the end of appendix~\ref{app:proof}. On the line $z=\frac Q2+ix$ they are products of $r$ quantum dilogarithms, (\ref{eq:Phibr}) and (\ref{eq:Phitbr}).

\begin{table}[t]
\centering
\small
\renewcommand{\arraystretch}{1.3}
\begin{tabular}{@{}lll@{}}
\toprule
 & $\gr(z,y)$ & $\gtr(z,y)$\\
\midrule
residue condition & $a-c\equiv y$ & $a+c\equiv y$\\
poles at $z=-M\omega_1-N\omega_2$ & $M-N\equiv y$ & $M+N\equiv y$\\
zeros at $z=\omega+M\omega_1+N\omega_2$ & $M-N\equiv -y$ & $M+N\equiv -y-2$\\
label shift $y\to y+r$ & $(-1)^y$ & periodic ($\widehat\gamma_r$: $(-1)^{y+1}$)\\
reflection & $\gr(z,y)\gr(\omega-z,r-y)=1$ & $\gtr(z,y)\gtr(\omega-z,-y-2)=1$\\
$z\to z+\omega_1$, $z\to z+\omega_2$ & $y\to y+1$, $y\to y-1$ & $y\to y+1$, $y\to y+1$\\
product form ($\omega_1=b$, $\omega_2=b^{-1}$) & nomes $q_+$, $\widetilde q_+$ & nomes $q_-$, $\widetilde q_-$\\
quantum dilogarithm & $\Phi_{b,r}$, (\ref{eq:Phibr}) & $\Pt$, (\ref{eq:Phitbr})\\
elliptic lift & lens elliptic gamma function \cite{Kels:2015bda} & $\mathcal G_r$ \cite{Cetin:2026ell}\\
\bottomrule
\end{tabular}
\caption{Properties of the two lens hyperbolic gamma functions.}
\label{tab:sflens}
\end{table}

\section{Proof of the sum-residue pentagon identity}\label{app:proof}

In this appendix we prove the identity (\ref{eq:pent2}). For positive periods set $s=\sqrt{\omega_1\omega_2}$ and divide $z$, $g_j$ and $\omega_j$ by $s$. Then $b=\sqrt{\omega_1/\omega_2}$ and the measure is unchanged. We prove the normalized identity first for $\Re b>0$, $\Im b>0$, and then continue analytically, keeping the contour separating the two families of poles. Write $\tau=b^2$ and
\begin{equation}
\fq=e^{\frac{2\pi i}{r}(\tau-1)},\qquad \tfq=e^{-\frac{2\pi i}{r}(\tau^{-1}-1)},\qquad |\fq|,|\tfq|<1 .
\end{equation}

\paragraph{Product form.} We insert (\ref{eq:gprod}) with the periods $(rb,rb^{-1})$ into (\ref{eq:gtr}). With $\fq=e^{2\pi i\tau/r}\zeta^{-1}$ the $r$
factors in the denominator combine as $\prod_{a=0}^{r-1}(X\fq^a;\fq^r)_\infty=(X;\fq)_\infty$, and
similarly the factors in the numerator combine into a $q$-Pochhammer symbol with the nome $\tfq$. The Bernoulli polynomials add up to
$\frac{z(z-Q)}{r}-\frac1r(\red{y}^2-(r-2)\red{y})+\text{const}$, and the label-dependent term is removed by (\ref{eq:Gtr}). As a result
we get
\begin{equation}\label{eq:Gt-qp}
\Gtr(z,y)=C_r\,e^{-\frac{i\pi}{2r}z(z-Q)}\,\cD(z,y),\qquad
\cD(z,y)=\frac{\big(e^{\frac{2\pi i z}{rb}}\zeta^{y}\tfq;\tfq\big)_\infty}{\big(e^{\frac{2\pi i zb}{r}}\zeta^{y};\fq\big)_\infty},
\end{equation}
where $C_r=\exp\left(\frac{i\pi r}{12}-\frac{i\pi}{2}-\frac{i\pi}{12r}(b-b^{-1})^2\right)$. The function $\cD(z,y)$
has poles at $z=-(Mb+Nb^{-1})$, $M,N\ge0$, $M+N\equiv y$, and zeros at $z=Q+Mb+Nb^{-1}$, $M+N\equiv -y-2$. Note also that
$\Pt(x,l)=1/\cD(\frac Q2-ix,-l-1)$.

\paragraph{Residues.} We compute the integral
\begin{equation}\label{eq:sumD}
\sum_{y=0}^{r-1}\zeta^{\nu y}\int_{\varepsilon-i\infty}^{\varepsilon+i\infty}e^{2\pi i\lambda z}\,\frac{\cD(z,y)}{\cD(z+c,y-d)}\,dz
=-\frac{r}{b}\,\kappa_0\,\frac{\cD(c-r\lambda,\nu-d)}{\cD(c,-d)\,\cD(Q-r\lambda,\nu-2)},
\end{equation}
where $\nu,d\in\Z$ and $\kappa_0=(\tfq;\tfq)_\infty/(\fq;\fq)_\infty$. Initially choose a separating contour, $0<\varepsilon<\Re(Q-c)$, and parameters satisfying
\begin{equation}\label{eq:resdomain}
\left|e^{2\pi ib(c/r-\lambda)}\right|<1,\qquad
\left|e^{-2\pi i\lambda/b}\right|<1.
\end{equation}
These are precisely the convergence conditions for the two series below. They hold, for example, when $b=e^{i\theta}$, $0<\theta<\pi/2$, $c=Q-g_1$, $r\lambda=g_2$, and $g_1,g_2>0$, $g_1+g_2<Q$, and persist in a complex neighborhood. Closing the contour to the left picks up the poles of
$\cD(z,y)$ at $z_{M,N}=-(Mb+Nb^{-1})$. Summing over $y$ and over all such poles is the same as summing over all $M,N\ge0$ with
$y=\red{M+N}$. At $z_{M,N}$ we have $e^{2\pi iz b/r}\zeta^{y}=\fq^{-M}$ and $e^{2\pi iz/(rb)}\zeta^{y}=\tfq^{N}$, hence
\begin{equation}
\mathrm{Res}_{z=z_{M,N}}\cD(z,y)=\frac{r}{-2\pi ib}\,\frac{(\tfq;\tfq)_\infty}{(\fq;\fq)_\infty}\,
\frac{(-1)^M\fq^{M(M+1)/2}}{(\fq;\fq)_M\,(\tfq;\tfq)_N}.
\end{equation}
We denote $A=e^{2\pi icb/r}\zeta^{-d}$ and $\tilde A=e^{2\pi ic/(rb)}\zeta^{-d}$. At the same point
\begin{equation}
\frac{1}{\cD(z+c,y-d)}=\frac{(A\fq^{-M};\fq)_\infty}{(\tilde A\tfq^{N+1};\tfq)_\infty}
=(-A)^M\fq^{-\frac{M(M+1)}{2}}(A^{-1}\fq;\fq)_M\,(A;\fq)_\infty\,\frac{(\tilde A\tfq;\tfq)_N}{(\tilde A\tfq;\tfq)_\infty}.
\end{equation}
With $\Lambda=e^{-2\pi i\lambda b}$ and $\tilde\Lambda=e^{-2\pi i\lambda/b}$ we also have
$e^{2\pi i\lambda z_{M,N}}\zeta^{\nu y}=(\Lambda\zeta^\nu)^M(\tilde\Lambda\zeta^\nu)^N$. Therefore the double sum over the residues
factorizes, and the $q$-binomial theorem \cite{Gasper:2004} gives
\begin{align}
\sum_{M\ge0}\frac{(A^{-1}\fq;\fq)_M}{(\fq;\fq)_M}(A\Lambda\zeta^\nu)^M&=\frac{(\fq\Lambda\zeta^\nu;\fq)_\infty}{(A\Lambda\zeta^\nu;\fq)_\infty},\\
\sum_{N\ge0}\frac{(\tilde A\tfq;\tfq)_N}{(\tfq;\tfq)_N}(\tilde\Lambda\zeta^\nu)^N&=\frac{(\tilde A\tilde\Lambda\tfq\zeta^\nu;\tfq)_\infty}{(\tilde\Lambda\zeta^\nu;\tfq)_\infty}.
\end{align}
Collecting the factors, we have
\begin{equation}
\frac{(A;\fq)_\infty}{(\tilde A\tfq;\tfq)_\infty}=\frac{1}{\cD(c,-d)},\quad
\frac{(\fq\Lambda\zeta^\nu;\fq)_\infty}{(\tilde\Lambda\zeta^\nu;\tfq)_\infty}=\frac{1}{\cD(Q-r\lambda,\nu-2)},\quad
\frac{(\tilde A\tilde\Lambda\tfq\zeta^\nu;\tfq)_\infty}{(A\Lambda\zeta^\nu;\fq)_\infty}=\cD(c-r\lambda,\nu-d).
\end{equation}
To justify closing the contour, take the initial family $b=e^{i\theta}$ above. Move the vertical line to $\Re z=\varepsilon-NrQ$ for positive integers $N$. Split each translated line into segments
$z=w-rjb-rkb^{-1}$, with $j=N+h$, $k=N-h$, $h\in\Z$, where $w$ ranges over a fixed vertical segment of length $2r\sin\theta$ at $\Re w=\varepsilon$. Choose $\varepsilon$ generically in the separating interval so that the segment avoids the zeros of all integer nome shifts of the denominator factors. Such offsets exist since their real projections on this family lie in finitely many translates of $\cos\theta\,\Z$.

Under these translations the first product ratio, with nome $\fq$, has arguments multiplied by $\fq^{-rj}$, and the second, with nome $\tfq$, by $\tfq^{rk}$. For $j>0$ the finite-product shift extracts a factor $A^{rj}$ from the first ratio. For $k<0$ it extracts a factor $\tilde A^{rk}$ from the second. The residual factors are bounded uniformly on the segment. After the leading monomials are extracted, their tails converge uniformly as geometric products, and their limiting denominators are bounded away from zero by the choice of offset. In the opposite directions the shifted arguments tend to zero. Including the exponential, the absolute integrand is therefore bounded by
\[
 C |\Lambda|^{rj}|\tilde\Lambda|^{rk}
 |A|^{r\max(j,0)}|\tilde A|^{r\min(k,0)}
 \le C e^{-\delta(|j|+|k|)}
\]
for some $\delta>0$. Here $|\Lambda|>1$, $|\tilde\Lambda|<1$, $|A\Lambda|<1$ and $|\tilde A\tilde\Lambda|>1$ follow from $0<r\lambda<c$ on this family. Since $|j|+|k|=2\max(N,|h|)$, the integral on the translated line is $O((N+1)e^{-2\delta N})$. For each fixed $N$ the horizontal closing edges can likewise be taken at heights separated by $2r\sin\theta$, with a generic initial height avoiding the projected denominator zeros. The same product bound on their fixed compact base interval gives exponential decay as their heights tend to infinity. This justifies the residue sum on the initial family. Analytic continuation then gives the identity for complex parameters. With the upward vertical contour the orientation is positive, so multiplication by $2\pi i$ gives (\ref{eq:sumD}).

On the initial family $b=e^{i\theta}$ the integrand of (\ref{eq:pent2}), including its exponential factor, behaves as $O(e^{-2\pi g_2t/r})$ as $z=\varepsilon+it$, $t\to+\infty$, and $O(e^{-2\pi(Q-g_1-g_2)|t|/r})$ as $t\to-\infty$. The same hyperbolic gamma asymptotics give locally uniform bounds near positive real $b$ when the strict parameter inequalities are retained. They justify the real-$b$ boundary value by dominated convergence. Elsewhere the identity is understood by meromorphic continuation with contour deformation, and residues must be included when poles cross a fixed contour.

\paragraph{Normalization.} We insert (\ref{eq:Gt-qp}) into (\ref{eq:pent2}) and set $c=\omega-g_1$ and $r\lambda=g_2$. The
Gaussian factors $e^{-\frac{i\pi}{2r}z(z-Q)}$ change the exponent of the integrand from $2\pi i\lambda z$ to
$\frac{2\pi iz}{r}\frac{g_1+2g_2-\omega}{2}$, and on the right-hand side they produce the factor
$e^{\frac{2\pi i}{r}\frac{g_1}{2}\frac{g_1+2g_2-\omega}{2}}$. The constant becomes $-\frac rb\kappa_0C_r$. To compute $\kappa_0$ we use
the transformation law (\ref{eq:etatr}) of the Dedekind eta function. Here $\fq=e^{2\pi i\sigma}$ and
$\tfq=e^{2\pi i\sigma/(r\sigma+1)}$ with $\sigma=(\tau-1)/r$, i.e.\ the two nomes are related by the element
$\left(\begin{smallmatrix}1&0\\ r&1\end{smallmatrix}\right)\in\Gamma_0(r)$. This gives
\begin{equation}\label{eq:kappa0}
\kappa_0=b\,e^{-\frac{i\pi r}{12}}e^{\frac{i\pi}{12r}(b-b^{-1})^2},
\end{equation}
where the square-root branch in the eta transformation is fixed by $\sqrt{-i\tau}=e^{-i\pi/4}b$ in the first quadrant. Thus $\kappa_0C_r=-ib$, and $-r\kappa_0C_r/b=ir$ cancels the measure factor.

For (\ref{eq:pent1}), the corresponding product is
\[
\mathcal D_-(z,y)=\frac{(e^{2\pi iz/(rb)}\zeta^y\widetilde q_+;\widetilde q_+)_\infty}
{(e^{2\pi izb/r}\zeta^{-y};q_+)_\infty},\qquad
\gr(z,y)=e^{-\frac{i\pi}{2r}[z(z-Q)+y(y-r)]}
 e^{-\frac{i\pi}{12r}(Q^2+r^2)}\mathcal D_-(z,y).
\]
Here the subscript of $\mathcal D_-$ refers to the residue condition $a-c\equiv y$, not to the nomes, which are $(q_+,\widetilde q_+)$ of (\ref{eq:q}). The poles obey $y\equiv M-N$. In the residue sum the character therefore contributes $\zeta^{\nu M-\nu N}$, rather than $\zeta^{\nu M+\nu N}$. The same two $q$-binomial sums, with the reflection sign displayed in section~\ref{sec:pent1}, give (\ref{eq:pent1}). This calculation uses integer representatives and does not require odd $r$.

\section{Derivation of the Alexandrov-Pioline five-term relation}\label{app:five}

In this appendix we derive the five-term relation (\ref{eq:five2}) from the pentagon identity (\ref{eq:pent2}).

\paragraph{Fourier transforms.} We denote
\begin{equation}
\chi_r=e^{\frac{i\pi}{12}(6-r)}\,e^{\frac{i\pi}{12r}(b-b^{-1})^2}.
\end{equation}
For $r=1$ this is the well-known constant $\chi_1=e^{\frac{i\pi}{12}(3+b^2+b^{-2})}$. By substituting $z=\frac Q2-ix$, $y=-l-1$ and
$\Pt=1/\cD$, the identity (\ref{eq:sumD}) with $c=-iu$, $d=a$ takes the form
\begin{multline}\label{eq:sumP}
\frac1r\sum_{l=0}^{r-1}\int_{-\infty}^{\infty}dx\,e^{-\frac{2\pi i}{r}(xs+lm)}\,\frac{\Pt(x+u,l+a)}{\Pt(x,l)}\\
=\chi_r\,e^{-\frac{\pi Qs}{r}}\zeta^{m}\;
\frac{\Pt\big(u-\frac{iQ}{2},a-1\big)\,\Pt\big(\frac{iQ}{2}-s,1-m\big)}{\Pt\big(u-s-\frac{iQ}{2},a-m-1\big)},
\end{multline}
where $u\in\C$ and $a,m\in\Z$. The same residue computation with one of the two $\cD$'s removed gives the Fourier transforms (in
this case the $q$-binomial theorem is replaced by the two Euler identities)
\begin{align}
\big(\mathcal F_+\Pt\big)(x,l)&=\chi_r^{-1}\,e^{\frac{\pi Qx}{r}}\,\zeta^{-l}\;\frac{1}{\Pt\big(x-\frac{iQ}{2},l-1\big)},\label{eq:FTa}\\
\big(\mathcal F_+\Pt^{-1}\big)(x,l)&=\chi_r\,e^{-\frac{\pi Qx}{r}}\,\zeta^{l}\;\Pt\big(-x+\tfrac{iQ}{2},1-l\big).\label{eq:FTb}
\end{align}
These formulas are boundary values obtained from the separating contour in appendix~\ref{app:proof}. A pole on the limiting contour retains its original side. Equivalently, they hold after pairing with Schwartz test functions and continuing from convergent parameter values. The constants
$-ib\kappa_0^{-1}=\chi_r^{-1}$ and $ib^{-1}\kappa_0=\chi_r$ follow from (\ref{eq:kappa0}). For $r=1$ the expressions
(\ref{eq:FTa}) and (\ref{eq:FTb}) reproduce the Fourier transforms of $\Phi_b^{\pm1}$ \cite{Faddeev:2000if}, and (\ref{eq:sumP}) reproduces
the Faddeev-Kashaev-Volkov integral.

\paragraph{Kernels.} We show that the kernels of $K^2$ and $K^{-3}$ are proportional. The kernel of $K$ is
\[
\tfrac1r\,e^{-\frac{2\pi i}{r}(xx'+ll')}\,\Pt(x',l').
\]
Hence, by (\ref{eq:FTa}),
\begin{multline}
K^2(x,l;x',l')=\frac1r\big(\mathcal F_+\Pt\big)(x+x',l+l')\,\Pt(x',l')\\
=\frac{\chi_r^{-1}}{r}\,e^{\frac{\pi Q}{r}(x+x')}\,\zeta^{-l-l'}\,\frac{\Pt(x',l')}{\Pt\big(x+x'-\frac{iQ}{2},l+l'-1\big)}.
\end{multline}
The kernel of $K^{-1}=\Pt^{-1}\mathcal F_+^{-1}$ is $\frac1r\Pt(x,l)^{-1}e^{\frac{2\pi i}{r}(xx'+ll')}$. In $K^{-3}$ the first
integration is the Fourier transform of $\Pt^{-1}$, which by (\ref{eq:FTb}) gives
\[
\chi_r\,e^{\frac{\pi Q}{r}(x+x_2)}\zeta^{-l-l_2}\,\Pt\big(x+x_2+\tfrac{iQ}{2},l+l_2+1\big).
\]
For the boundary value in the second integration take $u=x+i(Q/2-\delta)$ and $s=-x'+i(Q/2-2\delta)$, $0<\delta<Q/4$, before sending $\delta$ to zero. In (\ref{eq:sumP}) the left tail then decays because $\Im s>0$ and the right tail because $\Im u-\Im s=\delta>0$. On the right of that formula the denominator approaches its shifted boundary at $u-s-iQ/2=x+x'-iQ/2+i\delta$, from the interior of the strip, as in (\ref{eq:FTa}). The other two factors approach their real-axis values locally uniformly. Pairing first with smooth compactly supported functions of the external variables gives the same distributional boundary prescription in the two kernels. The limiting second integration has the form
(\ref{eq:sumP}) with $u=x+\frac{iQ}{2}$, $a=l+1$, $s=\frac{iQ}{2}-x'$, $m=1-l'$. As a result we get
\begin{equation}
K^{-3}(x,l;x',l')=\frac{\chi_r^{2}}{r}\,e^{-\frac{i\pi Q^2}{2r}}\,\zeta\;e^{\frac{\pi Q}{r}(x+x')}\,\zeta^{-l-l'}\,
\frac{\Pt(x',l')}{\Pt\big(x+x'-\frac{iQ}{2},l+l'-1\big)}.
\end{equation}
Therefore $K^2=\alpha\,K^{-3}$ with $\alpha=\chi_r^{-3}e^{\frac{i\pi Q^2}{2r}}e^{-\frac{2\pi i}{r}}$. Using $Q^2=(b-b^{-1})^2+4$ one
gets (\ref{eq:five2}). The kernel calculation is performed in the convergent domain and continued with the same contour prescription throughout.

For the operator statement at real $b>0$, the finite product (\ref{eq:Phitbr}) supplies the required boundary control. Its arguments are $x/r+is_a$, where
\[
 s_a=\frac{(r-1)Q/2-ab-\red{l-1-a}b^{-1}}{r},\qquad
 |s_a|<Q/2,\qquad \sum_a s_a=0.
\]
There are no real-axis poles or zeros. The asymptotics $\Phi_b(w)\to1$ on the left and $\Phi_b(w)\sim\Phi_b(0)^2e^{i\pi w^2}$ on the right show that $\Pt$ and its inverse are bounded, locally uniformly in $b$. The zero sum of the shifts cancels the real exponential in the product. Multiplication therefore has a strong boundary limit on $L^2$, as do its finite products with the unitary Fourier transform. The kernel identity, first tested on Schwartz functions, consequently gives (\ref{eq:five2}) on $\mathcal H_r$.

\section{Comparison with the \texorpdfstring{$L(k,p)$}{L(k,p)} tetrahedron 2-3 move}\label{app:dim}

In this appendix we compare the identity (\ref{eq:pent2}) with the 2-3 move of \cite{Dimofte:2014zga} at $(k,p,r_D)=(r,-1,-1)$. Here $r_D$ is the inverse of $p$ in the notation of that paper, and the condition $pr_D\equiv1\pmod{2k}$ is satisfied. For $p=r_D=-1$ the nomes are $q=q_-$ and $\tilde q=\widetilde q_-^{\,-1}$, and the tetrahedron partition function reads
\begin{equation}
Z(\mu,m)=\frac{(q_-x^{-1};q_-)_\infty}{(\tilde x^{-1};\widetilde q_-)_\infty},\qquad x=e^{\frac{2\pi i}{r}(-ib\mu+m)},\quad \tilde x=e^{\frac{2\pi i}{r}(-ib^{-1}\mu+m)} .
\end{equation}
Comparing with (\ref{eq:Pt-qp}) one finds $\Pt(x,l)=Z(\frac{iQ}{2}-x,\,l-1)$.

\paragraph{Integrands.} Substitute in (\ref{eq:sumD})
\[
z=-i\nu,\quad y=n,\quad c=Q+i\mu_1,\quad d=m_1+2,\quad \lambda=-\frac{i\mu_2}{r},
\]
and replace the character label of (\ref{eq:sumD}) by $-m_2$. Then the integrand of their 2-3 move, including the factor $(-1)^n$ and the Gaussian, equals $C_r^2$ times the integrand of (\ref{eq:sumD}), with $C_r$ given below (\ref{eq:Gt-qp}). The real $\nu$ line is mapped to the vertical $z$ line with the opposite orientation, and $d\nu=i\,dz$.

\paragraph{Constants.} Inserting the right-hand side of (\ref{eq:sumD}) one obtains the 2-3 move of \cite{Dimofte:2014zga} with the constant
\begin{equation}\label{eq:C3}
C_3(r,-1,-1)=-i\,e^{-\frac{i\pi r}{12}}\,e^{-\frac{i\pi}{6r}(b-b^{-1})^2}.
\end{equation}
This is exactly the first, unsimplified expression for $C_3$ given there. With the Dedekind sum as defined there one finds $S(1,r)=\frac{r}{12}+\frac{1}{6r}-\frac14$, and the integer $\kappa$ is $\kappa(r,-1)=r^2-1$. In the same way, their residue prefactor at $p=-1$ coincides with our constant $\kappa_0$ in (\ref{eq:kappa0}). This gives an independent check of the eta-function computation in appendix~\ref{app:proof}. In these conventions the ratio of (\ref{eq:C3}) to the simplified exponential for $C_3$ in \cite{Dimofte:2014zga} is $e^{-i\pi(r+6)/12}$: the simplified exponential at $p=r_D=-1$ is $\exp[-i\pi(b-b^{-1})^2/(6r)]$. At $r=1$ the ratio is $e^{-7i\pi/12}$, whose eighth power is $e^{-2i\pi/3}$. Thus the eighth-root qualification attached to the simplified expression does not cover this specialization. We use the first expression throughout.

Thus (\ref{eq:pent2}) and the case $p=-1$ of the 2-3 move of \cite{Dimofte:2014zga} are the same identity, including the constant. The scalar $\alpha_r(b)$ of the operator relation (\ref{eq:five2}) does not appear there, since the symplectic action is defined up to a projective ambiguity.

\bibliographystyle{utphys}
\bibliography{refs}

\end{document}